\documentclass[prd,nofootinbib,twocolumn,superscriptaddress,preprintnumbers,balancelastpage]{revtex4-1}
\pdfoutput=1
\usepackage{amsmath,amssymb}
\usepackage{amsfonts}
\usepackage{bm,bbm}
\usepackage{graphicx}
\usepackage{makecell}
\usepackage{mathrsfs}
\usepackage{slashed}
\usepackage{booktabs}
\usepackage[dvipsnames]{xcolor}
\usepackage[normalem]{ulem}
\usepackage{orcidlink}
\usepackage{hyperref}
\usepackage[capitalise]{cleveref}
\hypersetup{colorlinks,citecolor= blue,linkcolor= blue, urlcolor=blue}
\usepackage{array}
\usepackage{verbatim}
\usepackage{epsfig}
\usepackage{multirow}
\usepackage{pifont}
\usepackage {upgreek}
\allowdisplaybreaks[4]
\usepackage{ragged2e}  
\usepackage{microtype}

\newcommand{\calO}{\mathcal{O}}
\newcommand{\Tr}{ {\mbox{Tr}} }
\newcommand{\C}{ {\tt C} }

\begin{document}
\title{Matching scotogenic seesaw model onto SMEFT extended with new light particles}
\author{Yi Liao\,\orcidlink{0000-0002-1009-5483}}
\email{liaoy@m.scnu.edu.cn}
\affiliation{State Key Laboratory of Nuclear Physics and Technology, Institute of Quantum Matter, South China Normal University, Guangzhou 510006, China}
\affiliation{South China Center for Particle and Nuclear Physics, South China Normal University, Guangzhou 510006, China}
\affiliation{Guangdong Basic Research Center of Excellence for Structure and Fundamental Interactions of Matter, Guangdong Provincial Key Laboratory of Nuclear Science, Guangzhou 510006, China}
\author{Xiao-Dong Ma\,\orcidlink{0000-0001-7207-7793}}
\email{maxid@scnu.edu.cn}
\affiliation{State Key Laboratory of Nuclear Physics and Technology, Institute of Quantum Matter, South China Normal University, Guangzhou 510006, China}
\affiliation{South China Center for Particle and Nuclear Physics, South China Normal University, Guangzhou 510006, China}
\affiliation{Guangdong Basic Research Center of Excellence for Structure and Fundamental Interactions of Matter, Guangdong Provincial Key Laboratory of Nuclear Science, Guangzhou 510006, China}
\author{Dong Zhang}
\email{dongzhang@m.scnu.edu.cn}
\affiliation{State Key Laboratory of Nuclear Physics and Technology, Institute of Quantum Matter, South China Normal University, Guangzhou 510006, China}
\affiliation{South China Center for Particle and Nuclear Physics, South China Normal University, Guangzhou 510006, China}
\affiliation{Guangdong Basic Research Center of Excellence for Structure and Fundamental Interactions of Matter, Guangdong Provincial Key Laboratory of Nuclear Science, Guangzhou 510006, China}
\affiliation{Key Laboratory of Atomic and Subatomic Structure and Quantum Control (MOE), Guangdong-Hong Kong Joint Laboratory of Quantum Matter, Guangzhou 510006, China}

\begin{abstract}
We perform a systematic one-loop matching onto the Standard Model Effective Field Theory of the scotogenic seesaw model which extends the Standard Model by right-handed neutrinos  and an inert scalar doublet. The matching is done for three phenomenologically distinct mass hierarchies by deriving  hard-region contributions to one-loop Wilson coefficients of effective operators up to dimension six. Using these results, we analyze dark matter phenomenology and lepton flavor violation (LFV). We find that a single light right-handed neutrino tends to overproduce the dark matter relic density after LFV bounds are imposed, while nearly degenerate light $N_i$ can reproduce the observed relic density via coannihilation. In the scenario with a light inert doublet, only a narrow Higgs-resonance window and a small interval near $M_R\sim 76$~GeV survive relic density and direct detection constraints. LFV processes, especially $\mu\to e\gamma$, impose important constraints on the model. The matching results establish a robust top-down effective field theory framework that connects the ultraviolet parameters of the scotogenic seesaw to low-energy observables.
\end{abstract}

\maketitle

\section{Introduction}
\label{sec:Introduction}

The Standard Model (SM) successfully describes particle physics up to the electroweak scale, but it cannot explain the observed non-zero neutrino masses or the nature of dark matter (DM). Neutrino oscillation experiments~\cite{Super-Kamiokande:1998kpq, SNO:2001kpb, DayaBay:2012fng, T2K:2025wet, JUNO:2025gmd, ParticleDataGroup:2024cfk} have established that neutrinos are massive, while astrophysical and cosmological observations~\cite{Rubin:1970zza,Clowe:2006eq} demand a non-luminous, non-baryonic matter component contributing about one-quarter of the Universe's energy budget. These two problems motivate physics beyond the SM (BSM).

The scotogenic model~\cite{Ma:2006km,Tao:1996vb} addresses both issues by adding a $\mathbb{Z}_2$-odd scalar doublet $\eta$ and three right-handed Majorana fermions $N_{Ri}$ ($i=1,2,3$). The $\mathbb{Z}_2$ symmetry forbids the usual tree-level seesaw Yukawa coupling $L H N$. The neutrino masses are instead generated at one loop through the Yukawa interaction $y\overline{L}\tilde{\eta} N$ and the quartic scalar coupling $\lambda_5$, and are therefore suppressed by both loop factors and joint couplings $y^2\lambda_5$ which results in lepton number violation. The lightest $\mathbb{Z}_2$-odd particle is absolutely stable by the exact $\mathbb{Z}_2$ symmetry and can serve as a DM candidate. The model has been probed at colliders~\cite{Kalinowski:2018kdn,Baumholzer:2019twf,ATLAS:2019lff,FCC:2025lpp,ATLAS:2017qwn}, in DM direct detection experiments~\cite{LZ:2024zvo,LZ:2022lsv,PandaX:2024qfu,PANDA-X:2024dlo,XENON:2025vwd,XENON:2022zkh}, and through lepton flavor violation (LFV) processes~\cite{MEGII:2023ltw, BELLGARDT19881, ARNDT2021165679, DOHMEN1993631, Alekou:2013eta, MEGII:2018kmf, Blondel:2013ia}.

On the other hand, effective field theory (EFT) provides a systematic framework for describing the low-energy effects of heavy new physics. Integrating out heavy degrees of freedom generates higher-dimensional operators that are suppressed by powers of the heavy mass scale. Depending on the mass hierarchy of the scotogenic model, the relevant EFTs are the Standard Model Effective Field Theory (SMEFT)~\cite{Weinberg:1979sa, Grzadkowski:2010es}, its extension with light sterile neutrinos---the $\nu$SMEFT~\cite{Liao:2016qyd},
or its extension with light scalar fields---$\eta$SMEFT~\cite{Criado:2021trs}. Matching the UV theory onto these EFTs yields Wilson coefficients that encode the scotogenic model parameters into low-energy observables. Renormalization group evolution~\cite{Bouchand:2012dx, Merle:2015ica} can then be used to connect physics at the matching scale to that at experimental energies.

While the scotogenic model has been studied extensively, a complete one-loop matching onto the appropriate EFTs for different mass hierarchies is still lacking. Ref.~\cite{Liao:2022cwh} considered the case where both $\eta$ and all $N_i$ are heavy and integrated out simultaneously to match with the SMEFT. Here, we consider other mass hierarchies, in which the light sector consists of different combinations of new fields. Specifically, we perform one-loop matching for three hierarchies: 
(i) heavy $\eta$ and heavy $N_{2,3}$, with $N_1$ light, matching onto the $\nu$SMEFT with one sterile neutrino; and (ii) heavy $N_i$ and light $\eta$, matching onto the $\eta$SMEFT; (iii) heavy $\eta$ and all $N_i$ light, matching onto the $\nu$SMEFT with three sterile neutrinos. For each case, we compute the Wilson coefficients up to dimension six, including tree-level and one-loop contributions, using the automated tools \texttt{Matchete}~\cite{Fuentes-Martin:2020udw,Fuentes-Martin:2022jrf}.

The Wilson coefficients connect the scotogenic model parameters---the Yukawa couplings $y$, the scalar quartic couplings $\lambda_i$, and the masses $m_\eta$ and $m_{N_i}$---to low-energy observables. In this paper, we use these matching results to perform a numerical study of the scotogenic model, imposing constraints from neutrino oscillation data, the observed DM relic abundance, DM direct detection limits, and LFV bounds. Lepton flavor violation is the most sensitive probe of the flavor structure of Yukawa couplings: we include $\mu\to e\gamma$, $\mu\to 3e$, and $\mu$-$e$ conversion in nuclei, imposing the current bounds from MEG~II~\cite{MEGII:2025gzr} and SINDRUM/SINDRUM~II~\cite{BELLGARDT19881,DOHMEN1993631} together with the projected sensitivities of MEG~II~\cite{MEGII:2018kmf}, Mu3e~\cite{ARNDT2021165679}, and PRISM/PRIME~\cite{Alekou:2013eta}. DM phenomenology is restricted to the relic density~\cite{Kubo:2006yx}, the spin-independent direct detection limits from LZ~\cite{LZ:2024zvo} and XENONnT~\cite{XENON:2025vwd}, and the coannihilation channels available in each mass hierarchy. The EFT framework also allows direct collider searches at the LHC~\cite{ATLAS:2019lff} and future facilities~\cite{Baumholzer:2019twf}, which we leave for future analyses.

The remainder of this paper is organized as follows. Section~\ref{sec:model} reviews the scotogenic model and establishes our notation. In section~\ref{sec:matching},
we detail the one-loop matching onto the relevant EFTs for the three mass hierarchies. Section~\ref{sec:pheno} collects the formulas for neutrino masses, DM phenomenology, and lepton flavor violation used in the numerical analysis. Section~\ref{sec:num_ana} presents the numerical results, and conclusions are given in Section~\ref{sec:Conclusion}. Appendix~\ref{sec:op_basis} lists the operator bases, while Appendices~\ref{sec:matchingWCs_onto_nuSMEFT}, \ref{sec:matchingWCs_onto_etaSMEFT}, and \ref{sec:matchingWCs_three_light} collect the detailed matching results for the three mass hierarchies. 
The LFV amplitude formulas and experimental bounds are summarized in Appendix~\ref{app:lfv}.

\section{Review of the scotogenic model}
\label{sec:model}

The scotogenic model~\cite{Ma:2006km,Tao:1996vb} extends the SM by a $\mathbb{Z}_2$-odd scalar doublet $\eta \sim (1, 2, 1/2)_-$ and three $\mathbb{Z}_2$-odd right-handed Majorana fermions $N_{Ri} \sim (1, 1, 0)_-$ ($i=1,2,3$), with all SM fields $\mathbb{Z}_2$-even. The complete Lagrangian consists of the SM sector plus the new physics sector:
$\mathcal{L} = \mathcal{L}_{\mathrm{SM}} + \mathcal{L}_{\mathrm{NP}}$. The SM Lagrangian is
\begin{align}
\mathcal{L}_{\mathrm{SM}} = & -\frac{1}{4}G_{\mu\nu}^{a}G^{a\mu\nu} -\frac{1}{4}W_{\mu\nu}^{i}W^{i\mu\nu} -\frac{1}{4}B_{\mu\nu}B^{\mu\nu}
\nonumber \\
& + \overline{L} i\slashed{D} L + \overline{Q} i\slashed{D} Q + \overline{e} i\slashed{D} e + \overline{u} i\slashed{D} u + \overline{d} i\slashed{D} d 
\nonumber\\
& + |D_\mu H|^2 - V_{\mathrm{SM}}(H) \nonumber\\
& - \bigl( \overline{L} Y_e e H + \overline{Q} Y_u u \tilde{H} + \overline{Q} Y_d d H + \mathrm{h.c.} \bigr),
\end{align}
where $L$ and $Q$ are left-handed lepton and quark doublets, $e$, $u$, $d$ are right-handed charged leptons and quarks, and $\tilde{H}=i\sigma_2 H^*$ with $H$ the Higgs field and $\sigma_2$ the second Pauli matrix. The gauge field strengths and covariant derivatives are defined in the usual way with couplings $g_3$, $g_2$, $g_1$. The Higgs potential is
\begin{align}
V_{\mathrm{SM}}(H) = -\mu_H^2 H^\dagger H + \lambda_H (H^\dagger H)^2,
\end{align}
where, after electroweak symmetry breaking, $v^2 = \mu_H^2/\lambda_H$ and the Higgs mass squared $m_h^2 = 2\lambda_H v^2 \approx (125\;\text{GeV})^2$.

In terms of four-component Dirac notation for the Majorana neutrino fields, $N_i\equiv N_{Ri}+N_{Ri}^\C$, where $N_{Ri}^\C = C\overline{N_{Ri}}^T$ with $C$ the charge conjugation matrix,
the new-physics Lagrangian is~\cite{Ma:2006km,Tao:1996vb}
\begin{align}
\mathcal{L}_{\mathrm{NP}} = & \frac{1}{2} \overline{N} ( i \slashed{\partial} - m_N) N - \left( \overline{L} \tilde{\eta} y P_R N + \mathrm{h.c.} \right) 
\nonumber \\
& + |D_\mu \eta|^2 - V_{\mathrm{NP}}(H, \eta),
\end{align}
with the scalar potential
\begin{align}
V_{\mathrm{NP}}= & m_\eta^2 \eta^\dagger \eta + \frac{1}{2} \lambda_2 (\eta^\dagger \eta)^2 + \lambda_3 (H^\dagger H)(\eta^\dagger \eta) \nonumber \\
& + \lambda_4 (H^\dagger \eta)(\eta^\dagger H) + \frac{1}{2} \lambda_5 \left[ (H^\dagger \eta)^2 + (\eta^\dagger H)^2 \right].
\label{eq:scalar_potential}
\end{align}
Here, $\tilde{\eta} = i\sigma_2 \eta^*$,  $y$ is a $3\times3$ complex Yukawa matrix with entries $y_{\alpha i}$, where $\alpha=e,\mu,\tau$ labels the charged-lepton flavor and $i=1,2,3$ labels the right-handed neutrinos. 
$m_N$ is the symmetric Majorana mass matrix of the $N_i$. This index ordering follows the Casas--Ibarra reconstruction used below~\cite{Casas:2001sr}. 
The SM Yukawa matrices $Y_e$, $Y_u$, $Y_d$ are kept in uppercase to distinguish them from $y$.

In the broken phase, decomposing $\eta = (\eta^+,\, (\eta_R + i\eta_I)/\sqrt{2})^T$, the physical scalar masses are
\begin{align}
M_{\eta^\pm}^2 =\,& m_\eta^2 + \frac{1}{2}\lambda_3 v^2, 
\nonumber\\
M_R^2 =\,& m_\eta^2 + \frac{1}{2}(\lambda_3 + \lambda_4 + \lambda_5) v^2, 
\nonumber\\
M_I^2 =\,& m_\eta^2 + \frac{1}{2}(\lambda_3 + \lambda_4 - \lambda_5) v^2.
\label{eq:Msqrd}
\end{align}
The mass splitting $M_R^2 - M_I^2 = \lambda_5 v^2$ is set by the coupling $\lambda_5$, and the average neutral scalar squared mass is 
\begin{align}
M_0^2 \equiv \frac{1}{2}(M_R^2 + M_I^2) = m_\eta^2 + \frac{1}{2}(\lambda_3 + \lambda_4) v^2.    
\end{align}
The $\lambda_5$ term, together with the new Yukawa couplings, breaks lepton number and generates finite one-loop Majorana masses for the light neutrinos through the loop with virtual $N_i$ and $\eta$. In the basis where the Majorana mass matrix is diagonal, i.e., $m_N=\mathrm{diag}(m_{N_1},m_{N_2},m_{N_3})$, the resulting mass matrix is given by~\cite{Liu:2022byu}
\begin{align}
(\mathcal{M}^\nu)_{pr}
=\,& \frac{1}{32\pi^2}\sum_{i=1}^{3} y^*_{pi} \, m_{N_i}
\bigg[ \frac{M_R^2}{M_R^2-m_{N_i}^2}\ln\frac{M_R^2}{m_{N_i}^2} \notag\\
&\qquad -\frac{M_I^2}{M_I^2-m_{N_i}^2}\ln\frac{M_I^2}{m_{N_i}^2} \bigg] (y^\dagger)_{ir},
\label{eq:loop_numass_exact}
\end{align}
which is valid for arbitrary mass ratios. 

\section{Matching of scotogenic model onto EFT}
\label{sec:matching}

This section presents the matching of the scotogenic model onto the relevant EFTs up to dimension six, including both tree-level and one-loop contributions, for the three mass hierarchies. Integrating out the heavy states encodes their effects in higher-dimensional operators, so that low-energy observables depend only on a small set of Wilson coefficients rather than on the full UV spectrum. Because the light sector may itself contain new particles, the relevant EFTs are the $\nu$SMEFT and the $\eta$SMEFT. The matching onto the pure SMEFT when both $\eta$ and all $N_i$ are heavy was studied in Ref.~\cite{Liao:2022cwh}.
Here, we extend that analysis by retaining some of the new particles as light degrees of freedom and consider three mass hierarchies: (i) only $N_1$ is light, (ii) only $\eta$ is light, and (iii) all three $N_{1,2,3}$ are light. These cases are matched onto the $\nu$SMEFT, the $\eta$SMEFT, and the $\nu$SMEFT, respectively. 

The matching calculation is performed using functional method developed in~\cite{Henning:2014wua,Drozd:2015rsp,Henning:2016lyp,Ellis:2016enq,Fuentes-Martin:2016uol,Zhang:2016pja,Ellis:2017jns,Kramer:2019fwz,Cohen:2019btp,Cohen:2020fcu,Cohen:2022tir}.
At tree level, the heavy fields are eliminated by solving their classical equations of motion, while at one loop, the heavy field fluctuations are included through the functional superdeterminant in the hard region of loop momenta~\cite{Zhang:2016pja}.
From them, the tree-level and one-loop Wilson coefficients can be extracted. 
In practice, we perform the calculation using the \texttt{Matchete} package~\cite{Fuentes-Martin:2020udw,Fuentes-Martin:2022jrf}, which automates the functional matching.
When an integrated-out field has a corresponding tree-level operator in the EFT and that operator itself regenerates one-loop diagrams---as happens for $\mathcal{O}_{l\eta,5}$ in the light-$\eta$ scenario---the hard matching coefficient and the soft EFT one-loop diagram may separately contain UV divergences, but these cancel exactly in the sum. The cancellation follows from the functional-matching subtraction rule
\begin{align}
\int d^dx\,\mathcal{L}_{\rm EFT}^{1\text{-loop}} = \frac{i}{2}\ln\operatorname{Sdet}\mathcal{Q}_{\rm UV} - \frac{i}{2}\ln\operatorname{Sdet}\mathcal{Q}_{\rm EFT}^{\rm tree}.
\end{align}
All one-loop Wilson coefficients presented in this section are therefore hard-region results; as discussed in \cref{subsec:neutrino_mass}, the physical (finite) neutrino masses must be obtained by combining these with the soft contributions according to this subtraction. The complete Wilson coefficients are collected in Appendices~\ref{sec:matchingWCs_onto_nuSMEFT},~\ref{sec:matchingWCs_onto_etaSMEFT}, and~\ref{sec:matchingWCs_three_light}. 
In the following, we discuss the tree-level matching in \cref{subsec:matching_tree}, followed by the one-loop matching in \cref{subsec:matching_oneloop}.

\subsection{Matching at tree level}
\label{subsec:matching_tree}

\textbf{$\nu$SMEFT case}:~ 
For the (i) and (iii) mass hierarchies with a heavy $\eta$, integrating out the $\eta$ produces a single four-fermion $\nu$SMEFT operator $\calO_{LN}$ at tree level. For the three-light-$N_i$ case in (iii), the matching yields
\begin{align}
\calO_{LN}^{prst} =\,& (\bar L_p \gamma^\mu L_r)(\bar N_t \gamma_\mu P_R N_s),~
\notag\\
C_{LN}^{prst} =\,& -\frac{y_{ps} y^*_{rt}}{2m_\eta^2},
\label{eq:tree_3light}
\end{align}
where $p,r$ label lepton flavors and $s,t$ label the three light sterile neutrinos. In the light-$N_1$ hierarchy (i), only the $s=t=1$ component of this same operator survives upon integrating out $\eta$ and $N_{2,3}$.

\textbf{$\eta$SMEFT case}:~
In the second mass hierarchy (ii) where only the $\eta$ is light, integrating out the three heavy neutrinos $N_{1,2,3}$ yields at tree level one dimension-five operator $\mathcal{O}_{l\eta,5}^{pr}$ and four dimension-six operators $\calO_{\eta l1}^{pr}$, $\calO_{\eta l2}^{pr}$, $\calO_{\eta eH1}^{pr}$, and $\calO_{\eta eH2}^{pr}$. The five operators, together with their matched Wilson coefficients, are summarized below 
\begin{align}
\mathcal{O}_{l\eta,5}^{pr} =\,& \varepsilon^{ij}\varepsilon^{lk} (\overline{L_p^{C,i}} L_r^l) \eta^j \eta^k,
C_{l\eta,5}^{pr}  = \frac{1}{2}(y^* m_N^{-1} y^\dagger)_{pr},
\notag\\
\calO_{\eta l1}^{pr}=\,& 
(\eta^\dagger i\overleftrightarrow{D}^\mu \eta)(\overline{L_p} \gamma_\mu L_r),
C_{\eta l1}^{pr} = \frac{1}{4} (y m_N^{-2} y^\dagger)_{pr}, 
\notag\\
\calO_{\eta l2}^{pr} =\,& (\eta^\dagger i\overleftrightarrow{D}^{\mu I} \eta)(\overline{L_p} \sigma^I \gamma_\mu L_r),
C_{\eta l2}^{pr} =-\frac{1}{4} (y m_N^{-2} y^\dagger)_{pr},
\notag\\
\calO_{\eta eH1}^{pr} =\,& (\eta^\dagger \eta)(\overline{L_p} e_r H),
C_{\eta eH1}^{pr} =\frac{1}{4} (y m_N^{-2} y^\dagger Y_e)_{pr},
\label{eq:tree_etaSMEFT}
\\
\calO_{\eta eH2}^{pr} =\,& (\eta^\dagger \sigma^I \eta)(\overline{L_p} e_r \sigma^I H),
C_{\eta eH2}^{pr} =-\frac{1}{4} (y m_N^{-2} y^\dagger Y_e)_{pr}.
\notag
\end{align}
The dimension-five operator $\mathcal{O}_{l\eta,5}^{pr}$ violates lepton number by two units and is analogous to the dimension-five Weinberg operator, with $\eta$ replacing the SM Higgs field $H$. The other four dimension-six operators have the corresponding SMEFT operators obtained by replacing $\eta$ with $ H$. We discuss the phenomenological implications of these matching results in \cref{sec:dm_phenomenology}.

\subsection{Matching at one-loop level}
\label{subsec:matching_oneloop}

The one-loop matching coefficients are hard-region results and can display UV divergences through logarithmic terms: $L_\eta\equiv\epsilon^{-1}+\ln(4\pi)-\gamma_E+\ln(\mu^2/m_\eta^2)$ and $L_i\equiv\epsilon^{-1}+\ln(4\pi)-\gamma_E+\ln(\mu^2/m_{N_i}^2)$.
Here, $\epsilon$ follows from dimensional regularization with $d=4-2\epsilon$, $\mu$ is an arbitrary scale, and $\gamma_E$ is the Euler–Mascheroni constant. Note that matching generates both operators involving light particles and purely SMEFT operators. We distinguish two classes: non-SMEFT operators, which involve new light states and depend on the hierarchy of new particles, and SMEFT operators, which are common to all three hierarchies.  

\textbf{SMEFT sector}. They can be divided into two subclasses according to whether their Wilson coefficients depend on the new Yukawa couplings $y_{ij}$:
$y$-independent class vs $y$-dependent class. 
\emph{(a) $y$-independent class}: This class includes operators with field configurations $X^3$, $H^6$, $H^4D^2$, $X^2H^2$, $(\bar RR)(\bar RR)$, and specific operators $\mathcal{O}_{qq}^{(1,3)}$, $\mathcal{O}_{Hq}^{(1,3)}$, $\mathcal{O}_{Hu}$, $\mathcal{O}_{Hd}$, $\mathcal{O}_{qe}$, $\mathcal{O}_{qu}^{(1)}$, $\mathcal{O}_{qd}^{(1)}$, $\mathcal{O}_{uH}$, and $\mathcal{O}_{dH}$. Their Wilson coefficients are independent of $y_{ij}$ and are identical for hierarchies (i) and (iii), which contain one light $N_1$ and three light $N_i$, respectively. They vanish for hierarchy (ii), which contains a light $\eta$, because the $N_i$ do not carry gauge or Higgs couplings.
The matched coefficients for the hierarchies (i) and (iii) are summarized in \cref{tab:WCs-LightN1} and \cref{tab:WCs-threeLight}, respectively. 
\emph{(b) $y$-dependent class}: This class includes the dimension-five operator $\mathcal{O}_{lH,5}$ and the dimension-six operators $\mathcal{O}_{eW}$, $\mathcal{O}_{eB}$, $\mathcal{O}_{eH}$, $\mathcal{O}_{He}$, $\mathcal{O}_{Hl}^{(1,3)}$, $\mathcal{O}_{lq}^{(1,3)}$, $\mathcal{O}_{ll}$, $\mathcal{O}_{le}$, $\mathcal{O}_{lu}$, and $\mathcal{O}_{ld}$. 
Their Wilson coefficients differ among the three mass hierarchies. The matching results are summarized in \cref{tab:WCs-LightN1} for case (i), \cref{tab:light_eta_1}  for case (ii), and \cref{tab:WCs-threeLight} for case (iii), and will be used for the subsequent phenomenological study in \cref{sec:pheno}. 

\textbf{Non-SMEFT sector.} 
For the hierarchies (i) and (iii), the relevant $\nu$SMEFT operators contain an even number of $N$ fields, as required by the $\mathbb Z_2$ symmetry. These include two dimension-five operators $\calO_{NH,5}$ and $\calO_{BN,5}$,
\begin{align}
\mathcal{O}_{NH,5}^{pr}&=(H^\dagger H)(\overline{N_p^C} N_r),
\notag\\
\mathcal{O}_{BN,5}^{pr}&=(\overline{N_p^C}\sigma^{\mu\nu}N_r)B_{\mu\nu},
\label{eq:dim5_N1}
\end{align}
and seven dimension-six operators $\calO_{HN}$, $\calO_{uN}$, $\calO_{dN}$, $\calO_{eN}$, $\calO_{NN}$, $\calO_{qN}$, and $\calO_{lN}$ (see \cref{tab:nuSMEFT_basis} for their definitions).
In hierarchy (i), only the first generation of $N$ is relevant, whereas hierarchy (iii) involves all three generations. The one-loop matching results for these $\nu$SMEFT operators are collected in \cref{tab:WCs-LightN1} and \cref{tab:WCs-threeLight}, respectively.
For hierarchy (iii), where $\eta$ is the only heavy field, the coefficients are expanded to the leading order in $1/m_\eta^2$. By contrast, the results for the single-$N_1$ case retain the full dependence on $m_{N_{2,3}}$. 
For hierarchy (ii), which contains a light $\eta$, the relevant $\eta$SMEFT operators involve an even number of $\eta$ fields, as required by the same $\mathbb Z_2$ symmetry. The relevant dimension-six operators, defined in~\cref{tab:etaSMEFTbasis}, belong to the classes $\eta^mH^n$, $\eta^mH^nD^2$, $\eta^2X^2$, $\eta^2H\psi^2$, and $\eta^2\psi^2D$. The one-loop matching results are summarized in \cref{tab:light_eta_1,tab:light_eta_2}.

\section{Phenomenological applications}
\label{sec:pheno}

In this section, we employ the matching results to study several low-energy processes/observables, including  neutrino oscillation parameters (\cref{subsec:neutrino_mass}), DM relic density and direct detection signals (\cref{sec:dm_phenomenology}), and LFV decays of charged leptons and neutral Higgs/$Z$ boson (\cref{sec:lfv}). These processes provide a complementary probe of the same set of UV parameters. 
We do not consider experimental constraints such as the Higgs invisible width, electroweak precision observables, and DM--electron scattering, as the new contributions are negligible in this model.
We will first determine the Yukawa couplings $y_{ij}$ in terms of neutrino oscillation parameters, heavy masses, and the quartic couplings $\lambda_{3,4,5}$ through the Casas--Ibarra parametrization~\cite{Casas:2001sr}. 
The same $y_{ij}$, together with the heavy masses and scalar couplings, control the LFV rates and the dark-matter observables. Because these observables share the same parameter space, a constraint on one propagates to the others, making the scotogenic model more predictive than a generic EFT---a feature exploited in the numerical analysis below.

\subsection{Neutrino masses and mixing}
\label{subsec:neutrino_mass}

In the EFT treatment, the Majorana neutrino mass matrix is related to the Wilson coefficient of the Weinberg operator $\calO_{lH,5}$ via the relation $(M^\nu)_{pr}=-v^2 C_{lH,5}^{pr}$. 
For the mass hierarchy (i) with a single light $N_1$, we have 
\begin{align}
(\mathcal{M}^\nu)_{pr}^{\text{(i)}} \simeq\;
& \frac{\lambda_5 v^2}{32\pi^2}
\bigg[ \frac{m_{N_1}}{m_\eta^2} y^*_{p1} \, (y^\dagger)_{1r} + \sum_{i=2}^3 m_{N_i} y^*_{pi} \, (y^\dagger)_{ir} \notag\\
&\times
\frac{m_\eta^2 - m_{N_i}^2\bigl(1-\ln(m_{N_i}^2/m_\eta^2)\bigr)}
{(m_{N_i}^2 - m_\eta^2)^2} \bigg].
\label{eq:Mnu_N1_light}
\end{align}
For hierarchy (iii) with three light $N_i$, it takes the form:
\begin{align}
(\mathcal{M}^\nu)_{pr}^{\text{(iii)}}  \simeq \frac{\lambda_5 v^2}{32\pi^2 m_\eta^2}
\sum_{i=1}^{3} y^*_{pi}\, (y^\dagger)_{i r} \, m_{N_i}.
\label{eq:Mnu_three_light}
\end{align}
For hierarchy (ii) with a light $\eta$, the mass matrix receives two contributions: the direct hard one-loop contribution given in~\cref{tab:light_eta_1}, and an additional soft-region contribution arising from the one-loop diagram formed by the tree-level matched operator $\calO_{l\eta,5}$ in \cref{eq:tree_etaSMEFT} and the quartic scalar vertex proportional to $\lambda_5$.
Their sum cancels the divergent terms associated with $L_N$ in $C_{lH,5}^{pr}$.
The final result is
\begin{align}
(\mathcal{M}^\nu)_{pr}^{\text{(ii)}}  \simeq -\frac{\lambda_5 v^2}{32\pi^2}
\sum_{i=1}^{3} \frac{y^*_{pi} (y^\dagger)_{i r}}{m_{N_i}}
\Bigl(1+\ln\frac{M_0^2}{m_{N_i}^2}\Bigr),
\label{eq:Mnu_etalight}
\end{align}
where $M_0$ is defined below \cref{eq:Msqrd}. 
Expanding the exact one-loop result in \cref{eq:loop_numass_exact} in each mass hierarchy reproduces the above EFT results. In each case, we keep the leading term linear in $\lambda_5 v^2$, the order at which the dimension-five operator is generated.

To exhibit the flavor structure, we write the mass matrices of \cref{eq:Mnu_N1_light,eq:Mnu_three_light,eq:Mnu_etalight} in a common form
\begin{align}
\mathcal{M}^\nu = \frac{1}{32\pi^2}\,y^*\,\hat{f}_N\,y^\dagger,
\quad \hat{f}_N\equiv{\rm diag}(f_1,f_2,f_3),
\label{eq:hatfN}
\end{align}
where $f_i$ is the coefficient of $(y^*)_{pi}(y^\dagger)_{ir}$ in the corresponding equation, including the factor $\lambda_5 v^2$. In the $N$ mass basis, $\hat f_N$ is diagonal because each one-loop diagram involves a single $N_i$, with a loop function that depends only on $m_{N_i}$ and the common scalar masses; hence no $i\ne j$ mixing arises.
In the Casas--Ibarra parametrization~\cite{Casas:2001sr},
the Yukawa matrix can be expressed as 
\begin{align}
y = \sqrt{32\pi^2}\,U_{\rm PMNS}\,\sqrt{m_\nu^{\rm diag}}\,R^T\,\hat{f}_N^{-1/2},
\label{eq:CI_inverse}
\end{align}
where $U_{\rm PMNS}$ is the Pontecorvo--Maki--Nakagawa--Sakata (PMNS) mixing matrix, $m_\nu^{\rm diag}=\operatorname{diag}(m_{\nu_1},m_{\nu_2},m_{\nu_3})$ is the diagonal matrix of light neutrino masses, and $R$ is a real orthogonal matrix.

\begin{table}[t]
\centering
\renewcommand{\arraystretch}{1.25}
\begin{tabular}{l c}
\hline
\multicolumn{2}{c}{Measured neutrino oscillation parameters}
\\
\hline
$\theta_{12}$  & $33.24^\circ$--$34.32^\circ$ \\
$\theta_{13}$  & $8.33^\circ$--$8.57^\circ$ \\
$\theta_{23}$  & $45.86^\circ$--$47.81^\circ$ \\
$\Delta m_{21}^2$
& $(7.38$--$7.62)\times10^{-5}\ \mathrm{eV}^2$ \\
$\Delta m_{31}^2$      
& $(2.425$--$2.477)\times10^{-3}\ \mathrm{eV}^2$ \\
\hline
\end{tabular}
\caption{Measured one-sigma neutrino oscillation parameters in the normal ordering (NO). We adopt the recent more precise JUNO values for $\theta_{12}$ and $\Delta m_{21}^2$~\cite{JUNO:2025gmd}, while the remaining parameters are taken from Ref.~\cite{ParticleDataGroup:2024cfk}.}
\label{tab:neutrino_osc}
\end{table}

We adopt the normal ordering (NO) of neutrino masses, which is currently favored over the inverted ordering by oscillation data. The three mixing angles and the two mass-squared differences are varied within the $1\sigma$ ranges collected in \cref{tab:neutrino_osc}; the lightest neutrino mass $m_{\nu_1}$, the Dirac phase $\delta_{CP}$, and the two Majorana phases are treated as scan parameters in \cref{sec:num_ana}.
For numerical analysis, $R$ is a random $3\times3$ real orthogonal matrix, chosen uniformly from the set of all $3\times3$ real orthogonal matrices, $O(3)$. A complex $R$ would introduce additional $CP$ phases, which we do not consider. The Casas--Ibarra parameterization then gives $|y|^2\sim32\pi^2 m_\nu/|f_i|$, where $m_\nu$ denotes the light-neutrino mass scale. Therefore, a small $|\lambda_5|$ implies a large $|y|$.

\subsection{Dark matter phenomenology}
\label{sec:dm_phenomenology}

In the scotogenic model, the DM candidate is the lightest $\mathbb Z_2$-odd particle. It is the lightest right-handed neutrino $N_1$ in the $N_1$-light hierarchy, with heavy $\eta$ and $N_{2,3}$, and in the three-light-neutrino hierarchy, with heavy $\eta$ and nearly degenerate $N_{1,2,3}$; it is the CP-even neutral scalar $\eta_R$ of the inert doublet in the $\eta$-light hierarchy, with heavy $N_i$. The two cases require different treatments: for the fermionic DM, integrating out $\eta$ generates a tree-level four-fermion operator that governs annihilation, and the relic density is treated analytically below; while for the scalar DM, annihilation is mediated by SM particles, and the relic density is computed numerically with \texttt{MicrOMEGAs} in \cref{sec:num_ana}.

\subsubsection{$N_1$-light scenario}

In the hierarchy $m_\eta,\,m_{N_2},\,m_{N_3}\gg m_{N_1}$, integrating out $\eta$ and heavy neutrinos $N_{2,3}$ generates the only dimension-six four-fermion operator at tree level,
\begin{align}
\mathcal{L}_{\mathrm{EFT}}^{(6)} 
\supset -\frac{y_{p1}  y^*_{r1} }{2m_\eta^2}\,
\bigl(\bar{L}_p\gamma^\mu L_r\bigr)
\bigl(\bar{N}_1\gamma_\mu P_R N_1\bigr),
\label{eq:CLN_wilson}
\end{align}
with $p,r$ lepton-flavor indices. Because $N_1$ is Majorana, the vector part of $\bar N_1\gamma_\mu P_R N_1$ vanishes identically and only the axial current $\tfrac12\bar N_1\gamma_\mu\gamma_5N_1$ survives. The relic density is controlled by the annihilation processes $N_1N_1\to \ell^+_\alpha\ell^-_\beta$ and $N_1N_1\to \nu_\alpha\bar\nu_\beta$, where $\alpha,\beta$ can be any lepton flavor. The resulting axial-vector interaction gives a purely $p$-wave annihilation cross section, $\sigma v_{\rm rel}=b\,v_{\rm rel}^2$, with
\begin{align}
b&=\frac{m_{N_1}^2}{6\pi}\sum_{p,r}\left|C_{LN}^{pr}\right|^2
=\frac{m_{N_1}^2}{24\pi}\,\frac{y_1^4}{m_\eta^4},
\\
y_1^2
&=[y^\dagger y]_{11} =\sum_{\alpha=e,\mu,\tau} y_{\alpha 1} y_{\alpha 1}^*.
\label{eq:b_EFT}
\end{align}
Following the standard freeze-out treatment, the thermally averaged cross section is $\langle\sigma v_{\rm rel}\rangle = a +b \langle v_{\rm rel}^2\rangle$ with $a=0$ for $p$-wave annihilation. Since $\langle v_{\rm rel}^2\rangle=6T/m_{N_1}=6/x$, with $x\equiv m_{N_1}/T\gg1$, the averaged cross section then becomes $6b/x$. The standard freeze-out solution then reads~\cite{Kubo:2006yx}
\begin{align}
x_f &= \ln\!\left[
\frac{0.0764\,c\,(2+c)\,M_{\rm Pl}\,m_{N_1}\,(6b/x_f)} {\sqrt{g_*\,x_f}}
\right],\\
\Omega h^2 &= \frac{1.07\times10^{9}\,{\rm GeV}^{-1}}{M_{\rm Pl}}\, 
\frac{x_f}{\sqrt{g_*}}\, \frac{x_f}{3b},
\label{eq:Omegah2_general}
\end{align}
with $M_{\rm Pl}=1.22\times10^{19}\,{\rm GeV}$. $g_*$ is the effective number of relativistic degrees of freedom, and $c\simeq0.5$ is a numerical constant. Substituting \cref{eq:b_EFT} yields the EFT prediction
\begin{align}
\Omega h^2 \simeq 9.86\times10^{-8} \, \left(\frac{x_f}{20}\right)^{2}
\left(\frac{80}{g_*}\right)^{1/2} \frac{m_\eta^4}{y_1^4\,m_{N_1}^2},
\label{eq:Omegah2_y1}
\end{align}
with masses in units of GeV. The relic abundance scales as $y_1^{-4}$, so the LFV bounds on $y$ propagate directly into $\Omega h^2$: reducing $y_1$ to satisfy the upper bound on the decay $\mu\to e\gamma$ will push $\Omega h^2$ well above the Planck measured value; see \cref{sec:num_lightN1} for discussions.

The dominant spin-independent coupling of $N_1$ to nucleons arises from the dimension-five operator obtained from the one-loop hard-region matching,
\begin{align}
\mathcal{O}_{NH,5}^{11} &= (H^\dagger H)(\overline{N_1} N_1),
\notag\\
\mathcal{C}_{NH,5}^{11} &=
-\frac{1}{16\pi^2}\,\frac{m_{N_1}}{4 m_\eta^2}\,(2\lambda_3+\lambda_4)\,y_1^2,
\label{eq:NH5_operator}
\end{align}
where we have dropped the flavor-trace term $[y^\dagger Y_e Y_e^\dagger y]_{11}$, because it is suppressed by the charged-lepton Yukawa couplings squared. After electroweak symmetry breaking, $H^\dagger H\to\frac12(v+h)^2$, the operator generates an effective $h\bar N_1N_1$ vertex.
The $t$-channel diagrams mediated by the Higgs boson generate the following amplitude for the DM-quark scattering $N_1(p_1)q(p_2)\to N_1(p_1')q(p_2')$,
\begin{align}
i\mathcal M
= (iC_{NH,5}^{11}v)\left(-i\frac{m_q}{v}\right)\frac{i}{t-m_h^2}
\bar u_{N_1}u_{N_1}\bar u_qu_q,
\label{eq:SI_amplitude}
\end{align}
where $m_h$ is the Higgs mass and $u_{N_1},u_q$ are the corresponding spinors. The quark flavor $q$ is summed over all six flavors. $m_q$ denotes the mass of $q$ and $t=(p_1-p_1')^2$.
Since the momentum transfer $|\vec q|$ in direct detection is much smaller than $m_h$, we have $|t|\sim|\vec q|^2\ll m_h^2$. The Higgs propagator can therefore be approximated as $1/(t-m_h^2)\simeq-1/m_h^2$, i.e. the amplitude is evaluated in the limit $t\to0$. The amplitude then reduces to $\mathcal M=-C_{NH,5}^{11}m_q\bar u_{N_1}u_{N_1}\bar u_qu_q/m_h^2$.

The amplitude above is written at the quark level, with the quark flavors summed over. Direct detection experiments, however, set constraints on cross sections for DM--nucleon scattering, so the quark bilinear $\sum_q m_q\bar qq$ must be replaced by its nucleon matrix element. At zero momentum transfer, $\langle N|\sum_q m_q\bar qq|N\rangle=f_Nm_{\rm nuc}$, where $f_N\simeq0.30$~\cite{Cline:2013gha} is the effective Higgs--nucleon coupling and $m_{\rm nuc}=0.939$ GeV is the average nucleon mass. Here, $N$ denotes a generic nucleon. The effective couplings of the proton and neutron differ by a few percent, and we neglect this difference. This matrix element encodes the nonperturbative quark content of the nucleon. After this replacement, the quark spinors drop out, and the $N_1$--nucleon amplitude becomes $\mathcal M_N=-C_{NH,5}^{11}f_Nm_{\rm nuc}\bar u_{N_1}u_{N_1}/m_h^2$. The spin-independent cross section for DM--nucleon scattering at zero momentum transfer then takes the form
\begin{align}
\sigma_{\rm SI} &= \frac{4}{\pi}\mu^2
\left| \frac{C_{NH,5}^{11}}{m_h^2}f_Nm_{\rm nuc} \right|^2 
\notag \\
&= \frac{4}{\pi}\mu^2f_N^2m_{\rm nuc}^2
\left[ \frac{y_1^2m_{N_1}(2\lambda_3+\lambda_4)}
{64\pi^2m_h^2m_\eta^2} \right]^2,
\label{eq:sigmaSI_N1}
\end{align}
where $\mu=m_{N_1}m_{\rm nuc}/(m_{N_1}+m_{\rm nuc})$ is the DM--nucleon reduced mass. 

\subsubsection{Three-light-neutrino scenario}

In the hierarchy $m_\eta\gg m_{N_1},m_{N_2},m_{N_3}$, all three right-handed neutrinos are light compared to 
$\eta$, and we take $N_1$ as the DM candidate. 
$N_2$ and $N_3$ are assumed to be nearly degenerate with $N_1$, with $m_{N_2},m_{N_3}>m_{N_1}$, so that they are not Boltzmann suppressed at freeze-out and $N_iN_j$ coannihilation is efficient. The tree-level matching yields the four-fermion operator of \cref{eq:tree_3light}, with the generation indices $s,t$ running over the three light states. This operator mediates 
$N_iN_j\to\ell_\alpha \bar\ell_\beta$ and $N_iN_j\to\nu_\alpha \bar\nu_\beta$. For $i=j$, the vector current $\bar N_i\gamma^\mu N_i$ vanishes identically for a Majorana fermion, and the surviving axial-vector amplitude is $p$-wave; hence $a_{ii}=0$, while $b_{ii}\neq0$. 
Neglecting the lepton masses and writing $\sigma_{ij}v_{\rm rel}=a_{ij}+b_{ij}v_{\rm rel}^2$, which sums over all final-state configurations due to $N_i N_j$ annihilation, we obtain 
\begin{subequations}
\begin{align}
a_{ij} &= \frac{m_{N_i}m_{N_j}}{64\pi m_\eta^4}
\sum_{p,r} \left|y_{jr}^*y_{pi}-y_{ir}^*y_{pj}\right|^2, \qquad i\ne j,
\label{eq:a_ij_three}\\
b_{ij} &= \frac{m_{N_i}m_{N_j}}{24\pi m_\eta^4} \sum_{p,r} \left|y_{jr}^*y_{pi}+y_{ir}^*y_{pj}\right|^2, \qquad i\ne j,
\label{eq:b_ij_three}\\
a_{ii}&=0 , \qquad b_{ii} = \frac{m_{N_i}^2}{24\pi m_\eta^4}\sum_{p,r}\left|y_{pi}y_{ir}^*\right|^2.
\label{eq:b_ii_three}
\end{align}
\end{subequations}

In the nearly degenerate limit $m_{N_1}\simeq m_{N_2}\simeq m_{N_3}$, $N_2$ and $N_3$ are not Boltzmann suppressed and can participate in coannihilation. The channels with $i\ne j$  have nonzero $s$-wave amplitudes $a_{ij}$, whereas the $i=j$ channels have $a_{ii}=0$ and are $p$-wave suppressed.
Since $v^2\sim1/x =T/m_{N_1}\ll 1$ at freeze-out, the $i\ne j$ channels can dominate DM annihilation due to their $s$-wave nature. The coannihilation is captured by the Griest--Seckel effective cross section~\cite{Griest:1990kh}
\begin{align}
\langle\sigma v\rangle_{\rm eff}
=& \frac{1}{g_{\rm eff}^2}\, \sum_{i,j} g_i\,g_j\, \bigl(a_{ij}+6b_{ij}/x\bigr)
\nonumber\\
&\times
(1+\Delta_i)^{3/2}(1+\Delta_j)^{3/2}\, e^{-x(\Delta_i+\Delta_j)},
\label{eq:sigmav_eff_three}
\end{align}
where $g_i=2$ denotes the two spin degrees of freedom of the Majorana particle, $\Delta_i\equiv(m_{N_i}-m_{N_1})/m_{N_1}$, $x=m_{N_1}/T$, and $g_{\rm eff}=\sum_i g_i(1+\Delta_i)^{3/2}e^{-x\Delta_i}$.
Similarly, we write $\langle\sigma v\rangle_{\rm eff}= a_{\rm eff} + b_{\rm eff} v^2$. 
In the degenerate case with $m_{N_1}=m_{N_2}=m_{N_3}$, we have $a_{\rm eff}=\tfrac19\sum_{i\ne j}a_{ij}$ and $b_{\rm eff}=\tfrac19\sum_{i,j}b_{ij}$, and the relic density follows from
\begin{align}
\Omega h^2
&= \frac{1.07\times10^{9}\,{\rm GeV}^{-1}}{M_{\rm Pl}}
\frac{x_f}{\sqrt{g_*}}\, \frac{1}{a_{\rm eff}+3b_{\rm eff}/x_f},
\label{eq:Omegah2_three}\\
x_f &= \ln\!\left[ \frac{0.038\,g_{\rm eff}\,c(2+c)M_{\rm Pl} m_{N_1}(a_{\rm eff}+6b_{\rm eff}x_f^{-1})} {\sqrt{g_*\,x_f}} \right],
\notag
\end{align}
Both the new $s$-wave term $a_{\rm eff}$ and the coherent $p$-wave interference in $b_{\rm eff}$, with $b_{ij}$ reaching $4b_{ii}$ in the equal-Yukawa limit, act to lower $\Omega h^2$, allowing a sizable part of the parameter space to reproduce the observed abundance via coannihilation.

\subsection{Lepton flavor violation}
\label{sec:lfv}

LFV is one of the most sensitive probes of the flavor structure of the Yukawa matrix. In the scotogenic model, it is generated at one loop by the exchange of the $\mathbb Z_2$-odd scalar $\eta$ and the Majorana neutrinos $N_i$. 
The resulting topologies fall into two classes: penguin and box topologies~\cite{Toma:2013zsa}. In the penguin diagrams, the dominant contributions to charged lepton flavor violation come from the photon penguin, with the photon attached to the charged $\eta$ or charged-lepton line. These diagrams produce two form factors: the chirality-flipping dipole amplitude ($A_D$), which dominates $\ell_\alpha\to\ell_\beta\gamma$, and the non-dipole amplitude ($A_{ND}$), which enters the penguin contributions to 
$\ell_\alpha\to3\ell_\beta$ and $\mu$-$e$ conversion. 
The $Z$-penguin, which shares the same form factor $A_{ND}$ as the photon-penguin, contributes to $Z\to\ell_\alpha\ell_\beta$.
The Higgs-penguin amplitude $A_h$, induced by the $\lambda_3$ coupling of the Higgs to the $\eta$ loop, governs $h\to\ell_\alpha\ell_\beta$.
The box diagrams, containing two $N_i$ and two $\eta$ propagators, generate the four-lepton contact amplitude $B$, which contributes to $\ell_\alpha\to3\ell_\beta$. 
Their explicit expressions are collected in Appendix~\ref{app:lfv}.

The branching ratio for $\ell_\alpha\to\ell_\beta\gamma$ is dominated by the dipole amplitude $A_D$~\cite{Toma:2013zsa}:
\begin{align}
\text{Br}(\ell_\alpha \to \ell_\beta\gamma) = \frac{3(4\pi)^3\alpha}{4G_F^2} |A_D|^2 
\text{Br}(\ell_\alpha \to \ell_\beta \nu_\alpha \bar{\nu}_\beta),
\end{align}
where $\text{Br}(\ell_\alpha \to \ell_\beta \nu_\alpha \bar{\nu}_\beta)$ is the branching fraction of the corresponding leptonic decay in the SM, and $\alpha$ is the fine structure constant.
The branching ratio for $\ell_\alpha\to3\ell_\beta$ reads~\cite{Kuno:1999jp,Arganda:2007jw}:
\begin{align}
&\text{Br}(\ell_\alpha \to 3\ell_\beta)
\notag\\
=\,&\frac{3(4\pi)^2\alpha^2}{8G_F^2}
\Big[ |A_{ND}|^2 +\frac{1}{6}|B|^2+ |A_D|^2 
\big( \frac{16}{3} \ln\frac{m_{\ell_\alpha}}{m_{\ell_\beta}} - \frac{22}{3} \big)  
\notag\\
& + 2\text{Re}\big( -2A_{ND}^*A_D + \frac{1}{3}A_{ND}^*B - \frac{2}{3}A_D^*B\big) \Big] 
\notag\\
&\times \text{Br}(\ell_\alpha \to \ell_\beta \nu_\alpha \bar{\nu}_\beta).
\end{align}

Although the current SINDRUM II limit on gold is stronger, we consider titanium because it is the target of the projected PRISM/PRIME search and thus provide the relevant future sensitivity. The $\mu$-$e$ conversion rate in titanium is given by~\cite{Kuno:1999jp,Arganda:2007jw}
\begin{align}
\text{CR}(\mu-e,\text{Ti}) =& \frac{m_\mu^5 G_F^2 \alpha^3 Z_{\text{eff}}^4 F_p^2}{8\pi^2 Z \Gamma_{\text{capt}}}   \nonumber \\
&\times \big|(Z+N)g_{LV}^+ + (Z-N)g_{LV}^- \big|^2,
\end{align}
where $G_F$ is the Fermi constant, 
and  
\begin{align}
g_{LV}^\pm = \frac{1}{2}\sum_{q=u,d,s} \left(g_{LV(q)} G_V^{(q,p)} \pm g_{LV(q)} G_V^{(q,n)}\right),
\end{align}
with $G_V^{(u,p)}=G_V^{(d,n)}=2$, $G_V^{(d,p)}=G_V^{(u,n)}=1$~\cite{Arganda:2007jw}. The dominant contribution arises from the photon penguin, with
\begin{align}
g_{LV(q)} \approx g_{LV(q)}^\gamma = \frac{\sqrt{2}}{G_F} e^2 Q_q (A_{ND} - A_D),
\end{align}
where $Q_q$ is the electric charge of quark $q$. For Ti ($Z=22$, $N=26$), the relevant parameters are $Z_{\text{eff}}=17.6$, $F_p=0.55$, and $\Gamma_{\text{capt}}=2.59\times10^{6}~\text{s}^{-1}$.

The LFV branching ratios of the $Z$ and Higgs bosons are~\cite{Hundi:2022iva}
\begin{align}
\text{Br}(Z \to \ell_\alpha \ell_\beta) =\,& \frac{g_2^2}{c_W^2} \left(s_W^2 - \frac{1}{2}\right)^2 \frac{m_Z^5}{12\pi \Gamma_Z} \left| A_{ND} \right|^2, \\
\text{Br}(h \to \ell_\alpha \ell_\beta) =\,& \frac{(\lambda_3 v)^2 m_h}{4\pi \Gamma_h} (m_{\ell_\alpha}^2 + m_{\ell_\beta}^2) \left| A_h \right|^2,
\end{align}
where $s_W$ is the sine of the Weinberg angle, 
and $\lambda_3 v$ is the Higgs--$\eta$--$\eta$ coupling that enters the SM-like $h\ell_\alpha\ell_\beta$ vertex.
$\Gamma_Z$ and $\Gamma_h$ are respectively the decay widths of $Z$ and $h$.

The three muon channels---$\mu\to e\gamma$, $\mu\to 3e$, and $\mu$-$e$ conversion in nuclei---provide the most stringent probes of the flavor structure of $y$. We impose the current 90\% CL bounds from MEG~II~\cite{MEGII:2025gzr}, SINDRUM~\cite{BELLGARDT19881}, and SINDRUM~II~\cite{DOHMEN1993631} on every point of the numerical scan; these bounds are collected in Table~\ref{tab:bounds} of App.~\ref{app:exp_bounds}. We also show the projected reach of MEG~II~\cite{MEGII:2018kmf}, Mu3e~\cite{ARNDT2021165679}, and PRISM/PRIME~\cite{Alekou:2013eta}.

\section{Numerical analysis}
\label{sec:num_ana}

In this section, we derive constraints on the parameter space in the scotogenic model by employing the matching results and the processes detailed in the previous sections, including both current experimental bounds and projected future sensitivities. We consider the three mass hierarchies in turn: the light-$N_1$ scenario in \cref{sec:num_lightN1}, the three-light-neutrino scenario in \cref{sec:num_threeLight}, and the light-$\eta$ scenario in \cref{sec:num_lightEta}.

The input parameters are sampled separately for each scenario.
However, in all three scenarios we use the same neutrino parameters: the measured neutrino oscillation inputs are listed in \cref{tab:neutrino_osc}; 
a uniform scan of the Dirac CP phase, $\delta_{CP}$, over $[0^\circ,360^\circ]$;
a scan of the lightest neutrino mass, $m_{\nu_1}$, over $10^{-6}$--$10^{-1}\,\mathrm{eV}$;
and zero Majorana phases.
The scan ranges for the remaining parameters are given in \cref{tab:scan_rangesN} for the two fermionic scenarios and in \cref{tab:scan_rangeseta} for the light-$\eta$ scenario.
For each scenario, we generate random model-parameter points consistent with the assigned mass hierarchies, then reconstruct the Yukawa matrix $y$ using the Casas--Ibarra relation in \cref{eq:CI_inverse} with real $R$, as described in \cref{subsec:neutrino_mass}. 

We sample $\calO(10^{6})$ parameter points in each scenario and retain only those for which the Yukawa and quartic couplings satisfy the perturbativity bounds: $|y|,|\lambda_i|\le\sqrt{4\pi}$.
We then impose the current LFV bounds collected in \cref{tab:bounds} and use the surviving points to study the DM phenomenology. 
For the light-$N_1$ and light-$N_{1,2,3}$ scenarios, we calculate the relic density and the spin-independent cross section analytically using the EFT Wilson coefficients given in \cref{sec:dm_phenomenology}. 
For the light-$\eta$ scenario, we calculate both quantities using \texttt{MicrOMEGAs}~\cite{Alguero:2023zol}.

\begin{table}[t]
\centering
\renewcommand{\arraystretch}{1.2}
\begin{tabular}{c c c}
\hline
\multicolumn{3}{c}{$\nu$SMEFT scenario} \\
\hline
Parameters  & \textbf{$m_\eta,\,m_{N_2},\,m_{N_3}\gg m_{N_1}$} & \textbf{$m_\eta\gg m_{N_i}$} \\
\hline
$m_{N_1}$        & $10$ to $200$ GeV           & $10$ to $200$ GeV \\
$m_\eta$         & $500$ to $1000$ GeV         & $500$ to $1000$ GeV \\
$m_{N_2}$        & $500$ to $1000$ GeV         & $m_{N_1}$ to $m_{N_1}+10$ GeV \\
$m_{N_3}$        & $m_{N_2}$ to $1000$ GeV     & $m_{N_2}$ to $m_{N_2}+10$ GeV \\
$\lambda_2$      & $0$ to $\sqrt{4\pi}$        & $0$ to $\sqrt{4\pi}$ \\
$\lambda_3$      & $10^{-1}$ to $\sqrt{4\pi}$  & $10^{-1}$ to $\sqrt{4\pi}$ \\
$\lambda_4$      & $10^{-1}$ to $\sqrt{4\pi}$  & $10^{-1}$ to $\sqrt{4\pi}$ \\
$\lambda_5$      & $-10^{-10}$ to $-10^{-8}$   & $-10^{-10}$ to $-10^{-8}$ \\
\hline
\end{tabular}
\caption{Scanned parameter ranges for the light-$N_1$ (middle column) and three-light-$N_i$ (right column) scenarios.}
\label{tab:scan_rangesN}
\end{table}

\subsection{Light $N_1$ case in $\nu$SMEFT}
\label{sec:num_lightN1}

\begin{figure}[t]
\centering
\includegraphics[width=0.9\linewidth]{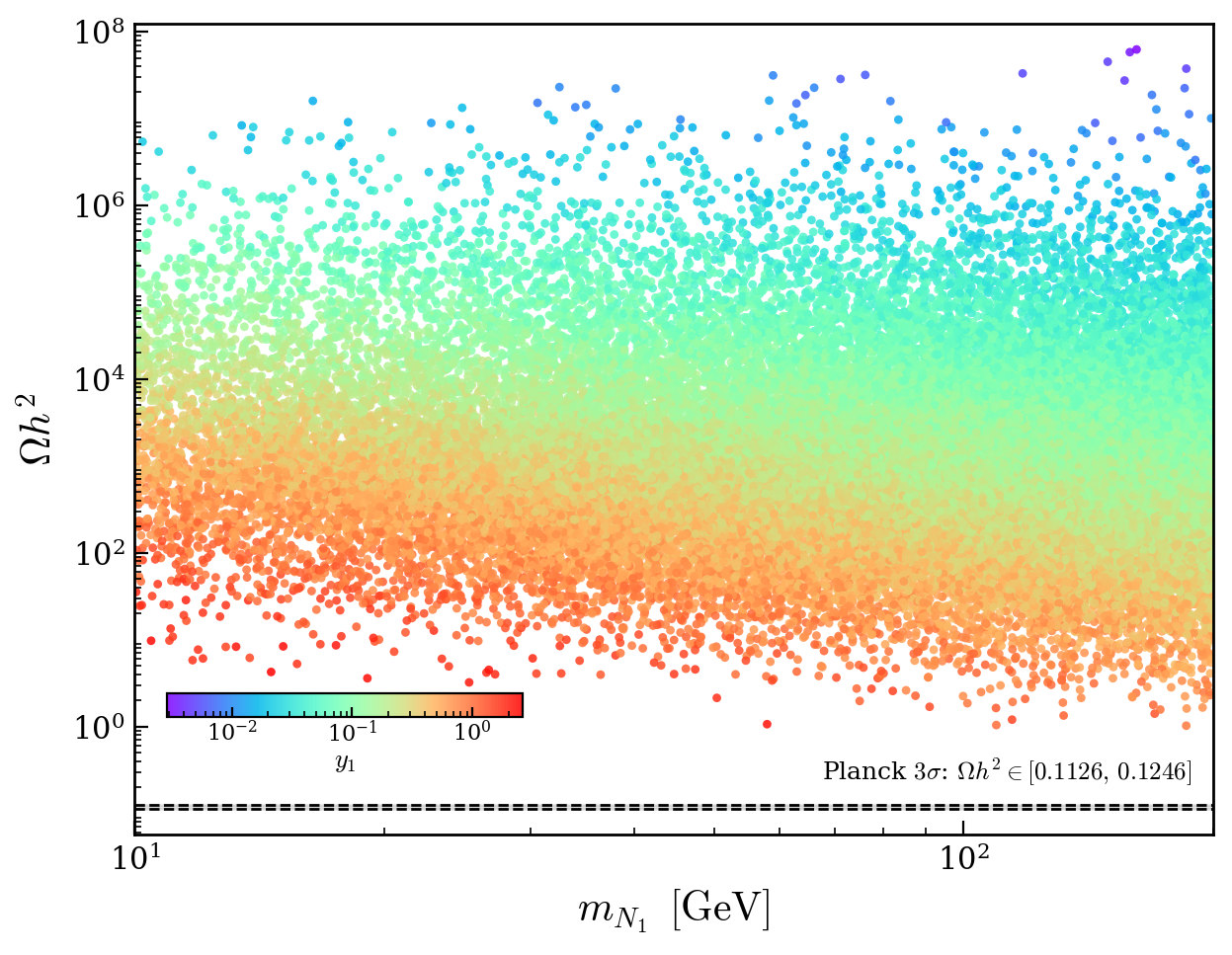}
\caption{The predicted relic density $\Omega h^2$ as a function of the DM mass $m_{N_1}$ in the scenario where only $N_1$ is light. The color coding represents the effective DM Yukawa coupling $y_1$ on a logarithmic scale.}
\label{fig:omega_vs_M1_lightN1}
\end{figure}

In the light-$N_1$ hierarchy, $m_\eta,m_{N_2},m_{N_3}\gg m_{N_1}$, so that the heavier states are Boltzmann suppressed at freeze-out and only $N_1$ remains in the thermal bath. The relic density is obtained from \cref{eq:Omegah2_y1}, and the LFV amplitudes are evaluated as described in \cref{sec:lfv}. 
The predicted relic density as a function of $m_{N_1}$ is shown in \cref{fig:omega_vs_M1_lightN1}, with the color indicating the value of $y_1=\sqrt{\sum_{\alpha}|y_{\alpha1}|^2}$, see \cref{eq:b_EFT}.
All points in \cref{fig:omega_vs_M1_lightN1} satisfy the current LFV bounds discussed in \cref{tab:bounds}, including $\ell_\alpha\to\ell_\beta\gamma$, $\ell_\alpha\to3\ell_\beta$, and $\mu$-$e$ conversion in nuclei. 
The relic density is clearly overproduced in this scenario: the predicted DM abundance at every parameter point lies well above the Planck value~\cite{Planck:2018vyg}.
This tension mainly arises from the $\mu\to e\gamma$ and $\mu\to3e$ constraints. These processes restrict the flavor structure of the Yukawa matrix and, in the scan, favor parameter points with smaller values of the effective coupling $y_1$.
Because the annihilation cross section $N_1N_1\to\ell\bar\ell$ scales as $y_1^4$, a smaller $y_1$ suppresses annihilation rate and causes DM to decouple earlier than the freeze-out temperature, resulting in a relic density well above the observed value.
Consequently, the light-$N_1$ scenario cannot account for the observed DM abundance.

\subsection{Light $N_{1,2,3}$ case in $\nu$SMEFT}
\label{sec:num_threeLight}

\begin{figure}[t]
\centering
\includegraphics[width=0.9\linewidth]{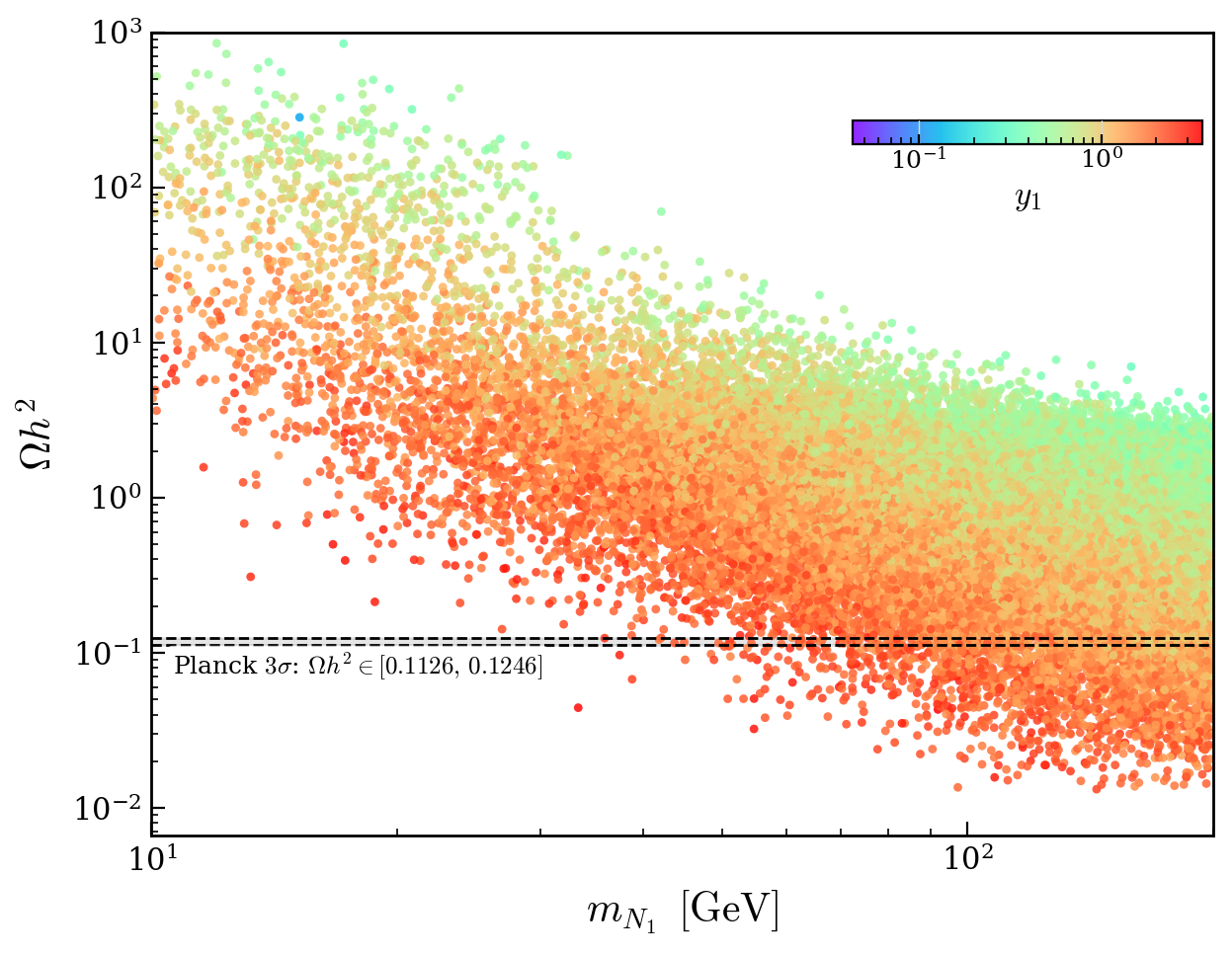}
\caption{Relic density $\Omega h^2$ versus the DM mass $m_{N_1}$ in the three-light-neutrino scenario. }
\label{fig:Omega_vs_M1y1}
\end{figure}

We now turn to the three-light-$N_i$ scenario, in which all three right-handed neutrinos are light and nearly degenerate. 
In this case, coannihilation channels open up and substantially affect DM production.  
We show the resulting DM abundance as a function of DM mass in \cref{fig:Omega_vs_M1y1}, based on the parameter samples listed in the right column of \cref{tab:scan_rangesN}.
In contrast to \cref{fig:omega_vs_M1_lightN1},
the DM relic density is significantly reduced relative to the single-$N_1$ case. 
This occurs because we have chosen $m_{N_2}$ and $m_{N_3}$  in narrow windows above $m_{N_1}$ such that the coannihilation becomes efficient. As a result, a sizable fraction of the scanned points satisfy the stringent LFV bounds and fall inside the Planck $3\sigma$ interval $\Omega h^2\in[0.1126,0.1246]$. This effect becomes stronger at larger $m_{N_1}\sim\calO(100\,\text{GeV})$. Since the mass difference has been fixed to be less than 10 GeV, the relative mass splitting $\Delta_i=(m_{N_i}-m_{N_1})/m_{N_1}$ decreases with $m_{N_1}$, making coannihilation more efficient and consequently lowering $\Omega h^2$.
The color of each point indicates the value of the effective coupling $y_1$, which increases as the relic density decreases, as expected.

\begin{figure}[t]
\centering
\includegraphics[width=0.9\linewidth]{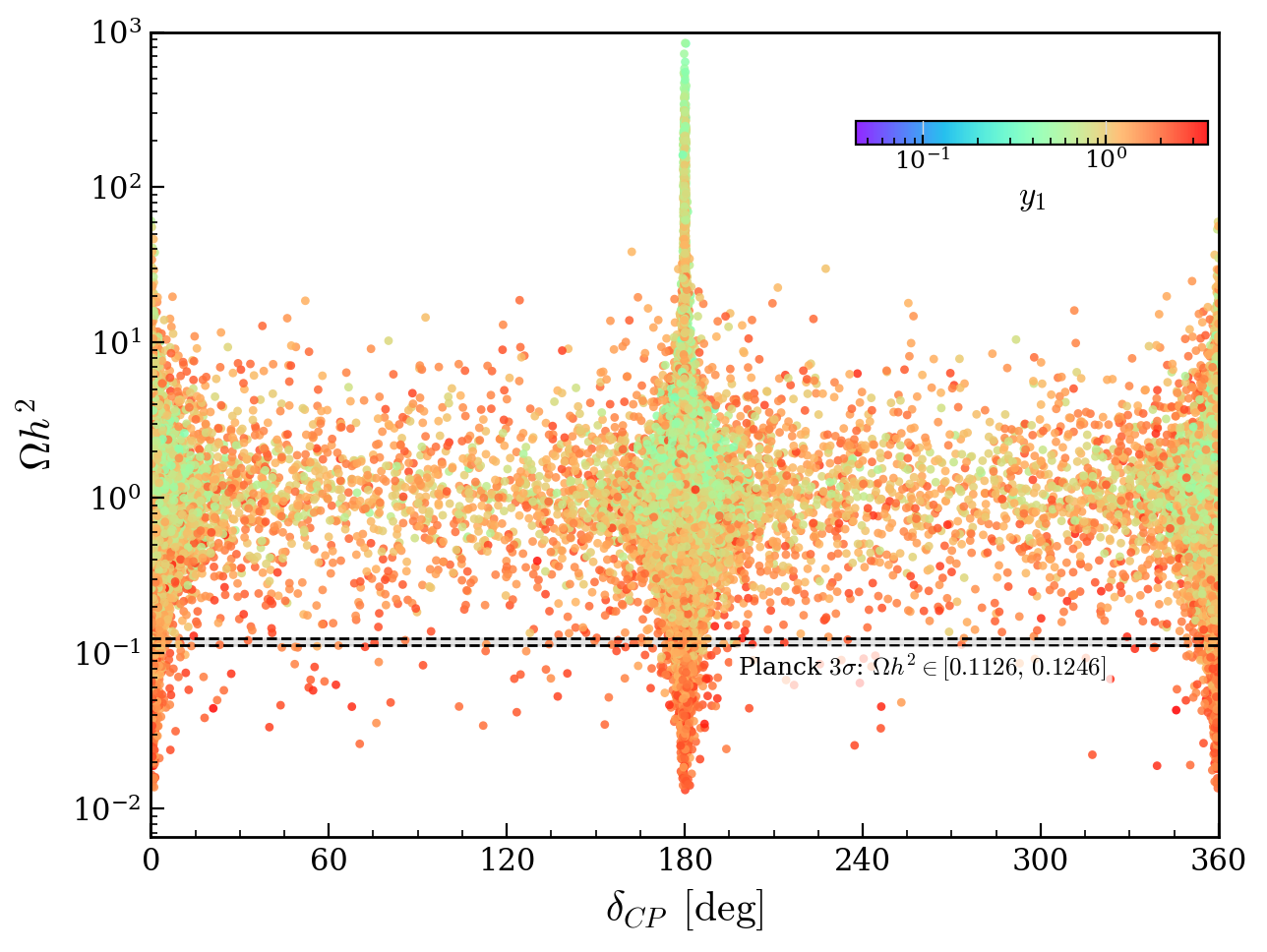}
\caption{Relic density $\Omega h^2$ versus the Dirac CP-violating phase $\delta_{CP}$ in the three-light-neutrino scenario. }
\label{fig:Omega_vs_deltaCP}
\end{figure}

\Cref{fig:Omega_vs_deltaCP} shows the relic density as a function of the Dirac CP-violating phase $\delta_{CP}$, with the Majorana phases fixed to $\alpha_{21}=\alpha_{31}=0$. The points cluster around $\delta_{CP}=0^\circ$ and $180^\circ$, the two CP-conserving values. At these values, the PMNS matrix is real. 
Together with the real rotation matrix $R$, this implies that the Yukawa matrix is also real, so the LFV amplitudes $A\propto\sum_i y_{i\alpha}^*y_{i\beta}f_i$ have no imaginary part. Away from these values, the amplitudes can develop imaginary parts comparable to the real parts. For a fixed real part, this increases $|A|^2$. Although individual points can experience destructive interference, the LFV bounds set upper limits on $|A|^2$, so the surviving samples prefer small imaginary parts and cluster near the CP-conserving values. A similar pattern is expected for nonzero Majorana phases, since the LFV limits again favor configurations with smaller imaginary Yukawa components.

\begin{figure}[t]
\centering
\includegraphics[width=0.9\linewidth]{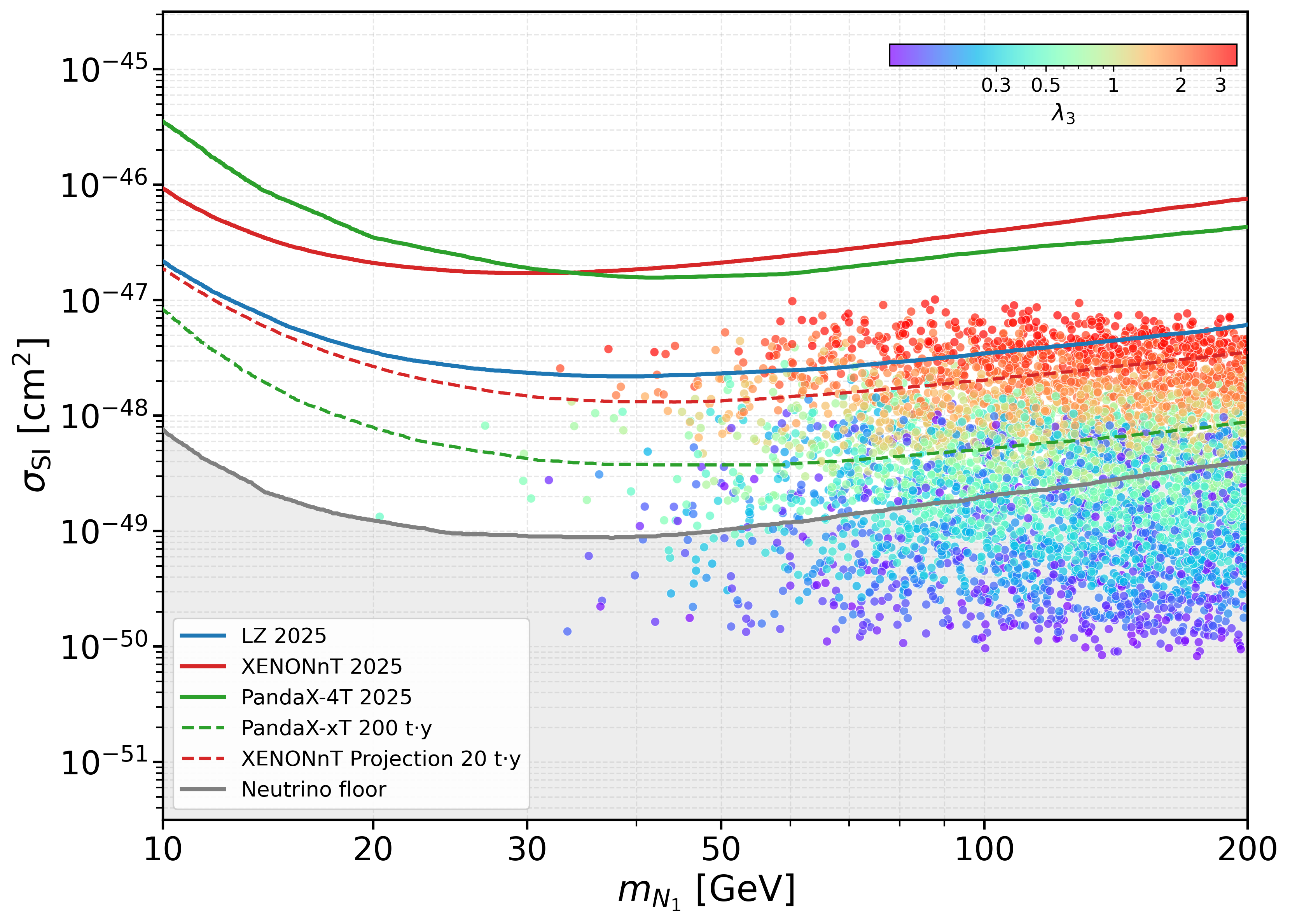}
\caption{Spin-independent DM--nucleon cross section $\sigma_{\mathrm{SI}}$ versus the DM mass $m_{N_1}$ in the three-light-neutrino hierarchy. All points satisfy the LFV bounds and lie within the Planck 3$\sigma$ interval. The color of each point indicates the quartic coupling $\lambda_3$. Solid curves show the current 90\% C.L. upper limits from LZ~2025~\cite{LZ:2024zvo}, XENONnT~2025~\cite{XENON:2025vwd}, and PandaX-4T~2025~\cite{PandaX:2024qfu}, while the dashed curves represent the projected sensitivities of PandaX-xT (200~t$\cdot$y)~\cite{PANDA-X:2024dlo} and XENONnT (20~t$\cdot$y)~\cite{XENON:2020kmp}. The gray shaded band represents the neutrino floor.}
\label{fig:sigmaSI_vs_M123}
\end{figure}

In \cref{fig:sigmaSI_vs_M123}, we show the spin-independent DM-nucleon cross section $\sigma_{\rm SI}$ as a function of $m_{N_1}$ for all points that satisfy both relic-density and current LFV constraints. 
As can be seen, all these points satisfy the current PandaX-4T bound~\cite{PandaX:2024qfu}. 
The color of each point denotes the value of $\lambda_3$, which controls the DM-quark coupling through the Higgs mediator.
Points with larger $\lambda_3$ correspond to larger cross sections. Although $\lambda_3$ is varied up to the perturbativity limit $\sqrt{4\pi}$, the current LZ 2025 limit~\cite{LZ:2024zvo}, which is the most stringent, still does not exclude the majority of points. The projected reach of PandaX-xT (XENONnT) will probe values of $\lambda_3\gtrsim1 (0.3)$, excluding a significant part of the currently allowed parameter space.

\begin{figure}[t]
\centering
\includegraphics[width=0.9\linewidth]{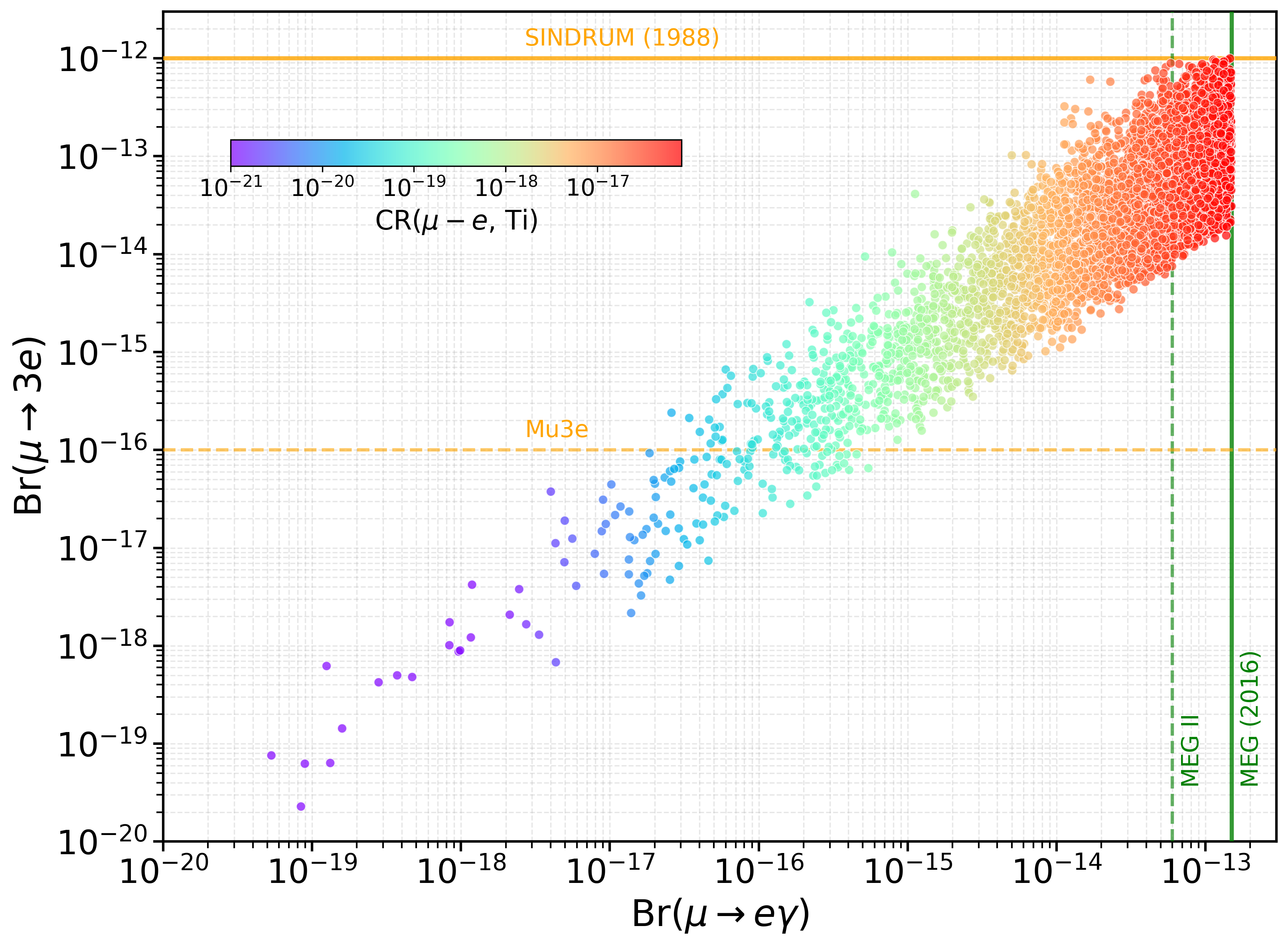}
\caption{Correlation of Br($\mu\to 3e$) and Br($\mu\to e\gamma$) in the three-light-neutrino scenario. The color of each point indicates the $\mu$--$e$ conversion rate in titanium. Solid curves mark the current 90\% C.L. upper limits from MEG II (2025) for $\mu\to e\gamma$~\cite{MEGII:2025gzr} and SINDRUM (1988) for $\mu\to 3e$~\cite{BELLGARDT19881}, while the dashed curves represent the projected sensitivities of MEG II~\cite{MEGII:2018kmf} and Mu3e~\cite{ARNDT2021165679}.}
\label{fig:mueg_vs_mu3e}
\end{figure}

\Cref{fig:mueg_vs_mu3e} shows the correlation between Br($\mu\to3e$) and Br($\mu\to e\gamma$) for all points satisfying the DM relic density requirement and current direct detection bound. The $\mu$-$e$ conversion rate in titanium is indicated by the color bar.
Both $\mu\to e\gamma$ decay and $\mu$-$e$ conversion are dominated by the same dipole operator, whose coefficient is proportional to $\sum_i y^*_{i\mu}y_{ie}$.
Under dipole dominance, the ratio of the two rates is therefore fixed, leading to the positive correlation between these two processes. 
From the current $\mu\to e\gamma$ bound~\cite{MEGII:2025gzr}, the predicted $\mu$-$e$ conversion rate in titanium is below approximately $8\times10^{-17}$, leaving a sizable number of points within the reach of the projected PRISM/PRIME sensitivity of $\sim10^{-18}$~\cite{Alekou:2013eta}. The $\mu\to3e$ process is also dominated by the dipole contribution, with the contact terms involving four Yukawa couplings remaining subdominant. Consequently, 
Br($\mu\to3e$) and Br($\mu\to e\gamma$) also exhibit an approximately linear correlation in the log-log plane. The future Mu3e experiment will reach a sensitivity of $\mathcal O(10^{-16})$, probing a significant fraction of surviving points.

\subsection{Light $\eta$ case in $\eta$SMEFT}
\label{sec:num_lightEta}

\begin{table}[t]
\centering
\begin{tabular}{cc}
\hline
\multicolumn{2}{c}{$\eta$SMEFT scenario} 
\\
\hline
Parameters  & Range
\\
\hline
$M_R$ & $10$ to $200$ GeV \\
$m_{N_1}$ & $5 \times 10^2$ to $10^4$ GeV \\
$m_{N_2}$ & $m_{N_1}$ to $10^4$ GeV \\
$m_{N_3}$ & $m_{N_2}$ to $10^4$ GeV \\
$\lambda_2$ & $0$ to $\sqrt{4\pi}$ \\
$\lambda_L = (\lambda_3+\lambda_4+\lambda_5)/2$ & $10^{-5}$ to $1$ \\
$\lambda_4$ & $10^{-3}$ to $1$ \\
$\lambda_5$ & $-1$ to $-10^{-3}$ \\
\hline
\end{tabular}
\caption{Parameter ranges for the numerical scan in the light-$\eta$ scenario.}
\label{tab:scan_rangeseta}
\end{table}

Finally, we analyze the light-$\eta$ scenario, in which the scalar DM candidate is the lighter neutral component $\eta_R$, whose mass $M_R$ [see \cref{eq:Msqrd}] is chosen in the range 10--200 GeV. Together with neutrino oscillation data at the $1\sigma$ level, we perform a random scan over the model parameters within the ranges listed in \cref{tab:scan_rangeseta}, 
subject to perturbativity of the Yukawa and quartic couplings ($|y|,|\lambda_i|\le\sqrt{4\pi}$), and the LEP~II lower bound on the charged scalar mass $M_{\eta^\pm}\ge100$ GeV~\cite{Avila:2021mwg,ParticleDataGroup:2024cfk}.
Note that negative values are chosen for $\lambda_5$, so that $\eta_R$ is lighter than $\eta_I$ to be a successful DM candidate.
The DM phenomenology depends mainly on $M_R$ and an effective scalar coupling $\lambda_L$, defined as $\lambda_L=(\lambda_3+\lambda_4+\lambda_5)/2$.
The masses of $\eta_I$ and $\eta^\pm$, as well as the coannihilation channels, are determined by $\lambda_{3,4,5}$, see \cref{eq:Msqrd}. 
For the chosen parameters in \cref{tab:scan_rangeseta}, the LFV bounds can be easily satisfied because $|f_i|\propto|\lambda_5|$, where $f_i$ is the function entering into neutrino mass matrix defined in \cref{eq:Mnu_etalight,eq:hatfN}. A larger $|\lambda_5|$  increases $|f_i|$ and hence decreases $|y|\propto|f_i|^{-1/2}$, so that the Yukawa couplings obtained from the Casas--Ibarra procedure remain small enough. Since the dominant LFV amplitudes scale as $y^2$, the corresponding rates scale roughly as $|\lambda_5|^{-2}$ and are therefore suppressed for the sampled value in \cref{tab:scan_rangeseta}, which is much larger than those used in  
\cref{tab:scan_rangesN}.

\begin{figure}[t]
\centering
\includegraphics[width=0.9\linewidth]{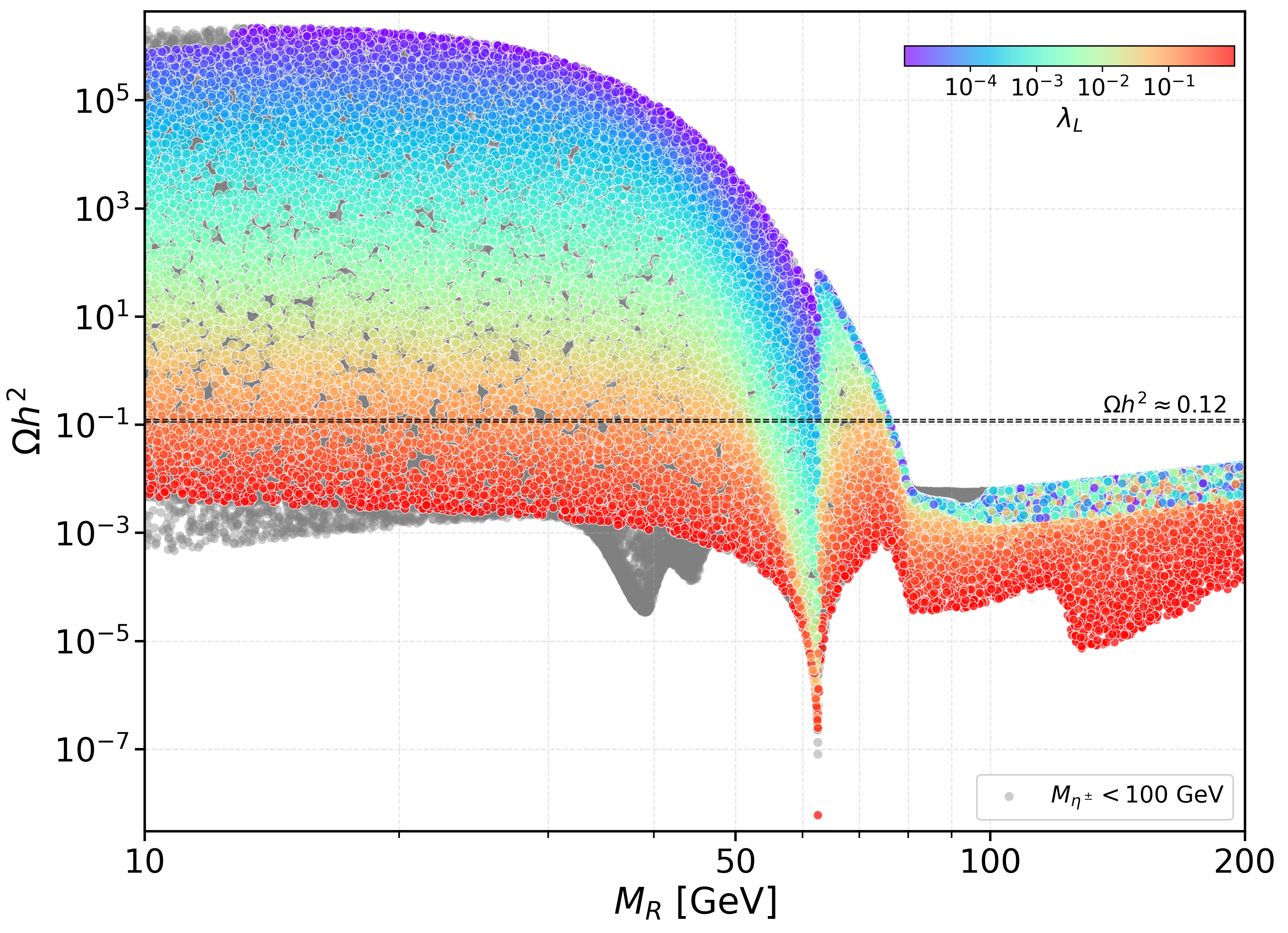}
\caption{Relic density $\Omega h^2$ as a function of the DM mass $M_R$ in the light-$\eta$ scenario. Gray points correspond to parameter sets with $M_{\eta^\pm} < 100\;\text{GeV}$, which are excluded by LEP~II searches. Colorful points satisfy $M_{\eta^\pm} \ge 100~\text{GeV}$, with color bar denoting the value of the Higgs--DM coupling $\lambda_L = (\lambda_3+\lambda_4+\lambda_5)/2$. }
\label{fig:omega_vs_MR}
\end{figure}

\Cref{fig:omega_vs_MR} shows the DM relic density as a function of $M_R$ for all scanned points that satisfy the perturbativity requirement and the LFV bounds. 
As observed, $\Omega h^2$ exhibits a pronounced minimum at $M_R\approx62.5~\text{GeV}\approx m_h/2$, which we refer to as the resonance valley. This is a direct consequence of the resonant enhancement of the $\eta_R\eta_R\to h^*\to f\bar f$ cross section by the $s$-channel Higgs exchange contribution, which drives $\Omega h^2$ sharply down for a larger $\lambda_L$.
In other words, a small $\lambda_L$ is required to match the observed DM relic density, as shown by the points in colder color. Above the resonance but below $M_R\sim 76~\text{GeV}$, the annihilation cross section decreases, so a larger $\lambda_L$ is required to match the observed abundance as $M_R$ increases in this region.
Near $M_R\sim 76\,\text{GeV}$, the off-shell $WW^*$ channel becomes effective and a smaller $\lambda_L$ is required again to match the observed relic abundance. The viable region ends when $M_R\gtrsim 76$ GeV where even the lower scan value of $\lambda_L$ gives $\Omega h^2$ below the Planck window. Above $m_W$ and $m_Z$, the on-shell $WW$ and $ZZ$ channels make annihilation even more efficient, leaving no viable points.
On the other hand, below the resonance at $M_R<m_h/2$, $\eta_R\eta_R$ annihilates mainly through the Higgs portal,  while the $WW$ and $ZZ$ channels are either closed or strongly phase-space suppressed. In the range $M_R\ll m_h/2$, the Higgs propagator is far off-shell and the cross section scales as $\sigma v\propto \lambda_L^2/[(4M_R^2-m_h^2)^2+\Gamma_h^2m_h^2]$, where $\Gamma_h$ is the total Higgs decay width. A larger $\lambda_L$ is therefore required to compensate the denominator and match the observed $\Omega h^2$, making the low-mass points warmer. Because the denominator varies only mildly when $M_R\ll 62.5\,\text{GeV}$, the value of $\lambda_L$ keeps almost constant for a given $\Omega h^2$ in this region.

\begin{figure}[t]
\centering
\includegraphics[width=0.9\linewidth]{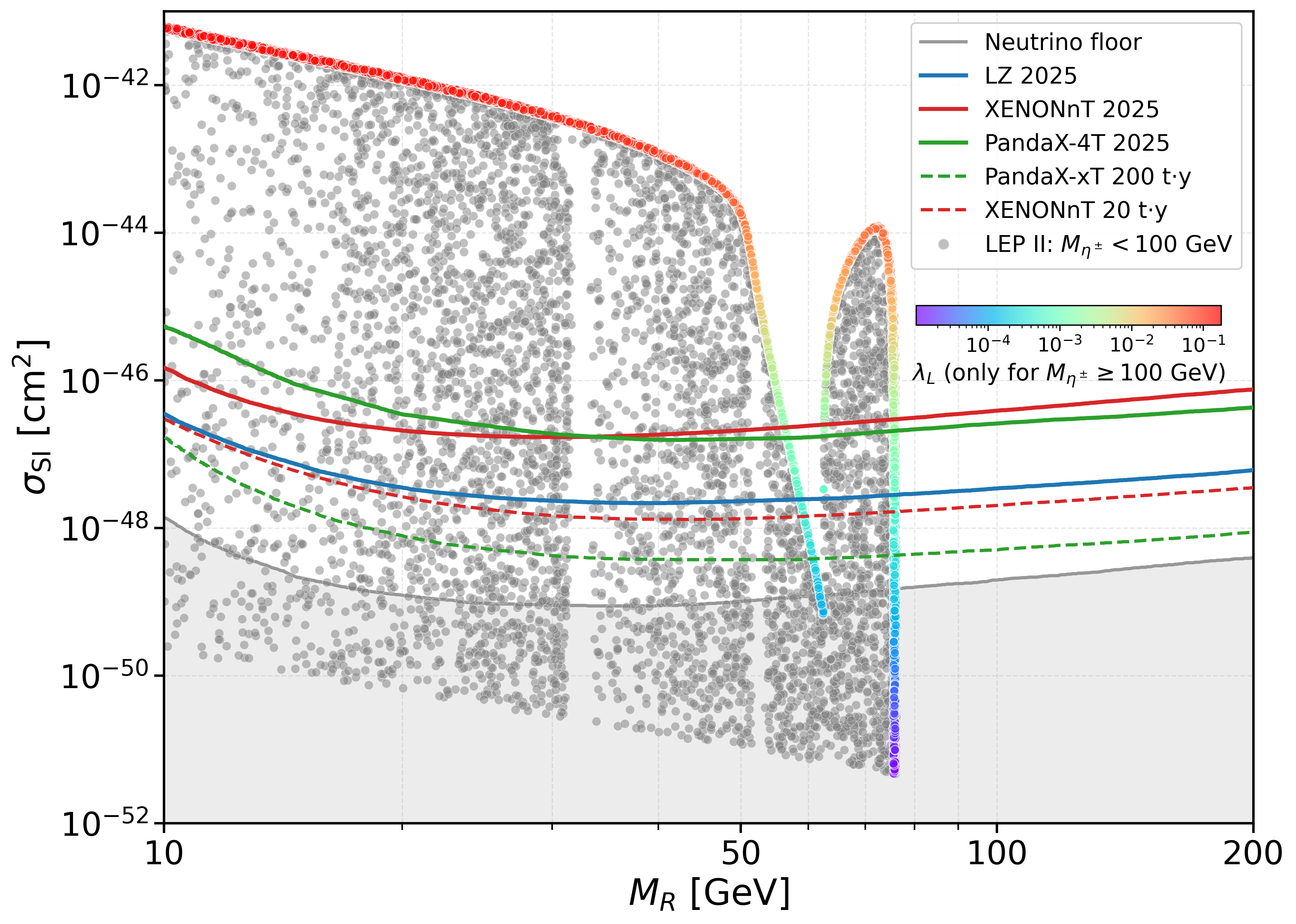}
\caption{Spin-independent DM--nucleon scattering cross section $\sigma_{\mathrm{SI}}$ as a function of the DM mass $M_R$ in the light-$\eta$ scenario. 
The color convention for the points is the same as in \cref{fig:omega_vs_MR}. 
The solid and dashed curves show the current DM direct detection limits and future projected sensitivities, respectively.}
\label{fig:SI_vs_MR}
\end{figure}

Next, we study the direct-detection sensitivity for the surviving points that satisfy both the current LFV bounds and the relic-density requirement. 
We show the spin-independent DM-nucleon cross section $\sigma_{\rm SI}$ as a function of $M_R$ in  \cref{fig:SI_vs_MR}. 
Again, the strongest limit comes from the LZ~2025 result~\cite{LZ:2024zvo}, shown by the solid blue line.
As can be seen, the majority of points are excluded by the LZ limits, except for the two narrow intervals: $M_R\sim58$--$62$ GeV, the resonance window, and a small window near $M_R\sim76$ GeV. 
The color bar shows that $\sigma_{\rm SI}$ is strongly correlated with $\lambda_L$, as expected from the Higgs-exchange cross section $\sigma_{\rm SI}\propto\lambda_L^2 f_N^2/M_R^2$~\cite{Eiteneuer:2017hoh}, where $f_N\simeq0.30$ is the effective Higgs--nucleon coupling~\cite{Cline:2013gha}.
Physically, both windows correspond to regions where a relatively small $\lambda_L$ is sufficient to reproduce the relic density~\cite{Planck:2018vyg} as shown in \cref{fig:omega_vs_MR}. Near the resonance, the $s$-channel Higgs exchange enhances annihilation, while near 76 GeV the $WW^*$ channel becomes effective. The small $\lambda_L$ required in these windows suppresses $\sigma_{\rm SI}\propto\lambda_L^2$, bringing these points below the LZ limit. 
Future tonne-scale experiments such as PandaX-xT~\cite{PANDA-X:2024dlo} and XENONnT~\cite{XENON:2025vwd}, shown by the dashed curves, will probe the remaining parameter space down to the neutrino floor, indicated by the gray solid line. 

\begin{figure}[t]
\centering
\includegraphics[width=0.49\linewidth]{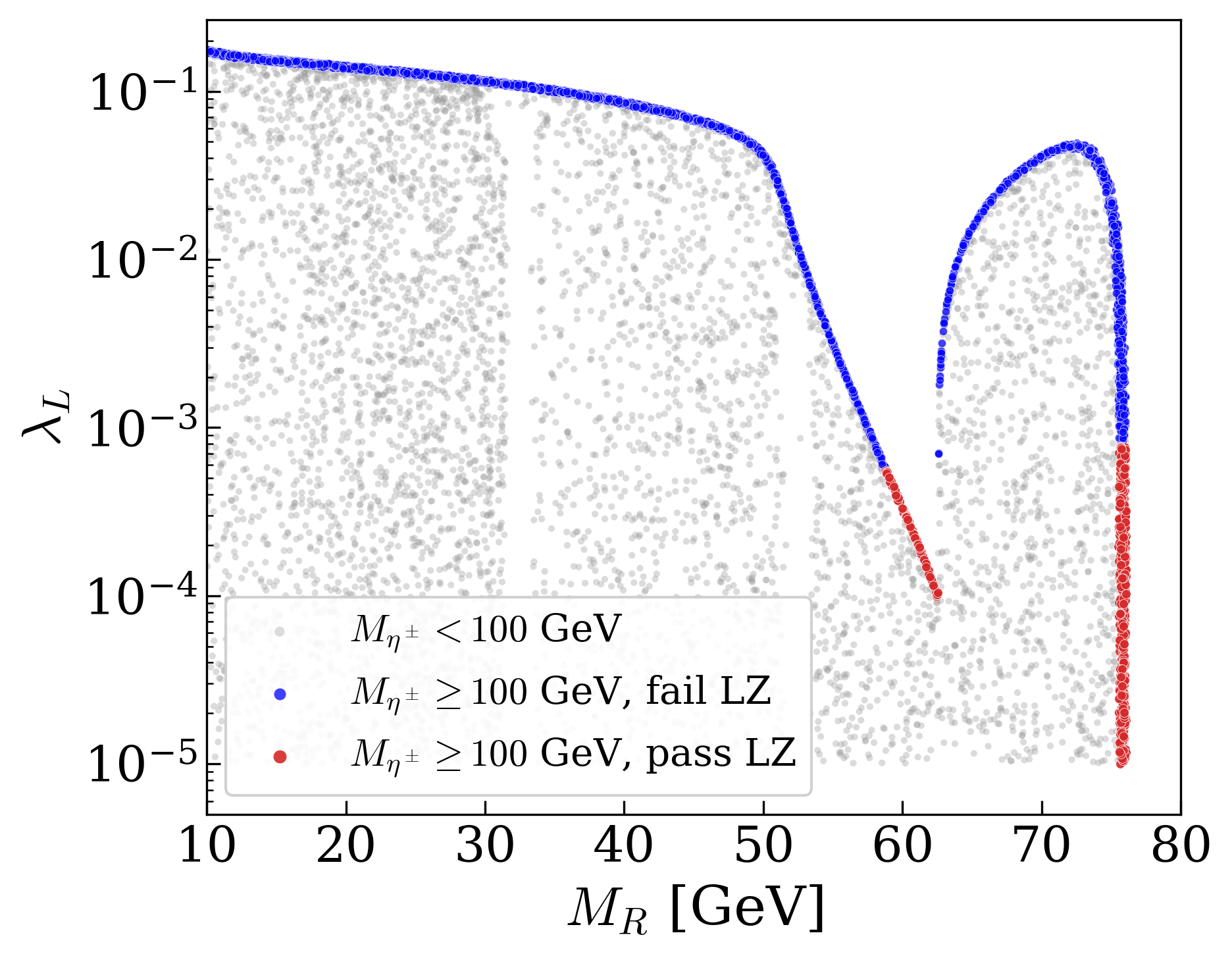}
\includegraphics[width=0.49\linewidth]{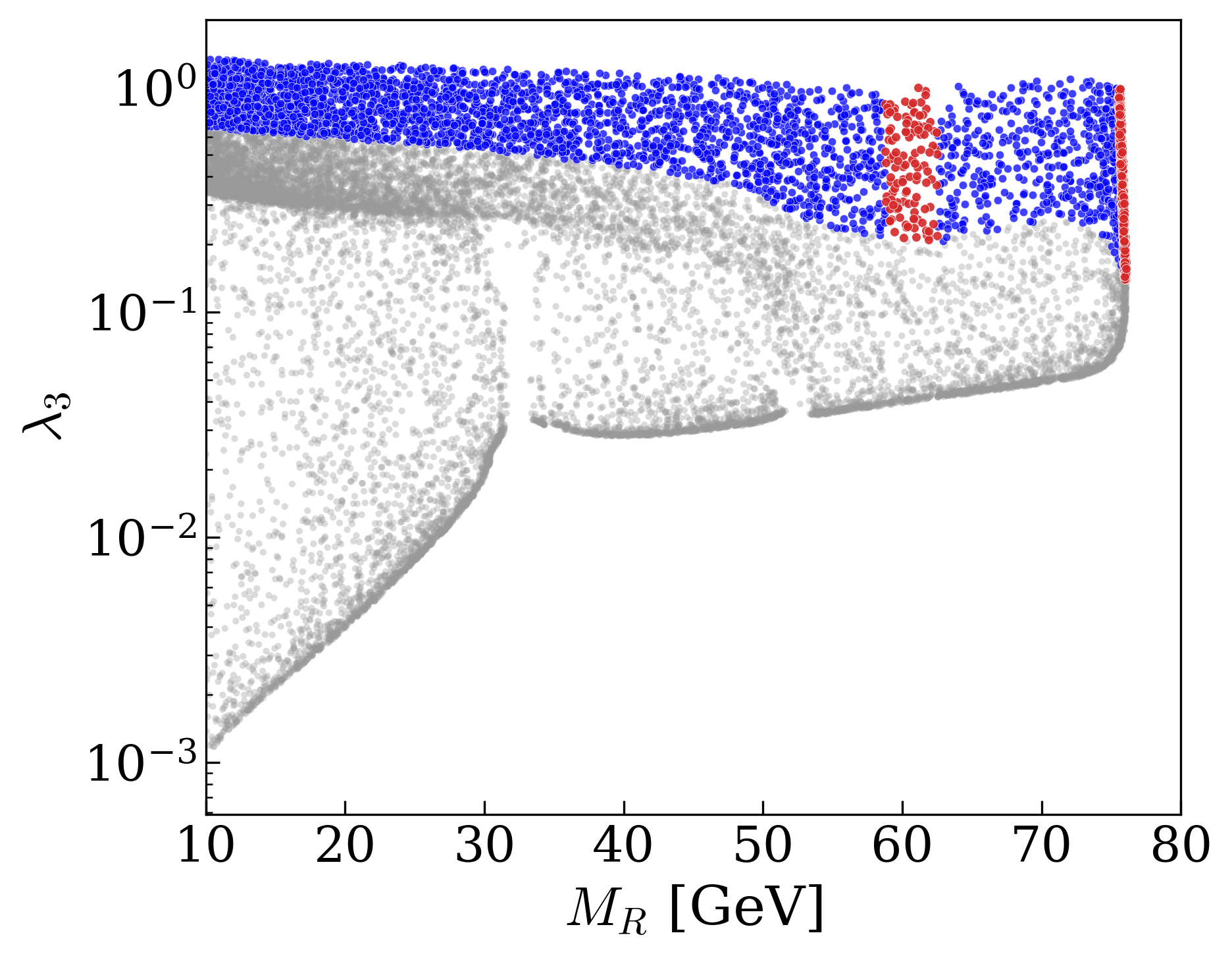}
\\
\includegraphics[width=0.49\linewidth]{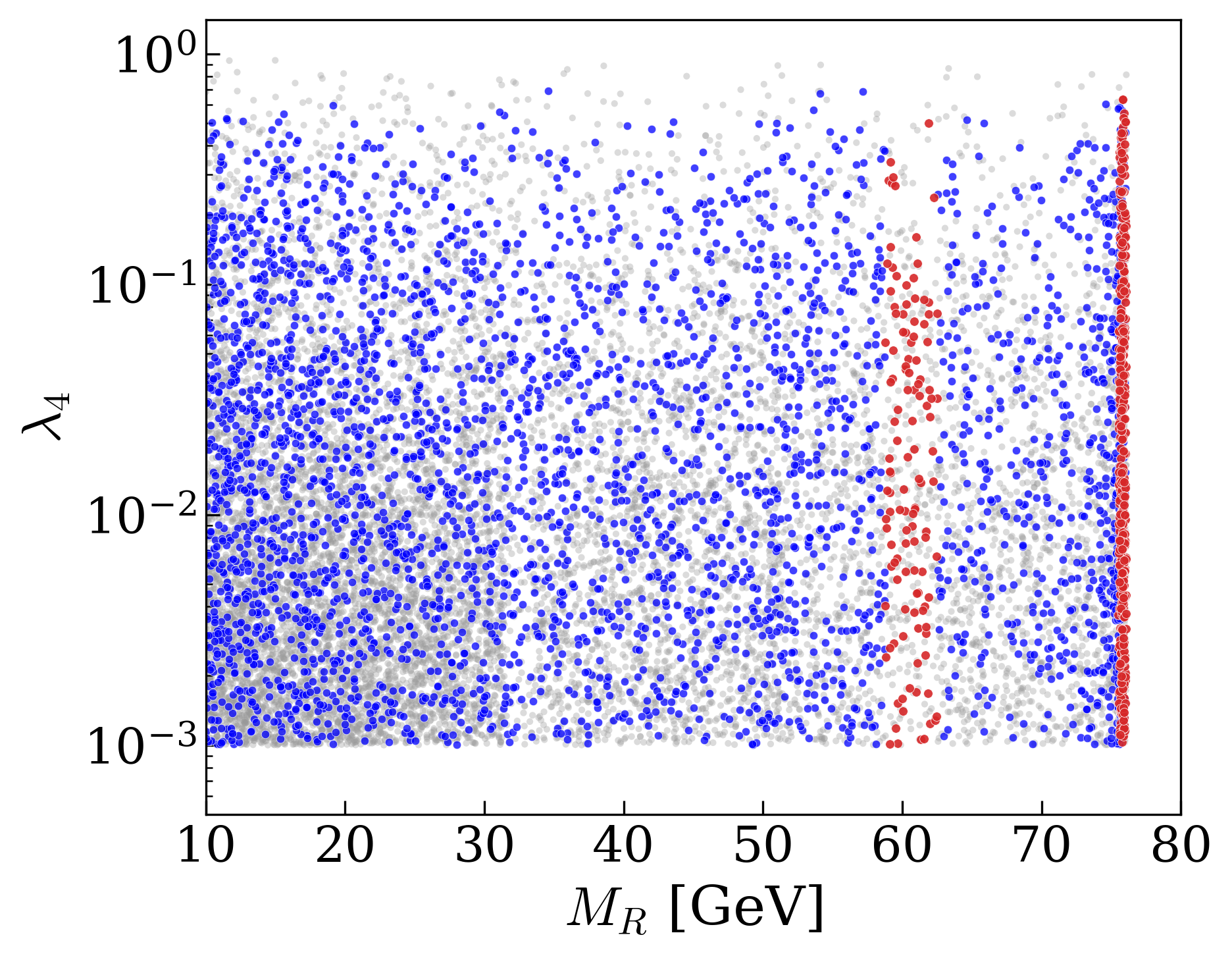}
\includegraphics[width=0.49\linewidth]{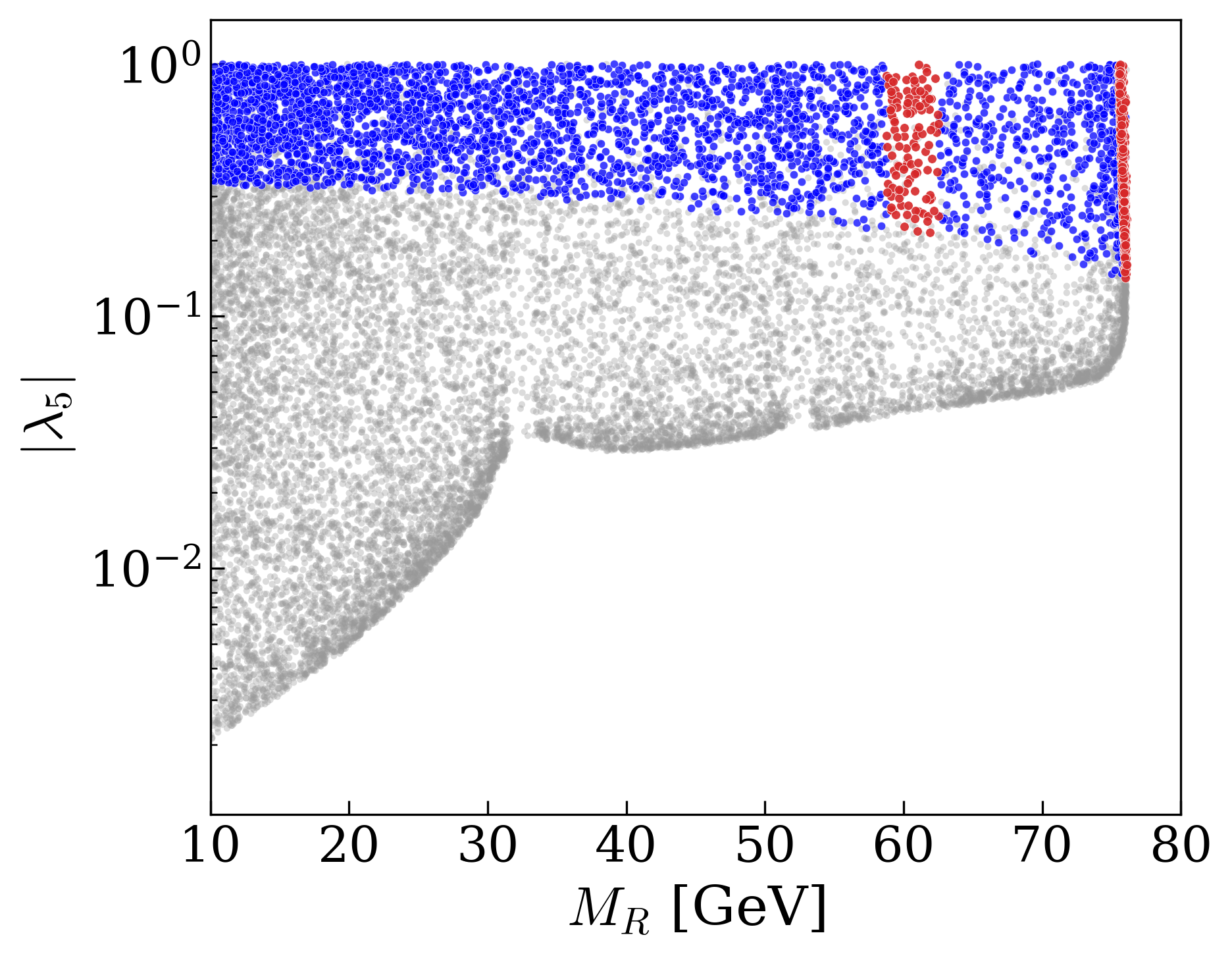}
\caption{Scatter plots of the effective Higgs portal coupling $\lambda_L$ and the quartic couplings $\lambda_3$, $\lambda_4$, and $|\lambda_5|$ versus the DM mass $M_R$.
Gray points correspond to $M_{\eta^\pm}<100\;\text{GeV}$, which are excluded by LEP~II search~\cite{ParticleDataGroup:2024cfk}.
Red (blue) points satisfy both the DM relic density and the LEP~II requirements with $M_{\eta^\pm}\ge100\;\text{GeV}$, while passing (failing) the LZ~2025 direct detection limit.
}
\label{fig:fourgraphs}
\end{figure}

To identify which microscopic couplings control these two windows, we display in \cref{fig:fourgraphs} the same set of data points from \cref{fig:SI_vs_MR} in the planes spanned by $M_R$ vs $\lambda_L$ (top left), $\lambda_3$ (top right), $\lambda_4$ (bottom left), and $|\lambda_5|$ (bottom right). The gray, blue, and red points denote, respectively, points excluded by LEP~II, points satisfying the DM relic density but excluded by LZ~2025, and points passing all these constraints. 
After imposing the relic-density and direct-detection constraints, the only viable points (red points) lie in the two narrow windows identified above. 
Since $\lambda_L=(\lambda_3+\lambda_4+\lambda_5)/2$ and $\lambda_5<0$, a small $\lambda_L$ requires $\lambda_3+\lambda_4\approx|\lambda_5|$. Among the surviving points in \cref{fig:fourgraphs}, $\lambda_3$ and $|\lambda_5|$ are typically of order $10^{-1}$ or larger. However, $\lambda_4$ can vary over a wide range, since corresponding adjustments of $\lambda_3$ and $|\lambda_5|$ can compensate for it. These results illustrate the strong interplay between direct detection measurements and the relic-density requirement in constraining the microscopic parameters of the scalar DM  scenario.

\section{Conclusion}
\label{sec:Conclusion}

In this work, we presented a complete one-loop EFT dictionary for the scotogenic model covering three mass hierarchies: a light $N_1$, three light $N_i$, and a light $\eta$. 
We matched the first two cases onto the $\nu$SMEFT and the third onto the $\eta$SMEFT, obtaining the complete set of dimension-five and dimension-six EFT Wilson coefficients without assuming degenerate heavy masses. 
These matching results are complementary to the existing literature, where $\eta$ and all $N_i$ are heavy and are integrated out simultaneously to match onto the SMEFT.
Our results provide a compact map from the ultraviolet parameters ($y$, $\lambda_i$, $m_\eta$, $m_{N_i}$) to the EFT Wilson coefficients relevant for low-energy phenomenology.

Using the matching results, we implemented several phenomenological studies, including the LFV processes and DM observables, as they strongly restrict the parameter space. 
The DM phenomenology depends strongly on which states remain light. With only $N_1$ light, the LFV bounds force the Yukawa couplings $y_{\alpha i}$ to be small enough that the DM annihilation rate is too low to bring the relic density down to the observed value, and all points satisfying these bounds overproduce the DM. 
When all three $N_i$ are light and nearly degenerate, coannihilation becomes efficient and a sizable fraction of the scanned parameter space falls in the Planck $3\sigma$ interval. In this scenario, the current LZ 2025 limit still leaves most of the allowed points viable, while the projected PandaX-xT sensitivity will probe 
$\lambda_3\gtrsim1$. In the light-$\eta$ scenario, the relic-density and LZ constraints together restrict the viable region to two narrow windows---one around the Higgs resonance, $M_R\simeq m_h/2$, and one near $M_R\simeq76$ GeV---both requiring $\lambda_L\lesssim10^{-3}$. Therefore, only the three-light $N_i$ and light-$\eta$ hierarchies remain viable, with the surviving points amenable for further tests by future direct detection experiments and LFV processes.

\acknowledgments
This work was supported
by Grants No.\,NSFC-12305110, 
No.\,NSFC-12647103,
and No.\,NSFC-12035008.

\appendix
\section{Operator bases in different EFT frameworks}
\label{sec:op_basis}

In this appendix, we collect the operator bases used in the matching calculations of the main text. We denote by $Q$ and $L$ the SM left-handed quark and lepton doublets.
The relevant dimension-five operators include the Weinberg operator 
\begin{align}
\mathcal{O}_{lH,5}^{pr} =\,& \varepsilon^{ij}\varepsilon^{lk} (\overline{L_p^{C,i}} L_r^l) H^j H^k,    
\end{align}
and those involving $\eta$ and $N$ provided in \cref{eq:tree_etaSMEFT,eq:dim5_N1}. Below, we collect the relevant dimension-six operators in each EFT framework. 

\textbf{SMEFT operator basis}.~
\Cref{tab:dim6SMEFT} collects the dimension-six baryon- and lepton-number-conserving operators in the SMEFT~\cite{Grzadkowski:2010es}. These operators are grouped by field configurations: purely bosonic ($X^3$, $H^6,~H^4D^2$, $X^2H^2$), boson--fermion ($\psi^2H^3$, $\psi^2XH$, $\psi^2H^2D$), and four-fermion classes.
Non-self-conjugate operators are marked with a dagger ($\dagger$), a convention used throughout all relevant tables. 

\begin{table}[t]
\centering
\resizebox{\linewidth}{!}{
\renewcommand{\arraystretch}{1.2}
\begin{tabular}{l l l}
\hline
$\boldsymbol{X^3}$ 
&$\boldsymbol{H^6 \& H^4 D^2}$
&$\boldsymbol{X^2 H^2}$
\\
$\mathcal{O}_G = f^{ABC}G_{\mu}^{A\nu} G_\nu^{B\rho} G_\rho^{C\mu}$
&$\mathcal{O}_H = (H^\dagger H)^3$ 
&$\mathcal{O}_{HG} = H^\dagger H G^A_{\mu\nu}G^{A\mu\nu}$ 
\\
$\mathcal{O}_{\tilde{G}} = f^{ABC}\tilde{G}_{\mu}^{A\nu} G_\nu^{B\rho} G_\rho^{C\mu}$
&$\mathcal{O}_{H\Box} = (H^\dagger H)\Box(H^\dagger H)$ 
&$\mathcal{O}_{H\tilde{G}} = H^\dagger H \tilde{G}^A_{\mu\nu}G^{A\mu\nu}$ 
\\
$\mathcal{O}_W = \epsilon^{IJK} W_{\mu}^{I\nu} W_\nu^{J\rho} W_\rho^{K\mu}$ 
&$\mathcal{O}_{HD} = |H^\dagger D H|^2$ 
&$\mathcal{O}_{HW} = H^\dagger H W^I_{\mu\nu}W^{I\mu\nu}$ 
\\
$\mathcal{O}_{\tilde{W}} = \epsilon^{IJK} \tilde{W}_{\mu}^{I\nu} W_\nu^{J\rho} W_\rho^{K\mu}$ 
&
&$\mathcal{O}_{H\tilde{W}} = H^\dagger H \tilde{W}^I_{\mu\nu}W^{I\mu\nu}$ 
\\
& &
$\mathcal{O}_{HB}=H^\dagger H B_{\mu\nu} B^{\mu\nu}$ \\
& &
$\mathcal{O}_{H\tilde{B}}=H^\dagger H \tilde{B}_{\mu\nu} B^{\mu\nu}$
\\
& &
$\mathcal{O}_{HWB}=H^\dagger \tau^I H W^I_{\mu\nu} B^{\mu\nu}$ \\
& &
$\mathcal{O}_{H\tilde{W}B}=H^\dagger \tau^I H \tilde{W}^I_{\mu\nu} B^{\mu\nu}$ 
\\
\hline
$\boldsymbol{\psi^2 H^3 \,(\dagger)}$
&$\boldsymbol{\psi^2 X H\,(\dagger)}$
&$\boldsymbol{\psi^2 H^2 D}$
\\
$\mathcal{O}_{eH}=(H^\dagger H)(\overline{L} eH)$
&$\mathcal{O}_{eW}=(\overline{L}\sigma^{\mu\nu}e) \tau^I H W^I_{\mu\nu}$
&$\mathcal{O}_{Hl}^{(1)}=(H^\dagger i\overleftrightarrow{D_\mu} H)(\overline{L}\gamma^\mu L)$
\\
$\mathcal{O}_{uH}=(H^\dagger H)(\overline{Q} u\tilde{H})$ 
&$\mathcal{O}_{eB}=(\overline{L}\sigma^{\mu\nu}e)H B_{\mu\nu}$ 
&$\mathcal{O}_{Hl}^{(3)}=(H^\dagger i\overleftrightarrow{D_\mu^I} H)(\overline{L}\gamma^\mu \tau^I L)$
\\
$\mathcal{O}_{dH}=(H^\dagger H)(\overline{Q} d H)$
&$\mathcal{O}_{uG}=(\overline{Q}\sigma^{\mu\nu}T^A u)\tilde{H} G^A_{\mu\nu}$ 
&$\mathcal{O}_{He}=(H^\dagger i\overleftrightarrow{D_\mu} H)(\overline{e}\gamma^\mu e)$ 
\\
&$\mathcal{O}_{uW}=(\overline{Q}\sigma^{\mu\nu} u)\tau^I \tilde{H} W^I_{\mu\nu}$ 
&$\mathcal{O}_{Hq}^{(1)}=(H^\dagger i\overleftrightarrow{D_\mu} H)(\overline{Q}\gamma^\mu Q)$ 
\\
&$\mathcal{O}_{uB}=(\overline{Q}\sigma^{\mu\nu} u)\tilde{H} B_{\mu\nu}$ 
&$\mathcal{O}_{Hq}^{(3)}=(H^\dagger i\overleftrightarrow{D_\mu^I} H)(\overline{Q}\gamma^\mu \tau^I Q)$
\\
&$\mathcal{O}_{dG}=(\overline{Q}\sigma^{\mu\nu}T^A d)H G^A_{\mu\nu}$ 
&$\mathcal{O}_{Hu}=(H^\dagger i\overleftrightarrow{D_\mu} H)(\overline{u}\gamma^\mu u)$
\\
&$\mathcal{O}_{dW}=(\overline{Q}\sigma^{\mu\nu}d)\tau^I H W^I_{\mu\nu}$ 
&$\mathcal{O}_{Hd}=(H^\dagger i\overleftrightarrow{D_\mu} H)(\overline{d}\gamma^\mu d)$ 
\\
&$\mathcal{O}_{dB}=(\overline{Q}\sigma^{\mu\nu}d) H B_{\mu\nu}$ 
&$\mathcal{O}_{Hud}=(\tilde{H}^\dagger i D_\mu H)(\overline{u}\gamma^\mu d)\,(\dagger)$
\\
\hline
 $\boldsymbol{(\bar{L}L)(\bar{L}L)}$
&$\boldsymbol{(\bar{R}R)(\bar{R}R)}$
&$\boldsymbol{(\bar{L}L)(\bar{R}R)}$ 
\\
$\mathcal{O}_{ll}=(\overline{L}\gamma_\mu L)(\overline{L}\gamma^\mu L)$ 
&$\mathcal{O}_{ee}=(\overline{e}\gamma_\mu e)(\overline{e}\gamma^\mu e)$ 
&$\mathcal{O}_{le}=(\overline{L}\gamma_\mu L)(\overline{e}\gamma^\mu e)$ 
\\
$\mathcal{O}_{qq}^{(1)}=(\overline{Q}\gamma_\mu Q)(\overline{Q}\gamma^\mu Q)$ 
&$\mathcal{O}_{uu}=(\overline{u}\gamma_\mu u)(\overline{u}\gamma^\mu u)$ 
&$\mathcal{O}_{lu}=(\overline{L}\gamma_\mu L)(\overline{u}\gamma^\mu u)$ 
\\
$\mathcal{O}_{qq}^{(3)}=(\overline{Q}\gamma_\mu \tau^I Q)(\overline{Q}\gamma^\mu \tau^I Q)$ 
&$\mathcal{O}_{dd}=(\overline{d}\gamma_\mu d)(\overline{d}\gamma^\mu d)$ 
&$\mathcal{O}_{ld}=(\overline{L}\gamma_\mu L)(\overline{d}\gamma^\mu d)$ 
\\
$\mathcal{O}_{lq}^{(1)}=(\overline{L}\gamma_\mu L)(\overline{Q}\gamma^\mu Q)$ 
&$\mathcal{O}_{eu}=(\overline{e}\gamma_\mu e)(\overline{u}\gamma^\mu u)$ 
&$\mathcal{O}_{qe}=(\overline{Q}\gamma_\mu Q)(\overline{e}\gamma^\mu e)$ 
\\
$\mathcal{O}_{lq}^{(3)}=(\overline{L}\gamma_\mu \tau^I L)(\overline{Q}\gamma^\mu \tau^I Q)$ 
&$\mathcal{O}_{ed}=(\overline{e}\gamma_\mu e)(\overline{d}\gamma^\mu d)$ 
&$\mathcal{O}_{qu}^{(1)}=(\overline{Q}\gamma_\mu Q)(\overline{u}\gamma^\mu u)$
\\
&$\mathcal{O}_{ud}^{(1)}=(\overline{u}\gamma_\mu u)(\overline{d}\gamma^\mu d)$
&$\mathcal{O}_{qu}^{(8)}=(\overline{Q}\gamma_\mu T^A Q)(\overline{u}\gamma^\mu T^A u)$
\\
&$\mathcal{O}_{ud}^{(8)}=(\overline{u}\gamma_\mu T^A u)(\overline{d}\gamma^\mu T^A d)$
&$\mathcal{O}_{qd}^{(1)}=(\overline{Q}\gamma_\mu Q)(\overline{d}\gamma^\mu d)$ 
\\
& &
$\mathcal{O}_{qd}^{(8)}=(\overline{Q}\gamma_\mu T^A Q)(\overline{d}\gamma^\mu T^A d)$
\\
\hline
$\boldsymbol{(\bar{L}R)(\bar{R}L)\,(\dagger)}$
&$\boldsymbol{(\bar{L}R)(\bar{L}R)\,(\dagger)}$
\\
$\mathcal{O}_{ledq}=(\overline{L}e)(\overline{d}Q)$ 
&$\mathcal{O}_{quqd}^{(1)}=\epsilon_{ij}(\overline{Q^i} u)(\overline{Q^j}d)$
&$\mathcal{O}_{lequ}^{(1)}=\epsilon_{ij}(\overline{L^i} e)(\overline{Q^j}u)$
\\
&$\mathcal{O}_{quqd}^{(8)}=\epsilon_{ij}(\overline{Q^i}T^A u)(\overline{Q^j}T^A d)$
&$\mathcal{O}_{lequ}^{(3)}=\epsilon_{ij}(\overline{L^i}\sigma_{\mu\nu} e)(\overline{Q^j}\sigma^{\mu\nu}u)$ \\
\hline
\end{tabular}}
\caption{The relevant subset of dimension-six Warsaw-basis operators in the SMEFT~\cite{Grzadkowski:2010es}.}
\label{tab:dim6SMEFT}
\end{table}

\textbf{$\nu$SMEFT operator basis}.~
\Cref{tab:nuSMEFT_basis} lists the relevant dimension-six $\nu$SMEFT operators used in the single-$N_1$ and three-light-$N_i$ matching (\cref{sec:matching}). The operators belong to the classes $\psi^2H^3$, $\psi^2H^2D$, $\psi^2HX$, and the four-fermion sector.
Baryon-number-violating operators are omitted since they are not generated in the scotogenic model.
Note that the operator $\mathcal{O}_{NNNN}$ violates lepton number by four units and is marked with 
$\slashed{L}$.

\begin{table}[t]
\centering
\resizebox{\linewidth}{!}{
\renewcommand{\arraystretch}{1.2}
\begin{tabular}{l l l }
\hline\boldsymbol{$\psi^2H^3$} 
&\boldsymbol{$\psi^2H^2D$} 
&\boldsymbol{$\psi^2HX\,(\dagger)$} 
\\
$\mathcal{O}_{LNH} = (\bar{L}N)\tilde{H}(H^\dagger H)\,(\dagger)$ 
&$\mathcal{O}_{HN}=(\bar{N}\gamma^\mu N)(H^\dagger i \overleftrightarrow{D_\mu} H)$
&$\mathcal{O}_{NB}=(\bar{L}\sigma_{\mu\nu}N)\tilde{H}B^{\mu\nu}$ \\
&
$\mathcal{O}_{HNe} = (\bar{N}\gamma^\mu e)({\tilde{H}}^\dagger i D_\mu H)\,(\dagger)$
&$\mathcal{O}_{NW} = (\bar{L}\sigma_{\mu\nu}N)\tau^I\tilde{H}W^{I\mu\nu}$ 
\\
\hline
\boldsymbol{$(\bar{R}R)(\bar{R}R)$}
&\boldsymbol{$(\bar{L}L)(\bar{R}R)$}
&\boldsymbol{$(\bar{L}R)(\bar{L}R)\,(\dagger)$} \\
$\mathcal{O}_{NN} = (\overline{N_R}\gamma^\mu N_R)(\overline{N_R}\gamma_\mu N_R)$ 
&$\mathcal{O}_{LN} = (\bar{L}\gamma^\mu L)(\overline{N_R}\gamma_\mu N_R)$ 
&$\mathcal{O}_{LNLe} = (\bar{L}N_R)\epsilon(\bar{L}e)$
\\
$\mathcal{O}_{eN}= (\bar{e}\gamma^\mu e)(\overline{N_R}\gamma_\mu N_R)$
&$\mathcal{O}_{QN} = (\bar{Q}\gamma^\mu Q)(\overline{N_R}\gamma_\mu N_R)$ 
&$\mathcal{O}_{LNQd}=(\bar{L}N_R)\epsilon(\bar{Q}d)$ 
\\
$\mathcal{O}_{uN}=(\bar{u}\gamma^\mu u)(\overline{N_R}\gamma_\mu N_R)$
& 
&$\mathcal{O}_{LdQN}=(\bar{L}d)\epsilon(\bar{Q}N_R)$ 
\\
\cline{2-3}
$\mathcal{O}_{dN} = (\bar{d}\gamma^\mu d)(\overline{N_R}\gamma_\mu N_R)$
&\boldsymbol{$(\bar{L}R)(\bar{R}L)$}  
&\boldsymbol{$(\slashed{L}\cap B)\,(\dagger)$}
\\
$\mathcal{O}_{duNe} = (\bar{d}\gamma^\mu u)(\overline{N_R}\gamma_\mu e)\,(\dagger)$
& $\mathcal{O}_{QuNL} = (\bar{Q}u)(\overline{N_R} L)\,(\dagger)$
& $\mathcal{O}_{NNNN} = (\overline{N_R^\C} N_R)(\overline{N_R^\C} N_R)$
\\
\hline
\end{tabular}}
\caption{Relevant dimension-six $\nu$SMEFT operators involving $N$~\cite{Liao:2016qyd}.}
\label{tab:nuSMEFT_basis}
\end{table}

\textbf{$\eta$SMEFT operator basis}.~
\Cref{tab:etaSMEFTbasis} collects the relevant dimension-six operators involving a pair of $\eta$ in the $\eta$SMEFT~\cite{Criado:2021trs} that are relevant to the matching in the hierarchy (ii). These operators fall into five classes: pure scalar operators ($\eta^m H^n$), operators with two derivatives ($\eta^m H^n D^2$), operators with two field strengths ($\eta^2 X^2$), and fermion-bilinear operators ($\eta^2 H \psi^2$, $\eta^2 \psi^2 D$). 
Note that operators with four and six $\eta$ fields are not included in~\cite{Criado:2021trs}; however, they are required for our matching. 

\begin{table}[t]
\centering
\resizebox{\linewidth}{!}{
\renewcommand{\arraystretch}{1.2}
\begin{tabular}{ l l l}
\hline
$\boldsymbol{\eta^m H^n}$ 
&$\boldsymbol{\eta^m H^n D^2}$
&$\boldsymbol{\eta^2 X^2}$ \\
$\mathcal{O}_{\eta H 1} = (\eta^\dagger \eta) (H^\dagger H)^2$ 
&$\mathcal{O}_{\eta H D 1} = (\eta^\dagger \eta) \square (H^\dagger H)$ 
&$\mathcal{O}_{\eta B}=
\eta^\dagger \eta B_{\mu \nu} B^{\mu \nu}$ 
\\
$\mathcal{O}_{\eta H 2}=(\eta^\dagger \sigma^I \eta) (H^\dagger H) (H^\dagger \sigma^I H)$ 
&$\mathcal{O}_{\eta H D 2}=(\eta^\dagger \sigma^I \eta) D^2 (H^\dagger \sigma^I H)$ 
&$\mathcal{O}_{\eta \tilde{B}}=
\eta^\dagger \eta B_{\mu \nu}\tilde{B}^{\mu \nu}$
\\
$\mathcal{O}_{\eta H 3}=(\tilde{\eta}^\dagger \sigma^I \eta) (H^\dagger \sigma^I \tilde{H}) (H^\dagger H)\,(\dagger)$
&$\mathcal{O}_{\eta H D 3}=(\eta^\dagger i \overleftrightarrow{D_\mu} \eta) (H^\dagger i \overleftrightarrow{D^\mu} H)$
&$\mathcal{O}_{\eta W}=
\eta^\dagger \eta
W_{\mu \nu}^I W^{I \mu \nu}$ 
\\
$\mathcal{O}_{\eta H 4}=(\eta^\dagger \eta)^2(H^\dagger H)$ 
&$\mathcal{O}_{\eta H D 4}=(\eta^\dagger i \overleftrightarrow{D_\mu}^I \eta) (H^\dagger i \overleftrightarrow{D^\mu}^I H)$ 
&$\mathcal{O}_{\eta \tilde{W}}=
\eta^\dagger\eta W_{\mu \nu}^I\tilde{W}^{I \mu \nu}$
\\
$\mathcal{O}_{\eta H 5}=(H^\dagger \sigma^I H) (\eta^\dagger \eta) (\eta^\dagger \sigma^I \eta)$
&$\mathcal{O}_{\eta H D 5}=(\tilde{\eta}^\dagger i \overleftrightarrow{D_\mu} \eta) (\tilde{H}^\dagger i \overleftrightarrow{D^\mu} H)$
&$\mathcal{O}_{\eta B W}=
\eta^\dagger \sigma^I \eta B_{\mu \nu} W^{I \mu \nu}$
\\
$\mathcal{O}_{\eta H 6}=(\tilde{H}^\dagger \sigma^I H) (\eta^\dagger \sigma^I \tilde{\eta}) (\eta^\dagger \eta)\,(\dagger)$
&$\mathcal{O}_{\eta H D 6}=
(\tilde{\eta}^\dagger i\overleftrightarrow{D_\mu}^I \eta) 
(\tilde{H}^\dagger i\overleftrightarrow{D^\mu}^I H)$ 
&$\mathcal{O}_{\eta B \tilde{W}} = 
\eta^\dagger \sigma^I \eta
B_{\mu \nu} \tilde{W}^{I \mu \nu}$
\\
$\mathcal{O}_{\eta} = (\eta^\dagger \eta)^3$
&$\mathcal{O}_{\eta D 1}=
(\eta^\dagger \eta) \square (\eta^\dagger \eta)$ 
&$\mathcal{O}_{\eta G}=
\eta^\dagger \eta G_{\mu \nu}^A G^{A \mu \nu}$
\\
&$\mathcal{O}_{\eta D 2}=|\eta^\dagger D_\mu \eta|^2$ 
&$\mathcal{O}_{\eta \tilde{G}}=
\eta^\dagger\eta G_{\mu \nu}^A\tilde{G}^{A\mu\nu}$
\\
\hline
$\boldsymbol{\eta^2 H \psi^2}$
& $\boldsymbol{\eta^2 \psi^2 D}$
\\
$\mathcal{O}_{\eta e H 1}=(\eta^\dagger \eta) (\bar L e H)$ 
&$\mathcal{O}_{\eta e}=(\eta^\dagger i \overleftrightarrow{D_\mu} \eta) (\bar{e} \gamma^\mu e)$ 
&
\\
$\mathcal{O}_{\eta e H 2}=(\eta^\dagger \sigma^I \eta) (\bar L \sigma^I e H)$
&$\mathcal{O}_{\eta d}=(\eta^\dagger i \overleftrightarrow{D_\mu} \eta) (\bar d \gamma^\mu d)$  
&
\\
$\mathcal{O}_{\eta e H 3}=(\tilde{\eta}^\dagger \sigma^I \eta) (\bar L \sigma^I e \tilde{H})$ 
&$\mathcal{O}_{\eta u}=(\eta^\dagger i \overleftrightarrow{D_\mu} \eta) (\bar u \gamma^\mu u)$ 
&
\\
$\mathcal{O}_{\eta d H 1}=(\eta^\dagger \eta) (\bar q d H)$
&$\mathcal{O}_{\eta l 1}=(\eta^\dagger i \overleftrightarrow{D_\mu} \eta) (\bar L \gamma^\mu L)$ 
& 
\\
$\mathcal{O}_{\eta d H 2}=(\eta^\dagger \sigma^I \eta) (\bar q \sigma^I d H)$
&$\mathcal{O}_{\eta l 2}=(\eta^\dagger i \overleftrightarrow{D_\mu}^I \eta) (\bar L \gamma^\mu \sigma^I L)$
&
\\
$\mathcal{O}_{\eta d H 3}=(\tilde{\eta}^\dagger \sigma^I \eta) (\bar q \sigma^I d \tilde{H})$
&$\mathcal{O}_{\eta q 1}=(\eta^\dagger i \overleftrightarrow{D_\mu} \eta) (\bar q \gamma^\mu q)$ 
&
\\
$\mathcal{O}_{\eta u H 1}=(\eta^\dagger \eta) (\bar q u \tilde{H})$ &
$\mathcal{O}_{\eta q 2}=(\eta^\dagger i \overleftrightarrow{D_\mu}^I \eta) (\bar q \gamma^\mu \sigma^I q)$  &
\\
$\mathcal{O}_{\eta u H 2}=(\eta^\dagger \sigma^I \eta) (\bar q \sigma^I u \tilde{H})$
&$\mathcal{O}_{\eta u d}=(\tilde{\eta}^\dagger i \overleftrightarrow{D_\mu} \eta) (\bar u \gamma^\mu d)$
&
\\
$\mathcal{O}_{\eta u H 3}=(\tilde{\eta}^\dagger \sigma^I \eta) (\bar q \sigma^I u H)$
& &
\\
\hline
\end{tabular}}
\caption{Relevant dimension-six operators involving $\eta$ in the $\eta$SMEFT~\cite{Criado:2021trs}.}
\label{tab:etaSMEFTbasis}
\end{table}

\section{One-loop matching results}
\label{sec:One_loop_results}

In this appendix, we summarize the explicit one-loop matching results for the three mass hierarchies discussed in \cref{sec:matching}.
Throughout this work, we organize the EFT Lagrangian  according to operator dimension as $\mathcal{L}_{\rm EFT}=\mathcal{L}^{(4)}+\sum_{d\ge5}\Lambda^{4-d}\sum_i C_i^{(d)}\mathcal{O}_i^{(d)}$. $\mathcal{L}^{(4)}$ is the most general renormalizable Lagrangian of the light fields, and comprises the SM part and additional terms involving the light $\eta$ or $N_i$ fields. The one-loop matching also generates corrections to $\mathcal{L}^{(4)}$. These corrections show divergent UV behavior and do not constitute independent Wilson coefficients.
To obtain the EFT WCs in a standard basis, the matching and  subsequent operator simplification are performed with \texttt{Matchete}. In the simplification, the result is first reduced to a Green's basis by integration by parts. The redundant operators in this basis, namely those proportional to the light-field equations of motion, are then further reduced to combinations of standard-basis operators by using their equations of motion. Finally, suitable field and parameter redefinitions bring the terms in $\mathcal{L}^{(4)}$ into canonical forms. 
The tables below therefore list only the Wilson coefficients of dimension-five and dimension-six operators.

\begin{table*}[t]
\centering
\resizebox{0.9\linewidth}{!}{
\renewcommand{\arraystretch}{1.5}
{\scriptsize
\begin{tabular}{ll}
\hline
Class & \multicolumn{1}{c}{\color{purple}SMEFT WCs [$1/(16\pi^2 m_\eta^2)$] }
\\\hline
\multirow{1}*{$\psi^2 H^2(\dagger)$}
& $C_{lH,5}^{pr} = \frac{1}{2} \lambda_5 \Big[ - m_{N_1} (y^*)_{p1} (y^\dagger)_{1r}
- \frac{m_{N_i} m_\eta^2}{(m_{N_i}^2 - m_\eta^2)^2}
\big( m_\eta^2 + m_{N_i}^2 \big( \ln \frac{m_{N_i}^2}{m_\eta^2} - 1 \big) \big)
(y^*)_{pi} (y^\dagger)_{ir} \Big].$
\\
\hline
$X^3$
& $C_{W} = \frac{1}{360} g_2^3.$ \\
\hline
$H^6$
& $C_{H} = \frac{1}{240} \bigg\{ -2 \lambda_H g_2^4 + 40 \big[ -2 \lambda_3^3 - 3 \lambda_4 \lambda_3^2 + \left( \lambda_H - 3 \lambda_3\right) \left( \lambda_4^2 + \lambda_5^2\right) -\lambda_4 \left( \lambda_4^2 + 3 \lambda_5^2\right) \big] \bigg\}.$ \\
\hline
\multirow{1}*{$H^4D^2$}
& $C_{H\Box} = - \frac{1}{12} (2\lambda_3^2 + 2\lambda_3\lambda_4  -  \lambda_5^2) - \frac{1}{480} (g_1^4 +3g_2^4),$~~~~
$C_{HD} = - \frac{1}{6}(\lambda_4^2 - \lambda_5^2) - \frac{1}{120} g_1^4.$ \\
\hline
\multirow{3}*{$\psi^2H^3(\dagger)$}
& $C_{eH}^{pr} = \frac{1}{240} \Big[ - g_2^4 + 20( \lambda_4^2 + \lambda_5^2) \Big] (Y_e)_{pr} - \frac{1}{4} \lambda_3 (y)_{p1} (y^\dagger Y_e)_{1r} - \lambda_3  F_H(r_i)\, (y)_{p i} (y^\dagger Y_e)_{i r} $ 
\\
& $\qquad\qquad + \frac{1}{12} \Big[ (Y_e Y_e^\dagger y)_{p 1} (y^\dagger Y_e)_{1 r} + 6F_2(r_i) (Y_e Y_e^\dagger y)_{p i} (y^\dagger Y_e)_{i r} \Big],$ 
\\
& $C_{uH}^{pr} = \frac{1}{240} \Big[ - g_2^4 + 20(\lambda_4^2 + \lambda_5^2) \Big] (Y_u)_{pr},$~~~~
$C_{dH}^{pr} = \frac{1}{240} \Big[ - g_2^4 + 20(\lambda_4^2 + \lambda_5^2) \Big] (Y_d)_{pr}.$ \\\hline
\multirow{1}*{$X^2H^2$}
& $C_{HW} = \frac{1}{48} g_2^2(2\lambda_3 + \lambda_4),$~~~~
$C_{HB} = \frac{1}{48} g_1^2(2\lambda_3 + \lambda_4),$~~~~
$C_{HWB} = \frac{1}{24} g_1 g_2  \lambda_4.$
\\\hline
\multirow{1}*{$\psi^2XH(\dagger)$}
& $C_{eW}^{pr} = - \frac{g_2}{48} \Big[ (y)_{p1} (y^\dagger Y_e)_{1r} + (y)_{pi} (y^\dagger Y_e)_{ir} 6F_2(r_i) \Big],$ ~~~~
$C_{eB}^{pr} = \frac{g_1}{48} \Big[ (y)_{p1} (y^\dagger Y_e)_{1r} + (y)_{pi} (y^\dagger Y_e)_{ir} 6F_2(r_i) \Big].$ \\
\hline
\multirow{3}*{$\psi^2H^2D$}
& $C_{Hl}^{(1),pr} = \frac{1}{240} g_1^4  \delta_{pr} - \frac{g_1^2}{144} \Big[ 2 (y)_{p1} (y^\dagger)_{1r} + (y)_{pi} (y^\dagger)_{ir} 6G_2(r_i) \Big],$  ~~
$C_{Hl}^{(3),pr} = - \frac{1}{240} g_2^4 \delta_{pr} + \frac{g_2^2}{144} \Big[ 2 (y)_{p1} (y^\dagger)_{1r} + (y)_{pi} (y^\dagger)_{ir} 6G_2(r_i) \Big],$ 
\\
& $C_{He}^{pr} = \frac{1}{120} g_1^4  \delta_{pr} + \frac{1}{12} \Big[ (Y_e^\dagger y)_{p1} (y^\dagger Y_e)_{1r} + (Y_e^\dagger y)_{pi} (y^\dagger Y_e)_{ir} 6F_2(r_i) \Big],$ 
\\
& $C_{Hq}^{(1),pr} = - \frac{1}{720}g_1^4 \delta_{pr},$~~~~
$C_{Hq}^{(3),pr} = - \frac{1}{240}g_2^4 \delta_{pr},$~~~~
$C_{Hu}^{pr} = - \frac{1}{180}g_1^4 \delta_{pr},$~~~~
$C_{Hd}^{pr} = \frac{1}{360}g_1^4 \delta_{pr}.$ \\
\hline
\multirow{7}*{$(\bar LL)(\bar LL)$}
& $C_{ll}^{prst} = \frac{1}{1440}\bigg\{ 20\,y^{*}_{1r}\Big[2g_2^2 y_{1t}\,\delta_{ps} +y_{1s}\big(-g_2^2+g_1^2\big)\,\delta_{pt}\Big] - 180\,y^{*}_{1p}y_{1s}\Big[y^{*}_{1r}y_{1t} -2\big(y^{*}_{2r}y_{2t}F_3(r_2)+y^{*}_{3r}y_{3t}F_3(r_3)\big)\Big]$ 
\\
& $\qquad\qquad +3\Big[ -g_1^4\,\delta_{pt}\delta_{rs} +g_2^4\big(\delta_{pt}\delta_{rs}-2\delta_{ps}\delta_{rt}\big) +20g_1^2\,\delta_{pt} \big( y^{*}_{2r}y_{2s}\,G_2(r_2) +y^{*}_{3r}y_{3s}\,G_2(r_3)\big)$ 
\\
& $\qquad\qquad + 20 g_2^2 \big( y^{*}_{2r}\big(2y_{2t}\delta_{ps}-y_{2s} \delta_{pt} \big) G_2(r_2) +y^{*}_{3r}\big(2y_{3t}\delta_{ps}-y_{3s}\delta_{pt}\big) G_2(r_3)\big)$ 
\\
& $\qquad\qquad + 60\big( y^{*}_{3p}y^{*}_{3r}y_{3s}y_{3t} \big(F_4(r_3)+2r_3F_5(r_3)\big) + y^{*}_{2p}y_{2s}y^{*}_{2r}y_{2t} \big(F_4(r_2)+2r_2F_5(r_2)\big)$ 
\\
& $\qquad\qquad + 2\,y^{*}_{2p}y_{2s}y^{*}_{3r}y_{3t}\,F_6(r_2,r_3) +2\sqrt{r_2r_3} \big(y_{2s}y_{2t}y^{*}_{3p}y^{*}_{3r} +y^{*}_{2p}y^{*}_{2r}y_{3s}y_{3t}\big) F_7(r_2,r_3)\big) \Big]\bigg\},$ 
\\
& $C_{qq}^{(1),prst} = - \frac{1}{4320} g_1^4\delta_{pr} \delta_{st},$~~
$C_{qq}^{(3),prst} = - \frac{1}{480}g_2^4 \delta_{pr} \delta_{st},$ ~~
$C_{lq}^{(1),prst} = \frac{1}{720} g_1^4\delta_{pr} \delta_{st} - \frac{g_1^2}{432} \Big[ 2 (y)_{p1} (y^\dagger)_{1r} + (y)_{pi} (y^\dagger)_{ir} 6G_2(r_i) \Big] \delta_{st},$ 
\\
& $C_{lq}^{(3),prst} = -\frac{1}{240} g_2^4 \delta_{pr} \delta_{st} + \frac{g_2^2}{144} \Big[ 2 (y)_{p1} (y^\dagger)_{1r} + (y)_{pi} (y^\dagger)_{ir} 6G_2(r_i) \Big] \delta_{st}.$ 
\\
\hline
\multirow{2}*{$(\bar RR)(\bar RR)$}
& $C_{ee}^{prst} = - \frac{1}{120}g_1^4 \delta_{pr} \delta_{st},$~~~~$C_{uu}^{prst} = - \frac{1}{270}g_1^4 \delta_{pr} \delta_{st},$~~~~$C_{dd}^{prst} = - \frac{1}{1080}g_1^4 \delta_{pr} \delta_{st},$ 
\\
& $C_{eu}^{prst} = \frac{1}{90}g_1^4 \delta_{pr} \delta_{st},$~~~~$C_{ed}^{prst} = - \frac{1}{180}g_1^4 \delta_{pr} \delta_{st},$~~~~$C_{ud}^{(1),prst} = \frac{1}{270}g_1^4 \delta_{pr} \delta_{st}.$ 
\\
\hline
\multirow{4}*{$(\bar LL)(\bar RR)$}
& $C_{le}^{prst} = - \frac{1}{120}g_1^4 \delta_{pr} \delta_{st} + \frac{g_1^2}{72} \Big[ 2 (y)_{p1} (y^\dagger)_{1r} + (y)_{pi} (y^\dagger)_{ir} 6G_2(r_i) \Big] \delta_{st},$ 
\\
& $C_{lu}^{prst} = \frac{1}{180} g_1^4 \delta_{pr} \delta_{st} - \frac{g_1^2}{108} \Big[ 2 (y)_{p1} (y^\dagger)_{1r} + (y)_{pi} (y^\dagger)_{ir} 6G_2(r_i) \Big] \delta_{st},$ 
\\
& $C_{ld}^{prst} = - \frac{1}{360}g_1^4 \delta_{pr} \delta_{st} + \frac{g_1^2}{216} \Big[ 2 (y)_{p1} (y^\dagger)_{1r} + (y)_{pi} (y^\dagger)_{ir} 6G_2(r_i) \Big] \delta_{st},$ 
\\
& $C_{qe}^{prst} = \frac{1}{360}g_1^4 \delta_{pr} \delta_{st},$~~~~$C_{qu}^{(1),prst} = - \frac{1}{540}g_1^4 \delta_{pr} \delta_{st},$~~~~$C_{qd}^{(1),prst} = \frac{1}{1080}g_1^4 \delta_{pr} \delta_{st}.$ 
\\
\hline
& \multicolumn{1}{c}{\color{purple}$\nu$SMEFT WCs [$1/(16\pi^2 m_\eta^2)$] }
\\\hline
\multirow{1}*{$\psi^2 H^2(\dagger)$}
& $C_{NH,5}^{11} = - \frac{m_{N_1}}{4} \Big\{ (2\lambda_3 + \lambda_4) 
\big[ y^\dagger y \big]_{11} + \big[ y^\dagger Y_e Y_e^\dagger y\big]_{11} \Big\}.$ 
\\\hline
$\psi^2 X(\dagger)$
& $C_{BN,5}^{11} = - \frac{g_1}{8} \big[ y^\dagger y\, m_N\big]_{11}.$ 
\\\hline
$\psi^2H^2D$
& $C_{HN}^{11} = \frac{1}{12} g_1^2 (3+2L_\eta) \Big[ y^\dagger y\Big]_{11} + \frac{1}{2} (1+L_\eta) \big( y^\dagger Y_e Y_e^\dagger y\big)_{11}.$
\\\hline
\multirow{2}*{$(\bar RR)(\bar RR)$}
& $C_{uN}^{pr11} = - \frac{g_1^2}{9} (3+2L_\eta) \Big[ y^\dagger y\Big]_{11} \delta_{pr},$~~~~
$C_{dN}^{pr11} = \frac{g_1^2}{18} (3+2L_\eta) \Big[ y^\dagger y\Big]_{11} \delta_{pr},$ \\
& $C_{eN}^{pr11} = - \frac{g_1^2}{6} (3+2L_\eta) \Big[ y^\dagger y\Big]_{11} \delta_{pr}
+ \frac{1}{4} (1+2L_\eta) ( Y_e^\dagger y)_{p1} ( y^\dagger Y_e)_{1r},$~~~~
$C_{NN}^{1111} = - \frac{1}{2} ( y^\dagger)_{1p} ( y)_{p1} ( y^\dagger)_{1r} ( y)_{r1}.$ 
\\\hline
\multirow{5}*{$(\bar LL)(\bar RR)$}
& $C_{qN}^{pr11} = - \frac{1}{36} g_1^2 (3+2L_\eta) \Big[ y^\dagger y\Big]_{11} \delta_{pr},$ \\
& $C_{lN}^{pr11} = \frac{1}{48}\bigg\{ 3\,y^{*}_{p1}\Big[ \big(9g_2^2+3g_1^2\big)\,y_{r1} - (10+12L_\eta)\,y^{*}_{s1}y_{r1}y_{s1} + 24\lambda_2(1+L_\eta)\,y_{r1} \Big]$ \\
& $\qquad\qquad + 3\,y^{*}_{p1} \Big[ \big[-(3r_i-1)(r_i-1)+2(2r_i-1)L_\eta-2r_i^2L_i\big]\,(r_i-1)^{-2}\, y_{s1}y^{*}_{si}y_{ri} - 16\,r_i\,(1+L_i)\,y_{r1}y^{*}_{si}y_{si} \Big]$ 
\\
& $\qquad\qquad + y^{*}_{s1}\Big[ -3 y^{*}_{pi}(r_i-1)^{-2}\Big( \big((3r_i-1)(r_i-1)+2r_i^2L_{N_i}-2(2r_i-1)L_\eta\big) y_{r1}y_{si} + 4\,(r_i\ln r_i-r_i+1)\, y_{s1}y_{ri} \Big) $ 
\\
& $\qquad\qquad + 4g_1^2(3+2L_\eta)\,\delta_{pr}\,y_{s1} \Big]\bigg\}.$ 
\\\hline
\end{tabular}}}
\caption{
The nonvanishing SMEFT and $\nu$SMEFT Wilson coefficients up to dimension six obtained from the one-loop matching of the scotogenic model in the mass hierarchy with a single-light sterile neutrino $N_1$ ($m_{N_3},m_{N_2},m_\eta\gg m_{N_1}$).
In the table, $r_i\equiv m_{N_i}^2/m_\eta^2$, 
the repeated indices $i$ associated with $r_i$ are summed over $2,3$, and the loop functions $F_2,G_2,F_H,F_3,\dots,F_7$ are defined in \cref{eq:loopfun}.
}
\label{tab:WCs-LightN1}
\end{table*}

\begin{table*}[t]
\centering
\resizebox{0.84\linewidth}{!}{
\renewcommand{\arraystretch}{1.4}
\begin{tabular}{ll}
\hline
Class & \multicolumn{1}{c}{\color{purple}SMEFT WCs [$1/(16\pi^2)$] }
\\\hline
$\psi^2H^2(\dagger)$
& $C_{lH,5}^{pr} = \lambda_5 \Big[ y^* \frac{1}{2m_N}(1+L_N) y^\dagger \Big]_{pr}.$ \\
\hline
$\psi^2H^3(\dagger)$
& $C_{eH}^{pr} = \lambda_3 \Big[ y \frac{1}{4m_N^2}(3+2L_N) y^\dagger Y_e \Big]_{pr} + \Big[ Y_e Y_e^\dagger y \frac{1}{6m_N^2} y^\dagger Y_e \Big]_{pr}.$ \\
\hline
$\psi^2XH(\dagger)$
& $C_{eW}^{pr} = -g_2 \Big[ y \frac{1}{24m_N^2} y^\dagger Y_e \Big]_{pr},$~~~~
$C_{eB}^{pr} = g_1 \Big[ y \frac{1}{24m_N^2} y^\dagger Y_e \Big]_{pr}.$ \\
\hline
\multirow{1}*{$\psi^2H^2D$}
& $C_{Hl}^{(1),pr} = g_1^2 \Big[ y \frac{1}{144m_N^2}(11+6L_N) y^\dagger \Big]_{pr},$~~~~
$C_{Hl}^{(3),pr} = -g_2^2 \Big[ y \frac{1}{144m_N^2}(11+6L_N) y^\dagger \Big]_{pr},$~~~~
$C_{He}^{pr} = \Big[ Y_e^\dagger y \frac{1}{6m_N^2} y^\dagger Y_e \Big]_{pr}.$ \\
\hline
\multirow{3}*{$(\bar LL)(\bar LL)$}
& $C_{ll}^{prst} = -\frac{1}{144}\sum\limits_{u,v}\frac{1}{m_{N_u}^2 m_{N_v}(m_{N_u}^2-m_{N_v}^2)}\bigg\{ m_{N_v}(m_{N_v}^2-m_{N_u}^2)y^{*}_{tu}\Big[(g_2^2-g_1^2)y_{su}\delta_{rp}-2g_2^2y_{pu}\delta_{rs}\Big](11+6L_u) $ 
\\
& $\qquad\qquad + 18\,m_{N_u}y^{*}_{ru}y_{pv}\Big[ 2y^{*}_{tu}y_{sv}\big(m_{N_u}^2(1+L_v)-m_{N_v}^2(1+L_u)\big) + m_{N_u}m_{N_v}y^{*}_{tv}y_{su}\ln\frac{m_{N_u}^2}{m_{N_v}^2} \Big]\bigg\},$ 
\\
& $C_{lq}^{(1),prst} = g_1^2 \Big[ y \frac{1}{432m_N^2}(11+6L_N) y^\dagger \Big]_{pr}\delta_{st},$~~~~
$C_{lq}^{(3),prst} = -g_2^2 \Big[ y \frac{1}{144m_N^2}(11+6L_N) y^\dagger \Big]_{pr}\delta_{st}.$ 
\\
\hline
\multirow{1}*{$(\bar LL)(\bar RR)$}
& $C_{le}^{prst} = -g_1^2 \Big[ y \frac{1}{72m_N^2}(11+6L_N) y^\dagger \Big]_{pr}\delta_{st},$~
$C_{lu}^{prst} = g_1^2 \Big[ y \frac{1}{108m_N^2}(11+6L_N) y^\dagger \Big]_{pr}\delta_{st},$~
$C_{ld}^{prst} = -g_1^2 \Big[ y \frac{1}{216m_N^2}(11+6L_N) y^\dagger \Big]_{pr}\delta_{st}.$ 
\\\hline
& \multicolumn{1}{c}{\color{purple}$\eta$SMEFT WCs [$1/(16\pi^2)$] }
\\\hline
$\psi^2\eta^2(\dagger)$
& $C_{l\eta,5}^{pr} = \frac{1}{8}\Big[ -\frac{1}{m_{N_u}} y^{*}_{st} y_{ru} \big( 2y_{pu}y_{st}(1+2L_t)+y_{pt}y_{su}(3+2L_t)\big) + \frac{1}{m_{N_s}} y_{ps} y_{rs} \big((g_1^2+g_2^2)(1+3L_s)+4\lambda_2(1+L_s)\big)\Big].$ 
\\\hline
\multirow{36}*{$\eta^mH^n$}
& $C_{\eta H1} = -\Tr\Big[ Y_e Y_e^\dagger y \, m_N^{-2}(1+L_N) \, y^\dagger Y_e Y_e^\dagger \Big] + \frac{1}{72}\Tr\Big[ y \, m_N^{-2} \big( \big(2\lambda_3 g_1^2+\lambda_4(g_1^2+g_2^2)\big)(5+6L_N) + 12(2\lambda_3^2+2\lambda_3\lambda_4+\lambda_4^2+\lambda_5^2) \big) y^\dagger \Big]$ 
\\
& $\qquad\qquad + \frac{\lambda_H+\lambda_3}{4}\Tr\Big[ Y_e^\dagger y \, m_N^{-2}(1+2L_N) \, y^\dagger Y_e \Big],$ 
\\
& $C_{\eta H2} = \Tr\Big[ Y_e Y_e^\dagger y \, m_N^{-2}(1+L_N) \, y^\dagger Y_e Y_e^\dagger \Big] + \frac{1}{72}\Tr\Big[ y \, m_N^{-2} \big( \big(g_2^2(2\lambda_3+\lambda_4)+\lambda_4 g_1^2\big)(5+6L_N) + 12\big(\lambda_4(2\lambda_3+\lambda_4)+\lambda_5^2\big) \big) y^\dagger \Big]$ 
\\
& $\qquad\qquad - \frac{\lambda_H+\lambda_3}{4}\Tr\Big[ Y_e^\dagger y \, m_N^{-2}(1+2L_N) \, y^\dagger Y_e \Big],$ 
\\
& $C_{\eta H4} = \frac{y^{*}_{pr}}{36\,m_{N_t}m_{N_r}^2} \bigg\{ m_{N_t}\big(-m_{N_r}^2+m_{N_t}^2\big)^{3}(\lambda_{2}-\lambda_{3})g_2^{2}y_{pr}(5+6L_r) + m_{N_t}\big(m_{N_r}^2-m_{N_t}^2\big)^{3}(\lambda_{2}+\lambda_{3})g_1^{2}y_{pr}(5+6L_r)$ \\
& $\qquad\qquad +6\lambda_{3}\Big[ 4\,m_{N_t}\big(m_{N_r}^2-m_{N_t}^2\big)^{3}\lambda_{2}y_{pr} + 12\,m_{N_t}m_{N_r}^4\big(2m_{N_r}^2+m_{N_t}^2(-2+\ln\frac{m_{N_r}^2}{m_{N_t}^2})\big)y^{*}_{st}y_{pt}y_{sr}$ \\
& $\qquad\qquad + 3\,m_{N_r}\big(m_{N_r}^6-m_{N_t}^6+m_{N_r}^4m_{N_t}^2(-7+2\ln\frac{m_{N_r}^2}{m_{N_t}^2})+m_{N_r}^2m_{N_t}^4(7+2\ln\frac{m_{N_r}^2}{m_{N_t}^2})\big)y^{*}_{sr}y_{pt}y_{st} \Big]\frac{1}{\big(m_{N_r}^2-m_{N_t}^2\big)^{3}}\bigg\}$ \\
& $\qquad\qquad +\frac{18}{m_{N_v}}(Y_e^*)_{pr}(Y_e)_{sr}y^{*}_{st} \Big[ 4\,m_{N_t}\big(m_{N_t}^2(1+L_v)-m_{N_v}^2(1+L_t)\big)y^{*}_{ut}y_{pv}y_{uv} + m_{N_v}\big(m_{N_t}^2-m_{N_v}^2\big)(\lambda_{2}+\lambda_{3})y_{pt}(1+2L_t)$ \\
& $\qquad\qquad + 4\,m_{N_t}^2\ln\frac{m_{N_t}^2}{m_{N_v}^2}y^{*}_{uv}y_{pv}y_{ut} \Big]\frac{1}{m_{N_t}^2-m_{N_v}^2} +\frac{y^{*}_{pr}}{72\,m_{N_r}^2} \bigg\{ g_2^{2}(2\lambda_{2}+\lambda_{4})y_{pr}(5+6L_r) +\lambda_{4}y_{pr}\big(g_1^{2}(5+6L_r)+24\lambda_{2}\big)$ \\
& $\qquad\qquad +18\,\frac{m_{N_r}}{m_{N_t}}\lambda_{4}y_{pt}\Big[ -4\,m_{N_t}m_{N_r}^3\big(2m_{N_r}^2+m_{N_t}^2(-2+\ln\frac{m_{N_r}^2}{m_{N_t}^2})\big)y^{*}_{st}y_{sr}$ \\
& $\qquad\qquad - \big(m_{N_r}^6-m_{N_t}^6+m_{N_r}^4m_{N_t}^2(-7+2\ln\frac{m_{N_r}^2}{m_{N_t}^2})+m_{N_r}^2m_{N_t}^4(7+2\ln\frac{m_{N_r}^2}{m_{N_t}^2})\big)y^{*}_{sr}y_{st} \Big]\frac{1}{\big(-m_{N_r}^2+m_{N_t}^2\big)^{3}}\bigg\}$ \\
& $\qquad\qquad -\frac{18}{m_{N_t}^2m_{N_v}}(Y_e^*)_{pr}(Y_e)_{sr}y^{*}_{st} \Big[ 4\,m_{N_t}\big(m_{N_t}^2(1+L_v)-m_{N_v}^2(1+L_t)\big)y^{*}_{ut}y_{pv}y_{uv} $ \\
& $\qquad\qquad + m_{N_v}\big(m_{N_t}^2-m_{N_v}^2\big)(\lambda_{2}+\lambda_{3})y_{pt}(1+2L_t)
+ 4\,m_{N_t}^2\ln\frac{m_{N_t}^2}{m_{N_v}^2}y^{*}_{uv}y_{pv}y_{ut} \Big]\frac{1}{m_{N_t}^2-m_{N_v}^2},$ \\
& $C_{\eta H5} = \frac{y^{*}_{pr}}{72\,m_{N_r}^2} \bigg\{ g_2^{2}(2\lambda_{2}+\lambda_{4})y_{pr}(5+6L_r) +\lambda_{4}y_{pr}\big(g_1^{2}(5+6L_r)+24\lambda_{2}\big)$ \\
& $\qquad\qquad +18\,\frac{m_{N_r}}{m_{N_t}}\lambda_{4}y_{pt}\Big[ -4\,m_{N_t}m_{N_r}^3\big(2m_{N_r}^2+m_{N_t}^2(-2+\ln\frac{m_{N_r}^2}{m_{N_t}^2})\big)y^{*}_{st}y_{sr}$ \\
& $\qquad\qquad - \big(m_{N_r}^6-m_{N_t}^6+m_{N_r}^4m_{N_t}^2(-7+2\ln\frac{m_{N_r}^2}{m_{N_t}^2})+m_{N_r}^2m_{N_t}^4(7+2\ln\frac{m_{N_r}^2}{m_{N_t}^2})\big)y^{*}_{sr}y_{st} \Big]\frac{1}{\big(-m_{N_r}^2+m_{N_t}^2\big)^{3}}\bigg\}$ \\
& $\qquad\qquad -\frac{18}{m_{N_t}^2m_{N_v}}(Y_e^*)_{pr}(Y_e)_{sr}y^{*}_{st} \Big[ 4\,m_{N_t}\big(m_{N_t}^2(1+L_v)-m_{N_v}^2(1+L_t)\big)y^{*}_{ut}y_{pv}y_{uv} $ \\
& $\qquad\qquad + m_{N_v}\big(m_{N_t}^2-m_{N_v}^2\big)(\lambda_{2}+\lambda_{3})y_{pt}(1+2L_t) + 4\,m_{N_t}^2\ln\frac{m_{N_t}^2}{m_{N_v}^2}y^{*}_{uv}y_{pv}y_{ut} \Big]\frac{1}{m_{N_t}^2-m_{N_v}^2},$ \\
& $C_{\eta} = \frac{y^{*}_{pr}}{36}\bigg\{ \frac{1}{m_{N_r}^2}\lambda_2 g_2^2 y_{pr}(5+6L_r) + \frac{1}{m_{N_r}^2}\lambda_2 g_1^2 y_{pr}(5+6L_r) + \frac{6}{m_{N_r}^2}\Big[ 2\lambda_2^2 y_{pr} + 3\,m_{N_r}y^{*}_{sr}\Big( m_{N_t}^5 \frac{\lambda_2 y_{pt}y_{st}}{(m_{N_r}^2-m_{N_t}^2)^3} $ \\
& $\qquad\qquad + \frac{1}{m_{N_t}}\big(-m_{N_r}^6+4m_{N_r}^4m_{N_t}^2-3m_{N_r}^2m_{N_t}^4+m_{N_t}^6\big)\frac{\lambda_2 y_{pt}y_{st}}{(m_{N_t}^2-m_{N_r}^2)^3}$ \\
& $\qquad\qquad + m_{N_t}^3\big(m_{N_t}^2-2m_{N_r}^2(1+\ln\frac{m_{N_r}^2}{m_{N_t}^2})\big)\frac{\lambda_2 y_{pt}y_{st}}{(m_{N_t}^2 - m_{N_r}^2)^3}
+ m_{N_t}m_{N_r}^2\big(2m_{N_t}^2+m_{N_r}^2(-3+2\ln\frac{m_{N_r}^2}{m_{N_t}^2})\big)\frac{\lambda_2 y_{pt}y_{st}}{(m_{N_r}^2-m_{N_t}^2)^3}$ \\
& $\qquad\qquad + 4\,m_{N_v}m_{N_r}^2 \Big( -m_{N_v}^2\ln\frac{m_{N_r}^2}{m_{N_u}^2} + m_{N_r}^2 \ln\frac{m_{N_v}^2}{m_{N_u}^2} 
+ m_{N_u}^2\ln\frac{m_{N_r}^2}{m_{N_v}^2}\Big)
\frac{ y^{*}_{tu}y_{pv}y_{su}y_{tv}}{(m_{N_r}^2-m_{N_u}^2)(m_{N_r}^2-m_{N_v}^2)(m_{N_u}^2-m_{N_v}^2)} \Big)\Big]$ \\
& $\qquad\qquad + 24\,y^{*}_{st}y_{pt}\Big[ m_{N_r}^4\big( 6\,m_{N_v}^4\lambda_2 y_{sr} + m_{N_t}^4\big(3\lambda_2 y_{sr}(-2+\ln\frac{m_{N_r}^2}{m_{N_t}^2})-2y^{*}_{uv}y_{sv}y_{ur}\ln\frac{m_{N_r}^2}{m_{N_t}^2}\big)$ \\
& $\qquad\qquad - 3\,m_{N_t}^2m_{N_v}^2\lambda_2 y_{sr}\ln\frac{m_{N_r}^2}{m_{N_t}^2} - m_{N_t}^2m_{N_v}^2y^{*}_{uv}y_{sv}y_{ur}\big(\ln\frac{m_{N_r}^2}{m_{N_t}^2}-3\ln\frac{m_{N_r}^2}{m_{N_v}^2}\big) \big)$ \\
& $\qquad\qquad + m_{N_r}^2\big( 3\,m_{N_t}^2m_{N_v}^4(-2+\ln\frac{m_{N_r}^2}{m_{N_t}^2})\lambda_2 y_{sr} + m_{N_t}^6\ln\frac{m_{N_r}^2}{m_{N_t}^2}y^{*}_{uv}y_{sv}y_{ur} $ \\
& $\qquad\qquad - 3\,m_{N_t}^4m_{N_v}^2\lambda_2 y_{sr}(-2+\ln\frac{m_{N_r}^2}{m_{N_t}^2}) + m_{N_t}^4m_{N_v}^2y^{*}_{uv}y_{sv}y_{ur}(2\ln\frac{m_{N_r}^2}{m_{N_t}^2}-3\ln\frac{m_{N_r}^2}{m_{N_v}^2}) \big)$ \\
& $\qquad\qquad + m_{N_t}^6m_{N_v}^2 y^{*}_{uv}y_{sv}y_{ur} \ln\frac{m_{N_t}^2}{m_{N_v}^2} + m_{N_r}^6 
(m_{N_t}^2 - m_{N_v}^2) ( 6\lambda_2 y_{sr} 
+ y^{*}_{uv}y_{sv}y_{ur}\ln\frac{m_{N_r}^2}{m_{N_t}^2})\Big] $ \\
& $\qquad\qquad
\times \frac{1}{(m_{N_r}^2-m_{N_t}^2)^3}\frac{1}{(m_{N_r}^2-m_{N_v}^2)}\frac{1}{(m_{N_t}^2-m_{N_v}^2)}\bigg\}.$ \\
\hline
\end{tabular}}
\caption{The nonvanishing SMEFT and $\eta$SMEFT Wilson coefficients up to dimension six obtained from one-loop matching of the scotogenic model in the mass hierarchy with light $\eta$.}
\label{tab:light_eta_1}
\end{table*}

\begin{table*}[t]
\centering
\resizebox{0.9\linewidth}{!}{
\renewcommand{\arraystretch}{1.4}
\begin{tabular}{ll}
\hline
Class & \multicolumn{1}{c}{\color{purple}$\eta$SMEFT WCs [$1/(16\pi^2)$] }
\\\hline
\multirow{14}*{$\eta^2 H \psi^2(\dagger)$}
& $C_{\eta e H 1}^{pr} = -\frac{1}{8m_{N_v}^2}(Y_e^*)_{st}(Y_e)_{rp}(Y_e)_{ut}y^{*}_{uv}y_{sv}(1+2L_v) - \frac{1}{4m_{N_t}^2}g_1^2y^{*}_{st}(Y_e)_{sp}y_{rt}(1+3L_t) + \frac{1}{16m_{N_t}^2}y^{*}_{st}(Y_e)_{up}y^{*}_{uv}y_{rt}y_{sv}(3+2L_v)$ \\
& $\qquad\qquad + \frac{1}{32m_{N_v}^2}y^{*}_{st}(Y_e)_{up}y^{*}_{uv}\big(4y_{rv}y_{st}(1+2L_t)+y_{rt}y_{sv}(3+2L_t)\big) + \frac{1}{8m_{N_t}m_{N_v}}y^{*}_{st}(Y_e)_{up}y^{*}_{ut}y_{rv}y_{sv}(3+L_t+L_v)$ \\
& $\qquad\qquad - \frac{1}{8m_{N_t}^2}y^{*}_{st}(Y_e)_{sp}y_{rt}\big(\lambda_2(3+2L_t)+4(1+L_t)(\lambda_3+\lambda_4)\big) + \frac{1}{8m_{N_v}^2}(Y_e^*)_{st}y^{*}_{uv}y_{sv}\big((Y_e)_{rt}(Y_e)_{up}(3+2L_v)+2(Y_e)_{rp}(Y_e)_{ut}(1+2L_v)\big)$ \\
& $\qquad\qquad + \frac{1}{2m_{N_t}^2}y^{*}_{st}(Y_e)_{sp}y_{rt}\big(\lambda_2(3+2L_t)+2\lambda_3(1+L_t)\big) - \frac{1}{16m_{N_t}^2m_{N_v}^2(m_{N_t}^2-m_{N_v}^2)^2}y^{*}_{st}(Y_e)_{up}y^{*}_{uv}\Big[2y_{rt}y_{sv}m_{N_v}^6(3+2L_v)$ \\
& $\qquad\qquad +m_{N_t}^6\big(4y_{rv}y_{st}(1+2L_t)+y_{rt}y_{sv}(3+2L_t)\big)-4m_{N_t}^4m_{N_v}^2\big(2y_{rv}y_{st}(1+2L_t)+y_{rt}y_{sv}(-2+L_t-L_v)\big)$ \\
& $\qquad\qquad +m_{N_t}^2m_{N_v}^4\big(4y_{rv}y_{st}(1+2L_t)+y_{rt}y_{sv}(-17+2L_t-8L_v-8\ln\frac{m_{N_t}^2}{m_{N_v}^2})\big)\Big] $ \\
& $\qquad\qquad - \frac{1}{8m_{N_t}m_{N_v}(m_{N_t}^2-m_{N_v}^2)^2}y^{*}_{st}(Y_e)_{up}y^{*}_{ut}y_{rv}y_{sv}\Big[m_{N_t}^4(7+2L_t+4L_v)$ \\
& $\qquad\qquad + m_{N_v}^4(11+4L_t+2L_v)-2m_{N_t}^2m_{N_v}^2(9+3L_t+3L_v-2\ln\frac{m_{N_t}^2}{m_{N_v}^2})\Big],$ \\
& $C_{\eta e H 2}^{pr} =\frac{1}{32m_{N_t}^2m_{N_v}^2} 
\bigg\{ -4m_{N_t}^2(Y_e^*)_{st}(Y_e)_{rp}(Y_e)_{ut}y^{*}_{uv}y_{sv}(1+2L_v)
+ 8m_{N_v}^2g_1^2(Y_e)_{sp} y^{*}_{st} y_{rt}(1+3L_t) $ \\
& $\qquad\qquad  + (Y_e)_{up} y^{*}_{st} y^{*}_{uv} \Big[2m_{N_v}^2y_{rt}y_{sv}(3+2L_v) + m_{N_t}^2\big(4y_{rv}y_{st}(1+2L_t) +y_{rt}y_{sv}(3+2L_t)\big)\Big]$ \\
& $\qquad\qquad +
4m_{N_v} m_{N_t}(Y_e)_{up} 
y^{*}_{st} y^{*}_{ut} y_{rv} y_{sv} (3+L_t+L_v) 
-4 m_{N_v}^2 (Y_e)_{sp} y^{*}_{st} y_{rt} \big[\lambda_2(3+2L_t) +4(1+L_t)(\lambda_3+\lambda_4)\big] \bigg\},$ \\
& $C_{\eta e H 3}^{pr} = - \lambda_5 \Big[ y \frac{1}{2 m_{N}^2} (1+L_{N})y^\dagger Y_e\Big]_{pr} $,~~
$C_{\eta d H 1}^{pr} = \Tr \Big[ Y_e^\dagger y \frac{1}{8 m_{N}^2} ( 1+2L_{N}) y^\dagger Y_e\Big] (Y_d)_{pr} $,~~
$C_{\eta d H 2}^{pr} = - \Tr \Big[ Y_e^\dagger y \frac{1}{8 m_{N}^2} ( 1+2L_{N}) y^\dagger Y_e\Big] (Y_d)_{pr} ,$ \\
& $C_{\eta u H 1}^{pr} =\Tr\Big[ Y_e^\dagger y \frac{1}{8 m_{N}^2} ( 1+2L_{N}) y^\dagger Y_e\Big] (Y_u)_{pr} $,~~
$C_{\eta u H 2}^{pr} = \Tr\Big[ Y_e^\dagger y \frac{1}{8 m_{N}^2} ( 1+2L_{N}) y^\dagger Y_e\Big] (Y_u)_{pr} .$ \\
\hline
\multirow{14}*{$\eta^2 \psi^2 D$}
& $C_{\eta q 1}^{pr} = - g_1^2 \Tr \Big[ y \frac{1}{216 m_{N}^2} ( 5+6L_{N}) y^\dagger \Big] \delta_{pr} $,~~
$C_{\eta q 2}^{pr} = - g_2^2 \Tr \Big[ y \frac{1}{72 m_{N}^2} ( 5+6L_{N}) y^\dagger\Big] \delta_{pr} ,$ \\
& $C_{\eta u}^{pr} = - g_1^2 \Tr \Big[ y \frac{1}{54 m_{N}^2} ( 5+6L_{N}) y^\dagger \Big] \delta_{pr} $,~~~
$C_{\eta d}^{pr} = g_1^2 \Tr \Big[ y \frac{1}{108 m_{N}^2} ( 5+6L_{N}) y^\dagger \Big] \delta_{pr} ,$ \\
& $C_{\eta l 1}^{pr} = \frac{1}{288}\sum\limits_{s,t,u}\frac{1}{m_{N_s}^2 m_{N_t}^2 m_{N_u}^2} \Big[m_{N_t}^2m_{N_u}^2y^{*}_{ps}y_{rs}\big(7g_2^2-9g_1^2\big)(11+6L_s) - 4m_{N_s}^2m_{N_u}^2g_2^2y^{*}_{st}y_{st}(5+6L_t)\delta_{pr}\Big]$ \\
& $\qquad\qquad + \frac{1}{288}\sum\limits_{s,t,u}\frac{1}{m_{N_s}^2 m_{N_t}^2 m_{N_u}^2} \Big[36m_{N_s}m_{N_u}y^{*}_{ts}y_{ru}y_{tu}(1+L_s+L_u) + 9m_{N_s}^2y^{*}_{tu}y_{ru}y_{ts}(3+2L_s)$ \\
& $\qquad\qquad + 9m_{N_u}^2y^{*}_{tu}y_{ru}y_{ts}(3+2L_u) + 36m_{N_u}^2y^{*}_{tu}y_{rs}y_{tu}(1+2L_u)\Big]$ \\
& $\qquad\qquad + \sum\limits_{s,t,u}\Big[ \frac{1}{72m_{N_t}^2}\big(g_1^2+g_2^2\big)y^{*}_{st}y_{st}(5+6L_t)\delta_{pr} + \frac{5}{72m_{N_s}^2}g_2^2y^{*}_{ps}y_{rs}(11+6L_s) + \frac{5}{72m_{N_s}^2}g_1^2y^{*}_{ps}y_{rs}(11+6L_s)\Big]$ \\
& $\qquad\qquad + \frac{1}{288}\sum\limits_{s,t,u}\frac{1}{m_{N_s}^2 m_{N_t}^2 m_{N_u}^2}\frac{2}{m_{N_s}^2-m_{N_u}^2} \Big[-18m_{N_s}m_{N_u}y^{*}_{ts}y_{ru}y_{tu}\big(m_{N_s}^2(3+2L_s+4L_u)-m_{N_u}^2(3+4L_s+2L_u)\big)$ \\
& $\qquad\qquad - 9m_{N_s}^4y^{*}_{tu}y_{ru}y_{ts}(3+2L_s) + 9m_{N_u}^4y^{*}_{tu}y_{ru}y_{ts}(3+2L_u) + 36m_{N_u}^4y^{*}_{tu}y_{rs}y_{tu}(1+2L_u)$ \\
& $\qquad\qquad - 18m_{N_s}^2m_{N_u}^2y^{*}_{tu}\big(-L_sy_{ru}y_{ts}+2y_{rs}y_{tu}+L_u(y_{ru}y_{ts}+4y_{rs}y_{tu})+4y_{ru}y_{ts}\ln\frac{m_{N_s}^2}{m_{N_u}^2}\big)\Big],$ \\
& $C_{\eta l 2}^{pr} = \frac{1}{288}\sum\limits_{s,t,u}\frac{1}{m_{N_s}^2 m_{N_t}^2 m_{N_u}^2} \Big[m_{N_t}^2m_{N_u}^2y^{*}_{ps}y_{rs} \big(7g_2^2-9g_1^2\big)(11+6L_s)\Big]$ \\
& $\qquad\qquad +\frac{1}{288}\sum\limits_{s,t,u}\frac{1}{m_{N_s}^2 m_{N_t}^2 m_{N_u}^2} \Big[ 36 m_{N_s}m_{N_u}y^{*}_{ts}y_{ru}y_{tu} (1+L_s+L_u) + 9y^{*}_{tu}\big(y_{ru}y_{ts}m_{N_s}^2(3+2L_s)$ \\
& $\qquad\qquad + m_{N_u}^2\big(y_{ru}y_{ts}(3+2L_u) +4y_{rs}y_{tu}(1+2L_u)\big)\big)\Big] -\frac{1}{288}\sum\limits_{s,t,u}\frac{1}{m_{N_s}^2 m_{N_t}^2 m_{N_u}^2} \Big[4m_{N_s}^2m_{N_u}^2g_2^2y^{*}_{st}y_{st} (5+6L_t)\delta_{pr}\Big],$ \\
& $C_{\eta e}^{pr} = g_1^2 \Tr \Big[ y \frac{1}{36 m_{N}^2} ( 5+6L_{N}) y^\dagger \Big] \delta_{pr} - \Big[ Y_e^\dagger y \frac{1}{8 m_{N}^2} (-1+2L_{N}) y^\dagger Y_e\Big]_{pr}.$ \\
\hline
\multirow{6}*{$\eta^m H^n D^2$}
& $C_{\eta H D 1} =- \Tr\Big[ Y_e^\dagger y \frac{1}{4 m_{N}^2} y^\dagger Y_e\Big],~~~C_{\eta H D 3} = - g_1^2 \Tr \Big[ y \frac{1}{72 m_{N}^2} ( 5+6L_{N}) y^\dagger \Big] - \Tr\Big[ Y_e^\dagger y \frac{1}{8 m_{N}^2} ( 3+2L_{N}) y^\dagger Y_e \Big],$ \\
& $C_{\eta H D 2} = \Tr\Big[ Y_e^\dagger y \frac{1}{4 m_{N}^2} y^\dagger Y_e\Big],~~~C_{\eta H D 4} = - g_2^2 \Tr \Big[ y \frac{1}{72 m_{N}^2} ( 5+6L_{N}) y^\dagger\Big] + \Tr \Big[ Y_e^\dagger y \frac{1}{8 m_{N}^2} ( 3+2L_{N}) y^\dagger Y_e \Big],$ \\
& $C_{\eta D 1} = -\frac{1}{72} \sum\limits_{p,r,s,t} y^{*}_{pr}\Big\{ (g_1^2+3g_2^2) y_{pr} \frac{5+6L_r}{m_{N_r}^2} + 18 y^{*}_{st} y_{pt} y_{sr} \Big[ \frac{8 m_{N_r}^2}{(m_{N_r}^2 - m_{N_t}^2)^2} 
+ \frac{2 (m_{N_r}^4+m_{N_t}^4)} {(m_{N_r}^2 - m_{N_t}^2)^3} \ln\frac{m_{N_r}^2}{m_{N_t}^2} \Big] $ \\
& $\qquad\qquad + \frac{36 y^{*}_{sr} y_{pt} y_{st}}{m_{N_r} m_{N_t} (m_{N_r}^2 - m_{N_t}^2)^3} \Big[ m_{N_r}^6 (1+L_t) + m_{N_r}^2 m_{N_t}^4 \Big(5+2L_r+L_t + \ln\frac{m_{N_r}^2}{m_{N_t}^2} \Big) - r\leftrightarrow t \Big] \Big\},$ \\
& $C_{\eta D 2} = -\frac{1}{36} \sum\limits_{p,r,s,t} y^{*}_{pr} \Big\{ 2 g_1^2 y_{pr} \frac{5+6L_r}{m_{N_r}^2} + 18 y^{*}_{st} y_{pt} y_{sr} \frac{1}{m_{N_r}^2 - m_{N_t}^2} \ln\frac{m_{N_r}^2}{m_{N_t}^2}$ \\
& $\qquad\qquad + \frac{36 y^{*}_{sr} y_{pt} y_{st}} {m_{N_r} m_{N_t} (m_{N_r}^2 - m_{N_t}^2)^3} \Big[ m_{N_r}^6 (1+L_t) + m_{N_r}^2 m_{N_t}^4 (3+2L_r+L_t) - r\leftrightarrow t \Big] \Big\},$ \\
\hline
$\eta^2 X^2$
& $C_{\eta B} =\Tr\Big[y \frac{1}{24 m_{N}^2} g_1^2 y^\dagger \Big],~~~C_{\eta B W} = \Tr\Big[y \frac{1}{12 m_{N}^2} g_2 g_1 y^\dagger\Big],~~~C_{\eta W}= \Tr\Big[y \frac{1}{24 m_{N}^2} g_2^2 y^\dagger\Big].$ \\
\hline
\end{tabular}}
\caption{Continuation of \cref{tab:light_eta_1} for the classes $\eta^2H\psi^2$, $\eta^2\psi^2D$, $\eta^mH^n D^2$, and $\eta^2X^2$.}
\label{tab:light_eta_2}
\end{table*}

\begin{table*}[t]
\centering
\resizebox{0.7\linewidth}{!}{
\renewcommand{\arraystretch}{1.2}
\begin{tabular}{ll}
\hline
Class  &  \multicolumn{1}{c}{\color{purple}SMEFT WCs [$1/(16\pi^2 m_\eta^2)$] }
\\\hline
\multirow{1}*{$\psi^2 H^2(\dagger)$}
& $C_{lH,5}^{pr} = - \frac{\lambda_5}{2} [y^* m_N y^\dagger ]_{pr}.$ 
\\
\hline
$X^3$
& $C_{W} = \frac{1}{360} g_2^3.$ \\
\hline%
$H^6$
& $C_{H} = \frac{1}{240} \Big\{ -2 \lambda_H g_2^4 + 40 \Big[-2 \lambda_3^3 - 3 \lambda_4 \lambda_3^2 + \left( \lambda_H - 3 \lambda_3\right) \left( \lambda_4^2 + \lambda_5^2\right) -\lambda_4 \left( \lambda_4^2 + 3 \lambda_5^2\right) \Big]\Big\}. $  \\
\hline%
\multirow{1}*{$H^4D^2$}
& $C_{H\Box} = - \frac{1}{12} (2\lambda_3^2 + 2\lambda_3\lambda_4  -  \lambda_5^2) - \frac{1}{480} (g_1^4 +3g_2^4),$~~~~ 
$C_{HD} = - \frac{1}{6}(\lambda_4^2 - \lambda_5^2)
- \frac{1}{120} g_1^4.$\\
\hline%
\multirow{2}*{$ \psi^2H^3(\dagger)$}
& $C_{eH}^{pr} = - \frac{g_2^4}{240} (Y_e)_{pr} + \frac{1}{12}\Big[ (Y_e Y_e^\dagger y y^\dagger Y_e)_{pr}
- 3\lambda_3 (y y^\dagger Y_e)_{pr}
+ (\lambda_4^2 + \lambda_5^2) (Y_e)_{pr} \Big],$ \\
& $C_{uH}^{pr} = \frac{1}{240} \Big[ - g_2^4 + 20(\lambda_4^2 + \lambda_5^2) \Big] (Y_u)_{pr},$~~~~
$C_{dH}^{pr} = \frac{1}{240} \Big[ - g_2^4 + 20(\lambda_4^2 + \lambda_5^2) \Big] (Y_d)_{pr}.$ \\
\hline
\multirow{1}*{$X^2H^2$}
& $C_{HW} = \frac{1}{48} g_2^2(2\lambda_3 + \lambda_4),$~~~~
$C_{HB} = \frac{1}{48} g_1^2(2\lambda_3 + \lambda_4),$~~~~
$C_{HWB} = \frac{1}{24} g_1 g_2  \lambda_4.$ \\
\hline
\multirow{1}*{$ \psi^2XH(\dagger)$}
& $C_{eW}^{pr} = - \frac{1}{48} g_2 [ y y^\dagger Y_e]_{pr},$~~~~
$C_{eB}^{pr} = \frac{1}{48} g_1  [ y y^\dagger Y_e]_{pr}.$ \\
\hline
\multirow{3}*{$\psi^2H^2D$}
& $C_{Hl}^{(1),pr} = \frac{1}{240} g_1^4  \delta_{pr}  - \frac{1}{72}g_1^2 [ y y^\dagger]_{pr},$~~~~
$C_{Hl}^{(3),pr} = - \frac{1}{240} g_2^4 \delta_{pr} +  \frac{1}{72} g_2^2  [ y y^\dagger]_{pr},$ 
\\
& $C_{He}^{pr} = \frac{1}{120} g_1^4  \delta_{pr} + \frac{1}{12} [Y_e^\dagger y y^\dagger Y_e]_{pr},$~~~~
$C_{Hq}^{(1),pr} = - \frac{1}{720}g_1^4 \delta_{pr},$ 
\\
& $C_{Hq}^{(3),pr} = - \frac{1}{240}g_2^4 \delta_{pr},$~~~~
$C_{Hu}^{pr} = - \frac{1}{180}g_1^4 \delta_{pr},$~~~~
$C_{Hd}^{pr} = \frac{1}{360}g_1^4 \delta_{pr}.$ \\
\hline
\multirow{4}*{$(\bar LL)(\bar LL)$}
& $C_{ll}^{prst} = - \frac{1}{8} (y)_{pw}(y^\dagger)_{wt}(y)_{sv}  (y^\dagger)_{vr} + \frac{1}{144} \left\{  (g_1^2 - g_2^2) [ y y^\dagger]_{pr} \delta_{st}
+ 2 g_2^2 [ y y^\dagger ]_{pt} \delta_{rs}
+(pr) \leftrightarrow (st) \right\}$ 
\\
& $\qquad\qquad - \frac{1}{480}[ (g_1^4 - g_2^4) \delta_{pr} \delta_{st} + 2 g_2^4 \delta_{pt} \delta_{rs}],$ 
\\
& $C_{qq}^{(1),prst} = - \frac{1}{4320} g_1^4\delta_{pr} \delta_{st},$~~~~
$C_{qq}^{(3),prst} = - \frac{1}{480}g_2^4 \delta_{pr} \delta_{st},$ 
\\
& $C_{lq}^{(1),prst} = \frac{1}{720} g_1^4\delta_{pr} \delta_{st}
- \frac{1}{216} g_1^2 [ y y^\dagger]_{pr} \delta_{st},$~~~~
$C_{lq}^{(3),prst} = -\frac{1}{240} g_2^4 \delta_{pr} \delta_{st}
+ \frac{1}{72} g_2^2 [ y y^\dagger]_{pr} \delta_{st}.$ \\
\hline
\multirow{2}*{$(\bar RR)(\bar RR)$}
& $C_{ee}^{prst} = - \frac{1}{120}g_1^4 \delta_{pr} \delta_{st},$~~~~
$C_{uu}^{prst} = - \frac{1}{270}g_1^4 \delta_{pr} \delta_{st},$~~~~
$C_{dd}^{prst} = - \frac{1}{1080}g_1^4 \delta_{pr} \delta_{st},$ 
\\
& $C_{eu}^{prst} = \frac{1}{90}g_1^4 \delta_{pr} \delta_{st},$~~~~
$C_{ed}^{prst} = - \frac{1}{180}g_1^4 \delta_{pr} \delta_{st},$~~~~
$C_{ud}^{(1),prst} = \frac{1}{270}g_1^4 \delta_{pr} \delta_{st}.$ 
\\
\hline%
\multirow{3}*{$(\bar LL)(\bar RR)$}
& $C_{le}^{prst} =  -  \frac{1}{120}g_1^4  \delta_{pr} \delta_{st}
+ \frac{1}{36}g_1^2 [ y y^\dagger]_{pr} \delta_{st},$~~~~
$C_{lu}^{prst} = \frac{1}{180} g_1^4  \delta_{pr} \delta_{st}
- \frac{1}{54}g_1^2  [ y y^\dagger]_{pr} \delta_{st},$ 
\\
& $C_{ld}^{prst} = - \frac{1}{360} g_1^4  \delta_{pr} \delta_{st} +\frac{1}{108} g_1^2 [y y^\dagger]_{pr} \delta_{st},$~~~~
$C_{qe}^{prst} = \frac{1}{360}g_1^4 \delta_{pr} \delta_{st},$ \\
& $C_{qu}^{(1),prst} = - \frac{1}{540}g_1^4  \delta_{pr} \delta_{st},$~~~~
$C_{qd}^{(1),prst} = \frac{1}{1080}g_1^4  \delta_{pr} \delta_{st}.$ 
\\
\hline
& \multicolumn{1}{c}{\color{purple}$\nu$SMEFT WCs [$1/(16\pi^2 m_\eta^2)$] }
\\\hline
\multirow{1}*{$\psi^2 H^2(\dagger)$}
& $C_{NH,5}^{pr} = - \frac{1}{4} \left\lbrace (2\lambda_3 + \lambda_4 ) [ y^\dagger y m_N]_{pr} 
+ [ y^\dagger Y_e Y_e^\dagger y m_N]_{pr}\right\rbrace.  $ 
\\
\hline
$ \psi^2 X(\dagger)$
& $C_{BN,5}^{pr} = - \frac{g_1}{8} [ y^\dagger y m_N]_{pr}. $  
\\
\hline
$\psi^2H^2D$
& $C_{HN}^{pr} = \frac{1}{12} g_1^2 (3+2L_\eta) [ y^\dagger y]_{pr} 
+ \frac{1}{2} (1+L_\eta) [ y^\dagger Y_e Y_e^\dagger y]_{pr}. $ 
\\\hline
\multirow{2}*{$(\bar RR)(\bar RR)$}
& $C_{uN}^{prst} = - \frac{g_1^2}{9} (3+2L_\eta) [ y^\dagger y]_{st} \delta_{pr},$~~~~
$C_{dN}^{prst} = \frac{g_1^2}{18} (3+2L_\eta) [ y^\dagger y]_{st} \delta_{pr},$ \\
& $C_{eN}^{prst} = - \frac{g_1^2}{6} (3+2L_\eta) [ y^\dagger y]_{st} \delta_{pr}
+ \frac{1}{4} (1+2L_\eta) [ Y_e^\dagger y]_{pt} [ y^\dagger Y_e]_{sr},$~~~~
$C_{NN}^{prst} = - \frac{1}{2} [y^\dagger y]_{pr} [y^\dagger y]_{st}. $ 
\\\hline%
\multirow{3}*{$(\bar LL)(\bar RR)$}
& $C_{qN}^{prst} = - \frac{1}{36} g_1^2 (3+2L_\eta) [ y^\dagger y]_{st}  \delta_{pr},$ \\
& $C_{lN}^{prst} = \frac{1}{48} \Big\{ -3 y^{*}_{p u} y^{*}_{v s} \big[ 4 y_{t u} y_{v r} + y_{t r} y_{v u} (1+2L_\eta) \big] + 3 y^{*}_{p s} \Big[ 9 g_2^2 y_{t r} + 3 g_1^2 y_{t r} - 5 y^{*}_{u v} y_{t v} y_{u r}$ \\
& $\qquad\qquad - 10 L_\eta y^{*}_{u v} y_{t v} y_{u r}  + 24 \lambda_2 y_{t r} + 24 L_\eta \lambda_2 y_{t r} \Big] + 4 g_1^2 y^{*}_{u s} y_{u r} (3+2L_\eta) \, \delta_{p t} \Big\}. $ \\
\hline
\end{tabular}}
\caption{The nonvanishing SMEFT and $\nu$SMEFT Wilson coefficients up to dimension six obtained from the one-loop matching of the scotogenic model in the mass hierarchy with three light sterile neutrinos.}
\label{tab:WCs-threeLight}
\end{table*}

\subsection{One-loop matching results for the single-light sterile neutrino case}
\label{sec:matchingWCs_onto_nuSMEFT}

In the single-light sterile neutrino case with the mass 
hierarchy $m_{N_3},m_{N_2},m_\eta\gg m_{N_1}$, 
the one-loop matching generates pure SMEFT operators and $\nu$SMEFT operators involving $N_1$. 
The full results are listed in Table~\ref{tab:WCs-LightN1}. The logarithmic factors \(L_\eta\) and \(L_i\) are defined in Sec.~\ref{sec:matching}, and the repeated generation indices associated with $N_i$ are summed over $2,3$, corresponding to the two heavy neutrinos $N_2,N_3$. The loop functions $F_2,G_2,F_H$, and $F_{3-7}$ relevant to this mass hierarchy are defined as follows:
\begin{subequations}
\label{eq:loopfun}
\begin{align}
F_2(x) &= \frac{1 - 6x + 3x^2 + 2x^3 - 6x^2 \ln x}{6(1-x)^4}, \\
G_2(x) &= \frac{2 - 9x + 18x^2 - 11x^3 + 6x^3 \ln x}{6(1-x)^4}, \\
F_H(x) &= \frac{3x^2 - 4x + 1 - 2x^2 \ln x}{4(1-x)^3}, \\
F_3(x) &= \frac{x-1-x\ln x}{(1-x)^2}, \\
F_4(x) &= \frac{1-x^2+2x\ln x}{(x-1)^3}, \\
F_5(x) &= \frac{-2x+2+(x+1)\ln x}{(x-1)^3}, \\
F_6(x,y) &= -\frac{(1-y)(x-y)-(1-x)y^2\ln y}{(1-x)(1-y)^2(x-y)}
\notag\\
&\quad -\frac{x^2\ln x}{(1-x)^2(x-y)}, \\
F_7(x,y) &= -\frac{(1-y)(x-y)-(1-x)y\ln y}{(1-x)(1-y)^2(x-y)}
\notag\\
&\quad -\frac{x\ln x}{(1-x)^2(x-y)}.
\end{align}
\end{subequations}
When $x=y$, $F_{6(7)}$ reduce to $F_{4(5)}$: $F_6(x,x)=F_4(x)$ and $F_7(x,x)=F_5(x)$.
These functions also enter the LFV amplitudes in App.~\ref{app:lfv}. 

\subsection{One-loop matching results for the light scalar case}
\label{sec:matchingWCs_onto_etaSMEFT}
For the hierarchy in which the three right-handed neutrinos are heavy and $\eta$ is light, the tree-level result is collected in \cref{eq:tree_etaSMEFT}, and the one-loop matching up to dimension six is presented in \cref{tab:light_eta_1,tab:light_eta_2}.

\subsection{One-loop matching results for the three-light sterile neutrino case}
\label{sec:matchingWCs_three_light}

In this hierarchy, we integrate out the heavy $\eta$ while keeping all $N_i$ light. The tree-level matching to the four-fermion operator is given in \cref{eq:tree_3light}, while the corresponding one-loop coefficients up to dimension six are collected in \cref{tab:WCs-threeLight}.

\section{LFV amplitude formulas}
\label{app:lfv}

\subsection{Amplitude structures in different mass hierarchies}

The specific form of the amplitudes $A_D$, $A_{ND}$, $B$, and $A_h$ depends on the mass hierarchy among the right-handed neutrinos $N_i$ and the scalar $\eta$. We consider four representative cases: the general mass spectrum and the three hierarchical limits considered in this work.

\textbf{(1) General mass spectrum.} For a general mass spectrum, the amplitudes are expressed in terms of the exact one-loop functions $F_2$, $G_2$, $F_H$, $F_6$, $F_7$ [defined in \cref{eq:loopfun}] without any expansion:
\begin{subequations}
\begin{align}
A_D =\,& \sum_{k=1}^3 
\frac{y_{k\alpha}^* y_{k\beta}}{32 \pi^2 m_\eta^2} 
F_2(r_k), 
\\
A_{ND} =\,& \sum_{k=1}^3 
\frac{y_{k\alpha}^* y_{k\beta}}{96 \pi^2 m_\eta^2} 
G_2(r_k), 
\\
B =\,& \frac{1}{16 \pi^2 e^2}\,\frac{1}{m_\eta^2} \sum_{i,j=1}^3 
\Big[ \frac{1}{2} y_{j\beta}^* y_{j\beta} y_{i\alpha}^* y_{i\beta}
F_6(r_i,r_j)
\notag\\
& + \sqrt{r_i r_j}\,(y_{j\beta}^*)^2 y_{i\alpha} y_{i\beta}
F_7(r_i,r_j) \Big], \\
A_h =\,& \sum_{k=1}^3 
\frac{y_{k\alpha}^* y_{k\beta}}{16 \pi^2 m_\eta^2} 
F_H(r_k),
\end{align}
\end{subequations}
where $r_k = m_{N_k}^2/m_\eta^2$. These expressions are valid for arbitrary mass ratios and provide the basis for the hierarchical limits discussed below.

\textbf{(2) Heavy $N_{2,3}$ and $\eta$ ($m_{N_3},m_{N_2},m_\eta \gg m_{N_1}$).} In this hierarchy, the amplitudes reduce to the form:
\begin{subequations}
\begin{align}
A_D =\,& \frac{1}{32\pi^2 m_\eta^2} \Big[ 
\frac{1}{6} y_{1\alpha}^* y_{1\beta} 
+ \sum_{k=2}^3 y_{k\alpha}^* y_{k\beta} F_2(r_k) \Big], 
\\
A_{ND} =\,& \frac{1}{96\pi^2 m_\eta^2} \Big[
\frac{1}{3} y_{1\alpha}^* y_{1\beta} 
+ \sum_{k=2}^3 y_{k\alpha}^* y_{k\beta} 
G_2(r_k) \Big], 
\\
B =\,& -\frac{1}{32 \pi^2 e^2}\,\frac{1}{m_{\eta}^{2}} \big\{
y_{1\alpha}^{*} y_{1\beta} y_{1\beta}^{*} y_{1\beta}
\notag\\
&- y_{1\beta} y_{2\beta}
\big( y_{1\alpha}^{*} y_{2\beta}^{*} + y_{1\beta}^{*} y_{2\alpha}^{*} \big)
F_3(r_2)
\notag\\
&- y_{1\beta} y_{3\beta}
\big( y_{1\alpha}^{*} y_{3\beta}^{*} + y_{1\beta}^{*} y_{3\alpha}^{*} \big)
F_3(r_3)
\notag\\
&- y_{2\alpha}^{*} y_{2\beta} y_{2\beta}^{*} y_{2\beta}
F_4(r_2)
- 2 r_{2}\,(y_{2\beta}^{*})^{2} y_{2\alpha} y_{2\beta}
F_5(r_2)
\notag\\
&- y_{3\alpha}^{*} y_{3\beta} y_{3\beta}^{*} y_{3\beta}
F_4(r_3)
- 2 r_{3}\,(y_{3\beta}^{*})^{2} y_{3\alpha} y_{3\beta}
F_5(r_3)
\notag\\
&- y_{2\beta} y_{3\beta}
\big( y_{2\alpha}^{*} y_{3\beta}^{*} + y_{3\alpha}^{*} y_{2\beta}^{*} \big)
F_6(r_2,r_3)
\notag\\
&- 2 \sqrt{r_2 r_3}\,
[ (y_{3\beta}^{*})^{2} y_{2\alpha} y_{2\beta}
+ (y_{2\beta}^{*})^{2} y_{3\alpha} y_{3\beta} ]
\notag\\
&\times F_7(r_2,r_3) \big\},
\\
A_h =\,& 
\frac{y_{1\alpha}^* y_{1\beta}}{64 \pi^2 m_\eta^2}
+ \sum_{k=2}^3 \frac{1}{16 \pi^2 m_\eta^2} 
y_{k\alpha}^* y_{k\beta} F_H(r_k).
\end{align}
\end{subequations}
The additional terms in $B$ involve the dimensionless combinations $F_3,\dots,F_7$, defined in \cref{eq:loopfun}.

\begin{table*}[t]
\centering
\resizebox{0.85\textwidth}{!}{%
\begin{tabular}{lcccc}
\hline
\textbf{Process} & \textbf{Current Experiment} & \textbf{Current Bound} & \textbf{Future Experiment} & \textbf{Expected Sensitivity} \\
\hline
$\mu^- \to e^-\gamma$ & MEG II (2025) \cite{MEGII:2025gzr} & $1.5 \times 10^{-13}$ & MEG II \cite{MEGII:2018kmf} & $ \sim 6 \times 10^{-14}$ \\
$\mu^- \to e^- e^- e^+$ & SINDRUM (1988) \cite{BELLGARDT19881} & $1.0 \times 10^{-12}$ & Mu3e \cite{ARNDT2021165679} & $\sim 10^{-16}$ \\
\hline
$\tau^- \to e^-\gamma$ & BaBar (2010) \cite{BaBar:2009hkt} & $3.3 \times 10^{-8}$ & Belle II \cite{Belle-II:2018jsg} & $\sim 3 \times 10^{-9}$ \\
$\tau^- \to \mu^-\gamma$ & Belle (2021) \cite{Belle:2021ysv} & $4.2 \times 10^{-8}$ & Belle II \cite{Belle-II:2018jsg} & $\sim 10^{-9}$ \\
$\tau^- \to e^- e^- e^+$ & Belle (2010) \cite{Hayasaka:2010np} & $2.7 \times 10^{-8}$ & Belle II \cite{MIYAZAKI2007341} & $\sim 5 \times 10^{-10}$  \\
$\tau^- \to \mu^- \mu^- \mu^+$ & Belle II (2024) \cite{Belle-II:2024sce} & $1.9 \times 10^{-8}$ & Belle II \cite{Belle-II:2018jsg} & $\sim 4 \times 10^{-10}$ \\
$\tau^- \to e^- \mu^- \mu^+$ & Belle (2010) \cite{Hayasaka:2010np} & $2.7 \times 10^{-8}$ & Belle II \cite{Belle-II:2022cgf, Banerjee:2022xuw} & $\sim 4.5 \times 10^{-10}$ \\
$\tau^- \to \mu^- \mu^- e^+$ & Belle (2010) \cite{Hayasaka:2010np} & $1.7 \times 10^{-8}$ & Belle II \cite{Belle-II:2022cgf, Banerjee:2022xuw} & $ \sim 2.6 \times 10^{-10} $ \\
$\tau^- \to \mu^- e^- e^+$ & Belle (2010) \cite{Hayasaka:2010np} & $1.8 \times 10^{-8}$ & Belle II \cite{Belle-II:2022cgf, Banerjee:2022xuw} & $\sim 2.9 \times 10^{-10}$ \\
$\tau^- \to e^- e^- \mu^+$ & Belle (2010) \cite{Hayasaka:2010np} & $1.5 \times 10^{-8}$ & Belle II \cite{Belle-II:2022cgf, Banerjee:2022xuw} & $ \sim 2.3 \times 10^{-10} $  \\
\hline
$\mu-e$ conversion (Au) & SINDRUM II (2006) \cite{SINDRUMII:2006dvw} & $7.0 \times 10^{-13}$ & -- & -- 
\\
$\mu-e$ conversion (Ti) & SINDRUM II (1993) \cite{DOHMEN1993631} & $4.3 \times 10^{-12}$ & PRISM/PRIME \cite{Alekou:2013eta} & $\sim  10^{-18} $ \\
\hline
$Z \to e^\pm \mu^\mp$ & ATLAS (2022) \cite{ATLAS:2022uhq} & $ 2.62 \times 10^{-7}$ & CEPC \cite{CEPCStudyGroup:2018ghi, CEPCStudyGroup:2018rmc}, FCC-ee-Z \cite{Benedikt:2653673, Hernandez-Tome:2019lkb, Dam:2018rfz} & $\sim 10^{-8}$ - $10^{-10}$ \\
$Z \to e^\pm \tau^\mp$ & ATLAS (2022) \cite{ATLAS:2021bdj} & $ 5.0 \times 10^{-6}$ & CEPC \cite{CEPCStudyGroup:2018ghi, CEPCStudyGroup:2018rmc}, FCC-ee-Z \cite{Benedikt:2653673, Hernandez-Tome:2019lkb, Dam:2018rfz} & $\sim 10^{-9}$ \\
$Z \to \mu^\pm \tau^\mp$ & ATLAS (2022) \cite{ATLAS:2021bdj} & $ 6.5 \times 10^{-6}$ & CEPC \cite{CEPCStudyGroup:2018ghi, CEPCStudyGroup:2018rmc}, FCC-ee-Z \cite{Benedikt:2653673, Hernandez-Tome:2019lkb, Dam:2018rfz} & $\sim 10^{-9}$ \\
$h \to e^\pm \mu^\mp$ & CMS (2023) \cite{CMS:2023pte}& $4.4 \times 10^{-5}$ & HL-LHC \cite{Banerjee:2016foh}, $e^+ e^-$ collider \cite{Qin:2017aju} & $\sim 1.2 \times 10^{-5}$ \\
$h \to e^\pm \tau^\mp$ & ATLAS (2023) \cite{ATLAS:2023mvd} & $2.0 \times 10^{-4}$ & HL-LHC \cite{Banerjee:2016foh}, $e^+ e^-$ collider \cite{Qin:2017aju} & $\sim 1.6 \times 10^{-4}$ \\
$h \to \mu^\pm \tau^\mp$ & CMS (2021) \cite{CMS:2021rsq} & $1.5 \times 10^{-4}$ & HL-LHC \cite{Barman:2022iwj}, $e^+ e^-$ collider \cite{Qin:2017aju} & $\sim 1.4 \times 10^{-4}$ \\
\hline
\end{tabular} }
\caption{Current experimental 90\% CL upper bounds and projected future sensitivities for LFV processes relevant to the scotogenic model. The future projections highlight the significant improvement expected from next-generation experiments.}
\label{tab:bounds}
\end{table*}

\textbf{(3) Heavy scalar $\eta$ ($m_\eta \gg m_{N_{1,2,3}}$).} In the decoupling limit where the scalar $\eta$ is much heavier than all right-handed neutrinos, the amplitudes take the following simpler form:
\begin{subequations}
\begin{align}
A_D =\,& \sum_{k=1}^3 \frac{y_{k \alpha}^* y_{k \beta}}{192 \pi^2 m_\eta^2}, \\
A_{ND} =\,& \sum_{k=1}^3 \frac{y_{k \alpha}^* y_{k \beta}}{288 \pi^2 m_\eta^2}, \\
B =\,& -\frac{1}{32 \pi^2 e^2 m_\eta^2} \sum_{i,j=1}^3 y_{j\beta}^* y_{j\beta} y_{i\alpha}^* y_{i\beta}, \\
A_h =\,& \frac{1}{64 \pi^2 m_\eta^2} \sum_{k=1}^3 y_{k \alpha}^* y_{k \beta}.
\end{align}
\end{subequations}

\textbf{(4) Heavy fermions ($m_{N_{1,2,3}} \gg m_\eta$).} When all three right-handed neutrinos are much heavier than the scalar $\eta$, the amplitudes exhibit a different suppression pattern:
\begin{subequations}
\begin{align}
A_D =\,& \sum_{k=1}^3 \frac{y_{k\alpha}^* y_{k\beta}}{96 \pi^2 m_{N_k}^2}, 
\\
A_{ND} =\,& - \sum_{k=1}^3 
\frac{y_{k\alpha}^* y_{k\beta}}{576 \pi^2 m_{N_k}^2} 
( 11 - 6 \ln r_k), 
\\
B =\,& \frac{1}{16 \pi^2 e^2} \sum_{i,j=1}^3 \frac{y_{i\beta} y_{j\beta}^* }{m_{N_i}^2 - m_{N_j}^2} 
\Big[\frac{1}{2} y_{i\alpha}^* y_{j\beta}  \ln\frac{m_{N_j}^2}{m_{N_i}^2} 
\notag \\
& -  y_{i\alpha} y_{j\beta}^* \big(\frac{m_{N_i} }{m_{N_j}} ( 1 - \ln r_j)
- i\leftrightarrow j \big) \Big],
\\
A_h =\,& - \sum_{k=1}^3 \frac{y_{k\alpha}^* y_{k\beta}}{64 \pi^2 m_{N_k}^2} (3 - 2 \ln r_k).
\end{align}
\end{subequations}

\subsection{Experimental constraints and future sensitivities}
\label{app:exp_bounds}

\Cref{tab:bounds} collects the current experimental upper limits and future projected sensitivities for the LFV processes most relevant to the scotogenic model: 
the LFV muon and tau decays, the $\mu$--$e$ conversion in nuclei, and the $Z$ and $h$ LFV decays. The tightest bounds, in particular $\mu \to e\gamma$, 
constrain the off-diagonal entries of $y$ and shape the viable parameter space discussed in \cref{sec:num_ana}. 
The third and fourth columns list future experiments and their expected branching-ratio or conversion-rate reaches. For most channels, these will improve the current limits by orders of magnitude and further test the scotogenic model.

\normalem
\bibliography{references}
\bibliographystyle{utphys28mod}

\end{document}